\documentclass[aps,pra,reprint,nofootinbib,longbibliography,floatfix]{revtex4-2}
\usepackage[T1]{fontenc}
\usepackage{lmodern,microtype,amsmath,amssymb,amsthm,mathtools,bm}
\usepackage{graphicx,booktabs,xcolor}
\usepackage{xr-hyper}
\usepackage[hidelinks]{hyperref}
\usepackage{enumitem}
\graphicspath{{images/}}
\newtheorem{theorem}{Theorem}
\newtheorem{proposition}[theorem]{Proposition}
\newtheorem*{corollary}{Corollary}

\DeclareMathOperator{\Tr}{Tr}
\DeclareMathOperator{\Pois}{Pois}

\DeclareMathOperator{\Cov}{Cov}
\newcommand{\ket}[1]{\lvert #1\rangle}
\newcommand{\bra}[1]{\langle #1\rvert}
\newcommand{\norm}[1]{\lVert #1\rVert}
\newcommand{\mean}[1]{\langle #1\rangle}
\newcommand{\EF}{E_{\mathrm F}}
\newcommand{\nc}{\mathrm{nc}}
\newcommand{\fall}[2]{#1^{\underline{#2}}}

\newcommand{\SMref}[1]{\ref{#1}}
\newcommand{\Mainref}[1]{\ref{#1}}
\newcommand{\Maineqref}[1]{\eqref{#1}}
\begin{document}
\title{Two Resource Thresholds for Entanglement in Collective Atomic Dark States}
\author{Yuyao Jian}
\email{tesoe@stu.pku.edu.cn}
\affiliation{Peking University, Beijing, China}

\begin{abstract}
Monitoring a common emission channel can entangle an individually addressed set of atoms with the rest of an ensemble. How many atoms must be addressed, and how strongly must they be correlated before monitoring? For a single collective lowering channel and a symmetric reservoir, we determine the maximum entanglement of formation across this cut. With equal couplings it vanishes if the addressed population $m$ grows more slowly than $\sqrt N$, where $N$ is the total population. At fixed $m/\sqrt N\to c>0$, the capacity is the maximum entropy of a Poisson mixture with means in $[0,c^2/4]$. A pure input with fixed excitation attains it. A half-excited Dicke state suffices up to $c\simeq2.50068$. With unequal addressed couplings, the same law holds after replacing $c$ by the sum of their absolute amplitudes in units of the collective reservoir scale. Preparing finite entanglement by one ideal no-click filter also requires input entanglement depth of order $m$. For equal couplings, we characterize the cost in repeated attempts and find that a half-excited Dicke input optimizes the entanglement per unit monitoring time for full-window attempts. A fidelity witness certifies entanglement in finite ensembles with missed photons.
\end{abstract}
\maketitle

\section{Introduction}
When atoms radiate into a common mode, cancellation of emission amplitudes can protect an excited, correlated state against collective decay \cite{Dicke1954,Orioli2022,Holzinger2022}. Monitoring cavity loss can select entangled states from no-photon records \cite{Plenio1999,Ganesh2017}. Related work uses collective dissipation for entangling spin ensembles and for metrology \cite{Shen2025,ShenMulti2026,Chu2026}, or exploits conditional dynamics and nonclassical inputs to amplify entanglement \cite{Hotter2025}. Local measurements on an emitter can also populate subradiant sectors \cite{Bar2026}. The unconditioned dynamics of an initially fully inverted symmetric ensemble exhibit large-$N$ Dicke superradiance \cite{Malz2022} and can preserve separability \cite{Bassler2025,Rosario2025}. The state-preparation question depends on both the initial state and the record used to select the output.

We analyze this question when optical coupling is collective and individual preparation is available only on a selected set of atoms. A single symmetric excitation in an addressed block of $m$ atoms gives a useful example. Its dark component has reservoir excitation probability $m/N$ and is accepted with probability $1-m/N$. A small addressed fraction can therefore give frequent successful records with vanishing entanglement. Collective matrix elements grow when many addressed atoms share the excitation. This raises two questions. How many atoms must be accessible for the dark subspace to support finite entanglement? How much initial correlation must be supplied on those atoms to prepare it by one passive filter? Chen, Lin, and Jen constructed symmetrized multi-excitation dark states and determined their projections to describe excitation transfer and storage \cite{Chen2025}. Here we optimize entanglement across the addressed--reservoir cut over all allowed dark states, including coherences between excitation sectors. This distinction matters even for the symmetric half-excited input. It maximizes the limiting entanglement up to a specific addressing ratio. Above that ratio a ground-state amplitude can increase the entanglement at the same addressed population. We also allow the addressed atoms to see different mode amplitudes. In this case two ensembles with the same sum of absolute couplings have the same limiting capacity, even when their individual couplings differ by order one.

\section{Collective filter and preparation resources}
We divide $N=m+r$ identical two-level atoms into the individually addressed block $A$ and the remaining block $R$. The single homogeneous decay channel has lowering operator $L=J_A^-+J_R^-$, where $J_B^-=\sum_{i\in B}\sigma_i^-$ and $\sigma_i^-=\ket g_i\bra e_i$. No Hamiltonian control acts during the filter. The preparation is $\omega=\rho_A\otimes\ket{G_r}\bra{G_r}$, where $\ket{G_r}=\ket g^{\otimes r}$. The evolution of $R$ stays in its symmetric Dicke sector. We keep the entire Hilbert space of $A$, including spin multiplicities. The allowed dark states are density operators supported on the kernel of $L$ within this space. They form the state class for our capacity bound, regardless of how they were prepared.

For decay rate $\gamma$, ideal no-click evolution is generated by $-\gamma L^\dagger L/2$. At infinite time the filter is the orthogonal projector $P=\Pi_{\ker L}$. We write $P_{\rm acc}=\Tr(P\omega)$ and $\rho_{\rm acc}=P\omega P/P_{\rm acc}$ for its acceptance and output. We use entanglement of formation $\EF$ across $A:R$, the convex roof of the pure-state reduced entropy $S(\rho_R)$. All entropies use natural logarithms, so one ebit is $\ln 2$ nats. The input depth is at most $d$ if $\rho_A$ is a mixture of pure products of clusters of at most $d$ spins, with partitions allowed to vary between terms \cite{Sorensen2001,Vitagliano2017}. The two scale ratios are $c=\lim m/\sqrt N$ and, for the explicit cluster construction, $\alpha=\lim d/m$.

For a dark vector the whole reservoir excitation distribution can carry information about $A$. Whether that information is quantum depends on the states paired with different reservoir excitations. Fixed total excitation forces those partner states into distinct addressed excitation sectors. In that case the reservoir probabilities are the eigenvalues of its marginal. Coherent inputs can instead produce off-diagonal reservoir elements. We use the number probabilities to bound the entropy of arbitrary states and use the Dicke input to realize an output in which the bound asymptotically becomes exact. Keeping the full addressed space is important for the upper bound because neither the depth constraint nor individual preparation enforces collective-spin symmetry on $A$.

The ideal dynamics preserves the total excitation number before a photon is emitted. In a sector initially containing $k$ excitations, a spin irrep whose lowest weight lies $\ell$ steps below the initial state contributes the no-click amplitude $\exp[-\gamma t\,\ell(N-2k+\ell+1)/2]$. The resulting gap between $\ell=0$ and $\ell=1$ brings the time required for filtering into the same large-$N$ analysis as the resource bounds. Since the reservoir starts in its ground state, even an arbitrary input on $A$ occupies only sectors with $k\le m$. The gap estimate is therefore uniform over coherences between these sectors, which is needed for the finite-time QFI result.

\section{Entanglement capacity of the dark space}

\refstepcounter{theorem}\label{thm:population}%
\textit{Theorem 1 (addressed population).---}For $r\ge m$, set $C_m=\lfloor(m+1)^2/4\rfloor$, $\mu=C_m/(r-m+1)$, and $g(x)=(1+x)\ln(1+x)-x\ln x$, with $g(0)=0$. Every allowed dark state obeys
\begin{equation}
 \EF(\rho)\le S(\rho_R)\le g(\mu).
 \label{eq:geometric}
\end{equation}
In particular, $m=o(\sqrt N)$ forces $\EF\to0$ uniformly. To see this, couple an addressed spin $j_A\le m/2$ to the symmetric spin $r/2$. Dark vectors are lowest weights and have at most $m$ excitations. On a dark vector $J_R^-$ and $-J_A^-$ have the same action. With $q$ the number of excitations in $R$, the eigenvalue $q(r-q+1)$ of $J_R^+J_R^-$ is at least $(r-m+1)q$, while $\|J_A^-\|^2=C_m$. Thus $\langle q\rangle\le\mu$. Dephasing $R$ in the Dicke basis increases its entropy and gives a number distribution whose entropy is bounded by that of a geometric law with mean $\mu$. This argument applies to mixtures through the linear bound on $\langle q\rangle$ and the concavity of reduced entropy. It explains the scale $m^2/N$ through a balance of collective lowering strengths.

The same recurrence gives a useful finite-system refinement when $\mu\le1$ (Appendices~\ref{app:tails} and \ref{app:poissonbound}). A sharper asymptotic result follows by resolving the addressed spin sectors before bounding the entropy.

\refstepcounter{theorem}\label{thm:construction}%
\textit{Theorem 2 (dark-space capacity at the addressing scale).---}
Let $m/\sqrt N\to c\in(0,\infty)$, $\Lambda=c^2/4$, and $P_x=\Pois(x)$. Write $\mathcal C_F(N,m)$ for the maximum $\EF$ over all allowed dark states. For every such $c$,
\begin{align}
 \lim_{N\to\infty}\mathcal C_F(N,m)&=C(\Lambda),\notag\\
 C(\Lambda)&=\max_{\nu\in\mathcal P([0,\Lambda])}
 H\!\left(\int P_x\,d\nu(x)\right).
 \label{eq:globalmix}
\end{align}
Here $\mathcal P$ denotes probability measures. The optimal intensity law is unique and has finite support. A sequence of pure inputs with exactly $\lfloor m/2\rfloor$ excitations attains this limit with acceptance bounded away from zero at fixed $c$. Moreover $C(\Lambda)=\ln\Lambda+o(1)$ as $\Lambda\to\infty$.

The entropy optimization in Eq.~\eqref{eq:globalmix} also arises in the zero-temperature coherent-state encoding problem of Tanggara \textit{et al.}~\cite{Tanggara2024}. Their Eq.~(8) gives the same Poisson mixture after identifying the peak optical energy with $\Lambda$, and their Proposition~3 proves finite support. Here the mixing weights have a different physical origin: they are the posterior weights of addressed spin sectors in a pure dark state. To realize it, prepare the addressed atoms in a coherent superposition of different total spins at the same magnetic number. An outcome with $q$ reservoir excitations leaves a different excitation number on the addressed side for each $q$. Those partners are orthogonal, so the reservoir count entropy is the entanglement of the pure joint output. The spin-sector weights can be set in advance to compensate for their different probabilities of passing the filter. Appendix~\ref{app:globalmix} proves the converse, gives the input amplitudes, and bounds numerical errors. Table~\ref{tab:allc} illustrates the gain as the addressing ratio grows.

\begin{table}[tb]
\caption{Limiting dark-space capacity compared with the half-excited symmetric Dicke state, in nats. The brackets enclose the optimum over the entire allowed dark space.}
\label{tab:allc}
\centering
\begin{tabular}{rcc}
\toprule
$c$ & Dicke entropy & Full capacity interval\\
\midrule
3 & 1.771640 & $[1.787149,\,1.787150]$\\
4 & 2.086673 & $[2.167041,\,2.167042]$\\
6 & 2.507674 & $[2.756497,\,2.756503]$\\
8 & 2.799847 & $[3.208626,\,3.208648]$\\
\bottomrule
\end{tabular}
\end{table}

\textit{When one spin sector suffices.---}Start with $k$ excitations in the symmetric addressed Dicke state. The known dark vector \cite{Chen2025} and its Schmidt recurrence are
\begin{align}
 \ket{d_k}&=\sum_{q=0}^k(-1)^q\sqrt{p_q}\,
       \ket{D_m^{k-q}}_A\ket{D_r^q}_R,\label{eq:dk}\\
 \frac{p_{q+1}}{p_q}&=
   \frac{(k-q)(m-k+q+1)}{(q+1)(r-q)} .\label{eq:pq}
\end{align}
The ideal acceptance is $p_0$. If $k/m\to\beta\in(0,1)$ and $m/\sqrt N\to c>0$, the recurrence converges at each fixed $q$ to $\lambda/(q+1)$, with $\lambda=c^2\beta(1-\beta)$. A uniform factorial tail controls both normalization and entropy. Thus $E(\ket{d_k})\to H(\Pois(\lambda))$ and $p_0\to e^{-\lambda}$, where $H$ is Shannon entropy. Half filling gives $\lambda=c^2/4$. The half-filled symmetric sector alone attains Eq.~\eqref{eq:globalmix} on the interval
\begin{equation}
 \lim_{m/\sqrt N\to c}\mathcal C_F(N,m)
       =H\big(\Pois(c^2/4)\big),\qquad 0<c\le c_* .
 \label{eq:capacity}
\end{equation}
Here $c_*=2\sqrt{\Lambda_*}\simeq2.50068$, where $\Lambda_*$ is the unique positive solution of $H(\Pois(\Lambda_*))=\Lambda_*$. The same equality holds for the supremum of $S(\rho_R)$ on this interval. For every fixed $c>c_*$ there is a ground--Dicke superposition with strictly higher limiting entanglement than the half-filled Dicke construction.

\begin{figure}[tbp]
\centering\includegraphics[width=.96\columnwidth]{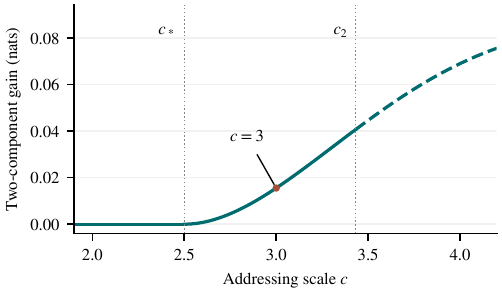}
\caption{Gain over a half-excited Dicke state from optimizing the vacuum weight in a pure ground--Dicke superposition. The gain is zero up to $c_*$ and strictly positive above it. The gain equals the full capacity gain through $c_2$ and is a strict lower bound thereafter. At $c=3$ the optimal vacuum probability in the family is about $0.06935$.}
\label{fig:onset}
\end{figure}

To see where optimality ends, put $\Lambda=c^2/4$ and write $P_x=\Pois(x)$. In each addressed spin sector the reservoir number law tends to a Poisson law. For an arbitrary dark state its dephased reservoir therefore has a limiting mixture $Q=\int_0^\Lambda P_x\,d\nu(x)$ along a subsequence. The cross entropy of $P_x$ against $P_\Lambda$ is convex in $x$. At the two endpoints it equals $\Lambda$ and $H(P_\Lambda)$, respectively. If $\Lambda\le H(P_\Lambda)$, dephasing and the cross-entropy inequality bound the entanglement by $H(P_\Lambda)$. Half filling attains this value. When the inequality reverses, adding a ground-state amplitude to $\ket{d_k}$ increases the weight at zero reservoir excitation. The corresponding optical vacuum variation gives the single-ring threshold in Eqs.~(10)--(12) of Ref.~\cite{Tanggara2024}. In the atomic state the initial entanglement gain per unit vacuum probability is $\Lambda-H(P_\Lambda)$. This two-component preparation itself attains the full capacity on a second interval, $c_*<c\le c_2\simeq3.43170$. Writing $h(a)=H(P_a)$, its upper boundary is $c_2=2\sqrt{\Lambda_2}$, where $\Lambda_2>\Lambda_*$ solves
\begin{equation}
 \Lambda_2-h(\Lambda_2)=(1-e^{-\Lambda_2})\ln\Lambda_2 .
\end{equation}
The optimal vacuum weight is given in Eq.~\eqref{eq:two-weight}. Above $c_2$ at least one interior intensity is necessary. Figure~\ref{fig:onset} shows the two-component gain and where it ceases to exhaust the capacity. The optical optimization showed numerically how the vacuum component moves to an interior intensity \cite{Tanggara2024}. Appendix~\ref{app:twoendpoint} determines analytically when this occurs by testing variations at every allowed intensity.

Physically the Poisson law follows from sampling a finite number of excitations in $R$ even as the addressed excitation number grows. The numerator of Eq.~\eqref{eq:pq} is quadratic in $m$ at half filling, while the reservoir lowers with squared matrix element approximately $r(q+1)$. Thus the ratio of probabilities remains of order one even though the addressed fraction $m/N$ tends to zero. Both the entropy gain and the acceptance survive in the limit because $p_0$ normalizes that same recurrence. This ties the cost of the no-click record to the Schmidt probabilities in the constructed state.

\section{Input depth and passive preparation}
\refstepcounter{theorem}\label{thm:depth}%
\textit{Theorem 3 (input depth at the addressing scale).---}Let $m\to\infty$, with $m^2/r$ bounded and $md/r\to0$. Uniformly over mixed $d$-producible inputs, the ideal accepted $\EF$ vanishes and the acceptance stays bounded below. In particular, the condition at every fixed $0<c<\infty$ is $d=o(m)$. The proof uses a parametrization of the entire dark space. For any addressed vector $v$, its dark extension is $\mathcal T v=\sum_{q=0}^m O_qv\otimes\ket{D_r^q}$, where
\begin{equation}
 O_q=\frac{(-J_A^-)^q}{\sqrt{q!\,r^{\underline q}}},\qquad
 K=\mathcal T^\dagger\mathcal T=\sum_q O_q^\dagger O_q .
\end{equation}
Here $r^{\underline q}=r(r-1)\cdots(r-q+1)$ and $O_0=I$. For input $\ket\psi\ket{G_r}$ the projected vector is $\mathcal T K^{-1}\ket\psi$. The inverse Gram factor follows from orthogonal projection. The recurrence gives $\|O_q\|^2\le\mu^q/q!$, hence $I\le K\le e^\mu I$. This gives $P_{\rm acc}\ge e^{-\mu}$ even for mixed inputs.

For a pure cluster product let $X=J_A^-/\sqrt r$ and $z=\langle X\rangle$. Independent clusters have additive centered fluctuations. Both $\|(X-z)\psi\|^2$ and $\|(X^\dagger-\bar z)\psi\|^2$ are bounded by $\sum_b n_b^2/r\le md/r$, where $n_b$ are the cluster sizes. Fixed powers therefore act approximately as the corresponding scalar powers, and the factorial tail bounds the rest of the Gram series. After normalization, the output approaches the product of $\psi$ and the coherent Dicke-mode state of amplitude $-z$. Its excitation statistics can be Poissonian even as the joint state factorizes. In the Dicke construction of Eq.~\eqref{eq:dk}, orthogonal partners in $A$ correlate with the reservoir excitations and the Poisson probabilities become a Schmidt spectrum. Uniform entropy tails control the limit in the growing reservoir dimension. For mixed inputs, the conditional ensemble weights are proportional to each input weight times its acceptance. The pure-state estimate holds uniformly, and the convex roof bounds the mixture by the reweighted mean. The complete argument appears in Appendix~\SMref{app:depthproof}.

\section{Which input correlations survive the filter?}
Depth alone specifies which cluster decompositions are possible. For ideal filtering at $m/\sqrt N\to c\in(0,\infty)$, the transverse quantum Fisher information (QFI) distinguishes inputs within that class. Let $\tau=\gamma r t$, $a_\tau=1-e^{-\tau/2}$, and use the symmetric logarithmic derivative convention $F_Q(\psi,H)=4\operatorname{Var}_\psi H$. Define
\begin{equation}
 \mathcal F_\perp(\rho_A)=
 \frac{F_Q(\rho_A,J_x)+F_Q(\rho_A,J_y)}{4r}.
 \label{eq:fperp}
\end{equation}
Here $J_A^-=J_x-iJ_y$. For arbitrary input and time sequences, including $\tau=\infty$, the ideal no-click outputs $\sigma_\tau$ satisfy
\begin{equation}
 \EF(\sigma_\tau)\to0\quad\Longleftrightarrow\quad
 a_\tau^2\mathcal F_\perp(\rho_A)\to0 .
 \label{eq:qfi-criterion}
\end{equation}
At fixed positive scaled time the factor $a_\tau$ stays positive. If scaled time vanishes, all inputs give vanishing output entanglement at this addressing scale.

The criterion applies to normalized outputs of the finite-time Kraus operator $e^{-\gamma tL^\dagger L/2}$ as well as the infinite-time projection. The natural clock is set by a single symmetric reservoir excitation, whose decay rate is $\gamma r$. The finite-time factor multiplies a fluctuation of the input after the filter's coherent displacement has been removed. Equivalently, Appendix~\ref{sec:qfi-proof} bounds the accepted entanglement below by a constant times $a_\tau^2\mathcal F_\perp$ and above by $g$ of another constant times this quantity, with uniform additive errors that vanish as $N$ grows. Hence for sequences with positive limit inferior of the scaled QFI resource, the accepted entanglement also has positive limit inferior. The bounded acceptance ensures that this conclusion persists for the probability-weighted entanglement of the ideal output.

The derivation first approximates $X=J_A^-/\sqrt r$ by one normal matrix $Z$. The norm of $X$ stays bounded and $\|[X,X^\dagger]\|\le m/r$. The finite-matrix case of the distance-to-normal bound \cite{KachkovskiySafarov} gives $\|X-Z\|=O(\sqrt{m/r})$. In the Dicke-to-oscillator representation of $R$, each spectral component $z$ of $Z$ displaces vacuum by $-a_\tau z$ and carries a success amplitude $\exp[-(1-e^{-\tau})|z|^2/2]$. The oscillator approximation is uniform on the vacuum input map. A bound on its generator difference along the reference trajectory and the exact bright-state gap give the uniform error in Appendix~\SMref{sec:qfi-proof}. Only the low-excitation reservoir modes enter the entropy comparison.

For a pure input, the conditional reservoir state in this approximation is a mixture of coherent states with weights given by the input spectral probabilities times their acceptances. The coherent-state overlap bounds its entropy below through the purity loss and above through the mean excitation after removing the average displacement. Both bounds vanish precisely when $a_\tau^2$ times the spectral variance vanishes. For mixed inputs the relevant quantity is the convex roof of the sum of the two transverse variances. The single-generator QFI roof \cite{Yu2013} bounds it below by $\mathcal F_\perp$. A common decomposition obtained by applying $\sqrt{\rho_A}$ to the eigenvectors of $Z$ bounds it above by $2\mathcal F_\perp+o(1)$. Uniformly positive acceptance makes the input and output ensemble decompositions correspond with bounded changes of weight. These steps give Eq.~\eqref{eq:qfi-criterion} for $\EF$ of the conditional joint state.

\subsection{Two inputs with the same entanglement depth}
Consider the pure cat states
\begin{equation}
 \ket{\mathrm{GHZ}_u}=
 \frac{\ket{+u}^{\otimes m}+\ket{-u}^{\otimes m}}{\sqrt{2}},
 \qquad u=x,z ,
\end{equation}
where $\ket{\pm u}$ are the two eigenstates of the corresponding Pauli operator. Both inputs have depth $m$. For $m>2$ their transverse variance sums are $(m^2+m)/4$ for $u=x$ and $m/2$ for $u=z$. After division by $r$, the limits at fixed $c$ are $c^2/4$ and zero. At fixed $\tau>0$ only the first input therefore retains finite entanglement across $A:R$.

For the $x$ cat the filter correlates the two branches with reservoir coherent states separated by $a_\tau c$. Equal branch intensities give equal acceptance weights. The limiting Schmidt probabilities are $(1\pm e^{-a_\tau^2c^2/2})/2$. Removing the phase coherence between the input branches preserves the limiting reservoir number law but gives vanishing output $\EF$. Reservoir excitation counts alone therefore do not witness this transfer. This example relates the QFI criterion to earlier work on converting nonclassicality into entanglement \cite{Tan2018,Asboth2005,Killoran2016}.

\subsection{Attainment with a Dicke cluster}
\begin{figure*}[t]
 \includegraphics[width=\textwidth]{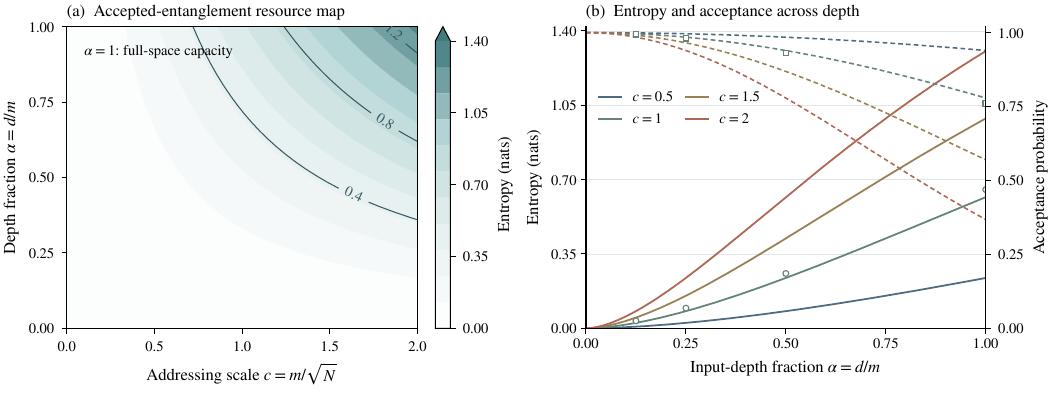}
 \caption{Entanglement from one half-excited cluster. (a) Limiting conditional entropy versus addressing scale and cluster fraction. The upper edge gives the full-space capacity throughout the plotted interval. Interior points give the entropy attained by this input. (b) Entropy (solid) and acceptance (dashed) as the cluster grows. Markers show the finite system $N=1024$, $m=32$ at $c=1$.}
 \label{fig:resources}
\end{figure*}
\refstepcounter{theorem}\label{prop:cluster}%
\textit{Proposition 4 (linear-depth attainment).---}Choose one even-sized half-excited Dicke cluster of $d$ addressed atoms, with the other atoms initially in their ground states. At $d/m\to\alpha\in(0,1]$, the active cluster sees the effective scale $\alpha c$. Its complement is symmetric, and a bounded number of complement excitations lands among the addressed spectators with probability tending to zero. The true $A:R$ cut therefore has the same limiting entropy as the active-cluster cut:
\begin{equation}
 \begin{gathered}
 P_{\rm acc}\to e^{-\lambda_d},\qquad E(A:R)\to H(\Pois(\lambda_d)),\\
 \lambda_d=\alpha^2c^2/4 .
 \end{gathered}
 \label{eq:cluster}
\end{equation}
This is a sufficient construction for linear depth. For $\alpha<1$, it gives a lower bound on the depth-constrained optimum. Figure~\ref{fig:resources} shows the accessible entropy and its probability cost. The two scales concern different operations: having access to enough atoms allows a finite dark-space capacity, while realizing a finite fraction of that capacity requires coherence within the input. The linear-depth construction supplies this coherence in the form of a half-filled Dicke state.

\section{Entanglement under imperfect detection}
\refstepcounter{theorem}\label{thm:efficiency}%
\textit{Theorem 5 (imperfect detection).---}Each emitted photon registers independently with probability $\eta$, with no dark counts or additional channels. The normalized no-click state $\rho_{\rm nc}$ now includes runs with missed emissions. Let $F=\bra{d_k}\rho_{\rm nc}\ket{d_k}$ and $s=\max_qp_q$. A product state has at most $s$ overlap probability with $\ket{d_k}$, and the same bound applies to a separable mixture. Comparison of each pure component with its closest product state gives the quantitative witness
\begin{equation}
 \EF(\rho_{\rm nc})\ge [\max(0,F-s)]^2 .
 \label{eq:mainwitness}
\end{equation}
In a fixed total-spin sector the final number of emitted photons equals the number of lowering steps to its lowest weight. For the Dicke input of Eq.~\eqref{eq:dk}, the initial weights of those sectors converge to a Poisson law of mean $\lambda$. Independent inefficient detection gives an infinite-time acceptance $P_{\rm nc}\to e^{-\eta\lambda}$. Runs with missed photons have lower total excitation than the target, so $F\to e^{-(1-\eta)\lambda}$. For $0<\lambda\le1$, $s\to e^{-\lambda}$, and Eq.~\eqref{eq:mainwitness} gives a strictly positive lower limit for $\eta>0$. The photon law here concerns emission counts. The separate $p_q$ law concerns the reservoir excitation in an accepted ideal state.

For instance, at half filling and $c=1$, the asymptotic target overlap falls from one at perfect efficiency to $e^{-1/4}$ without monitoring. The bound tests the overlap above that latter value, which is also the limiting maximum Schmidt probability of the target. The trajectories use a finite observation window and propagate jumps coherently within each current excitation sector. A detected event terminates a sampled history. Accepted histories may include lower-excitation sectors or residual bright components, so the fidelity is evaluated for each final conditional state before averaging. The confidence bounds below quantify the sampling uncertainty in the entanglement certificate.

\begin{figure}[tbp]
 \centering\includegraphics[width=\columnwidth]{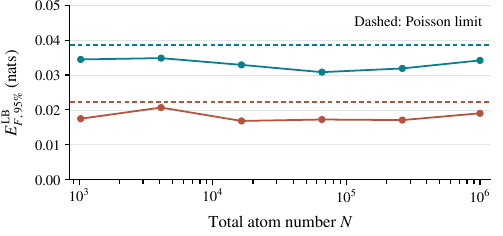}
 \caption{Certified entanglement of formation in finite-time trajectories at $\eta=0.9$ (teal, upper) and $\eta=0.7$ (orange, lower). The half-excited input has $m/\sqrt N=1$ and $\gamma(N-2k+2)t=12$. Markers are lower bounds with at least 95\% joint coverage with the acceptance lower bound at each point. Dashed lines are the infinite-time Poisson witness at $\lambda=1/4$. Appendix~\ref{app:finite-time-sims} compares acceptance, fidelity, and time dependence.}
 \label{fig:detector}
\end{figure}

Figure~\ref{fig:detector} shows that the numerical lower bound stays positive across the tested sizes. For $N=10^6$, $m=1000$, $k=500$, and $\gamma(N-2k+2)t=12$, the joint 95\% lower bounds on $\EF$ are $0.03418$ and $0.01903$ nats at $\eta=0.9$ and $0.7$, respectively. Each efficiency uses 20,000 trajectories. A missed photon contributes to acceptance but reduces the weight of the intended dark state. The estimated acceptance rises from $0.80055$ to $0.83710$ as the detector efficiency decreases in this comparison. Statistical coverage pertains to the Monte Carlo trajectories at each parameter point. The detector result uses the specified Dicke inputs, whereas Eq.~\eqref{eq:qfi-criterion} applies to ideal filtering.

\subsection{Trajectory confidence bounds}
We propagate the symmetric Dicke blocks with the exact spectral exponential between jumps. Each jump stops the run with probability $\eta$ and otherwise moves the state to the neighboring excitation sector. For $n_{\rm acc}>0$ accepted trajectories out of $n_{\rm traj}$, $\widehat F$ is their mean overlap with the dark target. The lower endpoint of the exact two-sided 95\% binomial interval for acceptance and the one-sided 97.5\% Hoeffding overlap bound give at least 95\% joint coverage at each point:
\begin{equation}
 \begin{aligned}
 \widehat P_{\rm nc}&=n_{\rm acc}/n_{\rm traj},\\
 F_L&=\max\{0,\widehat F-\sqrt{\ln(40)/(2n_{\rm acc})}\},\\
 \EF^{\rm LB}&=[\max(0,F_L-s)]^2 .
 \end{aligned}
 \label{eq:confidencewitness}
\end{equation}
Appendix~\ref{app:finite-time-sims} gives time and size scans and comparison with conditional master-equation propagation.

\subsection{Finite-size bounds}
For $r\ge m$, the exact maximum reservoir mean over allowed dark states is
\begin{equation}
 \nu_{N,m}=\max_{0\le k\le m}\frac{k(m-k+1)}{N-2k+2}.
 \label{eq:sharpmean}
\end{equation}
In Eq.~\eqref{eq:geometric}, $g(\nu_{N,m})$ also bounds $S(\rho_R)$ and $\EF$.

\textit{Theorem 6 (finite-size conversion).---}If the initial state on $A$ has exactly $k$ excitations, write $D=N-2k+2$ and $a_{\rm in}=\Tr(\rho_A J_A^+J_A^-)$. The output of the ideal projection satisfies
\refstepcounter{theorem}\label{thm:finite}%
\begin{equation}
 \langle q_{\rm out}\rangle\le a_{\rm in}/D,\qquad
 \EF(\rho_{\rm out})\le g(a_{\rm in}/D).
 \label{eq:finitebound}
\end{equation}
For depth at most $d$ one may use
\begin{equation}
 a_{\rm in}\le \frac{m}{4}
 \begin{cases}
 d+2,&d\text{ even},\\
 d+2+1/d,&d\text{ odd}.
 \end{cases}
 \label{eq:parity}
\end{equation}
For separable fixed-excitation inputs $a_{\rm in}=k$. An independent output entanglement witness can then bound the required depth. See Appendix~\ref{app:proofs} for the spin-sector derivation and filter probabilities.

\section{Success probability near capacity}
The ideal filter can select a highly entangled component with small probability. How many independent trials are needed if the target is specified by its entanglement? Let $C_p(\Lambda)$ be the limiting conditional capacity when the success probability must be at least $p$. As in Eq.~\eqref{eq:globalmix}, first take the atomic limit at fixed $\Lambda=c^2/4$ and fixed $p$. The cost of a posterior intensity law $\nu$ is the inverse success probability $\int e^x\,d\nu(x)$. Conditioning favors low-intensity sectors, so the initial state must give a high-intensity sector greater weight to obtain the same posterior probability.

\refstepcounter{theorem}\label{thm:attemptcost}%
\textit{Theorem 7 (success cost of conditional entanglement).---}
In the ideal infinite-time filter with unrestricted addressed inputs, set $B=\ln(1/p)$ and $\ell=\min\{\Lambda,B\}$. For every fixed $\Lambda>0$ and $0<p\le1$,
\begin{equation}
 C_p(\Lambda)=
 \max_{\substack{\nu\in\mathcal P([0,\Lambda])\\ \int e^x\,d\nu(x)\le 1/p}}
 H(Q_\nu),\qquad Q_\nu=\int P_x\,d\nu(x).
 \label{eq:acceptcapall}
\end{equation}
After the atomic limit, $C_p(\Lambda)=\ln\ell+o(1)$ whenever $\ell\to\infty$. For $\Lambda\to\infty$ and any fixed additive deficit $\Delta\ge0$ in nats, an accepted entanglement of at least $C(\Lambda)-\Delta-o(1)$ requires
\begin{equation}
 \liminf_{\Lambda\to\infty}\frac{\ln(1/P_{\rm acc})}{\Lambda}
 \ \ge\ e^{-\Delta}.
 \label{eq:trialexp}
\end{equation}
Pure preparations attain this exponent. Appendix~\ref{app:attemptproof} gives the construction and a bound uniform in the two limiting budgets.

For identical independent trials the mean number required for one success is $1/P_{\rm acc}$. At vanishing additive deficit its logarithm grows as $\Lambda+o(\Lambda)$. Allowing a deficit of one ebit ($\Delta=\ln 2$) reduces the optimal logarithm to $\Lambda/2+o(\Lambda)$. The comparison counts repetitions of the ideal protocol. The time and the resources needed to prepare each input are separate costs.

\section{Entanglement per unit monitoring time}
For ideal detection, a finite window can leave bright components in the accepted state. Here the reward is its entanglement at the deadline, with zero reward for a failed attempt. We count only monitoring time and assume independent trials. Probability-weighted entanglement gains have also been studied for photon subtraction~\cite{Bartley2012}.

Let $\tau=\gamma(N-m)t$, $a=1-e^{-\tau/2}$ and $b=1-e^{-\tau}$. Write $H_P(x)=H(\Pois(x))$. First take the atomic limit at fixed $\Lambda$ and $\tau$, then optimize the window. If each trial occupies its full window, the optimal rate over all addressed inputs is
\begin{equation}
 {\cal R}_{\rm fixed}(\Lambda)
 =\max_{\tau>0}\frac{e^{-b\Lambda}H_P(a^2\Lambda)}{\tau}.
 \label{eq:window-rate}
\end{equation}
Thus a half-excited symmetric Dicke input on the entire addressed register attains the optimum at a suitable deadline, even when it no longer maximizes the static dark-space capacity.

If a click releases the apparatus immediately, the mean time charged to a trial is the integral of its no-click survival probability. At $\Lambda=4$ the same Dicke input attains $0.54789$ nats per unit scaled time with deadline $0.24792$, compared with the fixed-window optimum $0.38897$ at $0.15405$. In the subsequent large-$\Lambda$ limit the ratio of the two \emph{optimized} rates tends to $1.76039$. This comparison assumes instantaneous preparation and reset. Appendix~\ref{app:window-rate} derives the all-input bounds and compares both policies with finite ensembles.

\section{Unequal couplings on the addressed atoms}
Atoms at different positions need not couple equally to the monitored mode. Effective collective spins describe several observables in this setting \cite{Hu2015}. For dark-state entanglement one can ask which average of the couplings determines the full capacity. Measure amplitudes in units of the common reservoir coupling and replace the addressed lowering operator by $\sum_i g_i\sigma_i^-$, with bounded, known complex $g_i$. Keep the reservoir symmetric, the single monitored channel, and the ideal dark projector. Suppose $r\to\infty$, $m=O(\sqrt r)$ and
\begin{equation}
 s=\lim_{r\to\infty}\frac{\sum_{i\in A}|g_i|}{\sqrt r}.
 \label{eq:weighted-scale}
\end{equation}
Then the limiting capacity is $C(s^2/4)$ from Eq.~\eqref{eq:globalmix}, including $C(0)=0$. The absolute amplitudes enter because individually prepared phases can align their contributions. An input of depth at most $d$ yields vanishing accepted entanglement whenever $d\sum_i |g_i|^2/r\to0$. In particular, at positive $s$ sublinear depth still fails, whereas a phase-aligned half-filled Dicke input yields $H(\Pois(s^2/4))$ with limiting acceptance $e^{-s^2/4}$. Thus knowing the sum of amplitudes fixes the capacity, while a bound on the sum of squared amplitudes controls the fluctuations available to shallow inputs. Appendix~\ref{app:weighted} proves these statements without addressed permutation symmetry and gives a finite-size check. The separate monitoring-time and detector-loss results use homogeneous coupling.

\section{Discussion}
The two requirements come from the balance of collective lowering in the dark space and the transverse quantum fluctuations that survive conditioning. The first controls the existence of entanglement with limited local access. The second governs conversion of internal input correlations into correlations across $A:R$. The conditional entanglement and the probability of obtaining it are separate observables. For example, the ideal Dicke limit gives an average $e^{-\lambda}H(\Pois(\lambda))$ nats per initial attempt if unsuccessful runs contribute zero. At every fixed finite $c>0$, Appendix~\ref{sec:globalfrontier} bounds this asymptotic yield by about $0.56343$ nats per attempt over unrestricted inputs on $A$ with $R$ initially in vacuum. The bound is attained when $c^2/4$ can accommodate its optimizing intensity, $\lambda_0\simeq0.53372$. The yield counts entanglement at the output per attempt and leaves the input preparation cost and elapsed time unspecified. The assumptions of identical couplings, a single channel, and an initially symmetric ground-state remainder define the setting for these claims.

\section*{Conflicts of Interest}
The author declares no competing interests.

\section*{AI Use Disclosure}
OpenAI Codex was used primarily to assist with numerical code and to edit the manuscript for clarity and concision. It also assisted in deriving and checking the global capacity characterization, the two Dicke optimality boundaries, and the success-probability trade-off, checking steps of the transverse-QFI proof and citations, and recalculating the trajectory witness bounds. For this revision it also assisted with the monitoring-time and nonuniform-coupling derivations, numerical checks, and their presentation.

\section*{Data Availability}
The trajectory estimates reported here are calculated from the archived model runs. Appendix~\ref{app:finite-time-sims} specifies the sector propagation, sampling, and statistical bounds.

\bibliography{}
\clearpage
\onecolumngrid

\appendix
\setcounter{secnumdepth}{2}
\setcounter{section}{0}
\numberwithin{equation}{section}
\setcounter{theorem}{0}
\setcounter{figure}{0}
\setcounter{table}{0}
\renewcommand{\thetheorem}{S\arabic{theorem}}
\renewcommand{\thefigure}{S\arabic{figure}}
\renewcommand{\thetable}{S\arabic{table}}
\renewcommand{\theHfigure}{supp.\arabic{figure}}
\renewcommand{\theHtable}{supp.\arabic{table}}
\renewcommand{\theHtheorem}{supp.\arabic{theorem}}

\section{Entropy tails and the endpoint argument}\label{app:tails}
Suppose distributions $Q^{(N)}$ obey $Q_q^{(N)}\le K B^q/q!$ for fixed finite $K,B$, after extension by zero outside their support. For large enough $q$ the envelope $a_q=KB^q/q!$ is below $e^{-1}$. The function $-x\ln x$ is increasing there, so
\begin{equation}
 \sup_N\sum_{q\ge Q}-Q_q^{(N)}\ln Q_q^{(N)}
 \le\sum_{q\ge Q}-a_q\ln a_q\longrightarrow0.
\end{equation}
The right side is summable by factorial decay. This proves entropy convergence from pointwise probability convergence for the construction and the number-sharp thinned distributions. For a coherent reduced-state limit, use the head/tail pinching \eqref{eq:headtail}; diagonal convergence is not enough on its own, but the same envelope controls the tail and the finite head converges to a pure state.

The finite-system stochastic bound has a separate endpoint at $\mu=1$. Write $\Pi_\mu(q)=e^{-\mu}\mu^q/q!$ for the Poisson probabilities. The increment of $f_\mu(q)=-\ln\Pi_\mu(q)$ is
\begin{equation}
 f_\mu(q)-f_\mu(q-1)=\ln(q/\mu),\qquad q\ge1.
\end{equation}
Define $a_q=\max(0,\ln(\mu/q))$ and $\widetilde f_\mu(q)=f_\mu(q)+\sum_{j=1}^q a_j$. Its increments are nonnegative, and the correction is at most $A(\mu)=\sum_{1\le j<\mu}\ln(\mu/j)$. Stochastic domination therefore gives
\begin{align}
 H(Q)&\le\mathbb E_Q f_\mu\le\mathbb E_Q\widetilde f_\mu\\
 &\le\mathbb E_{\Pi_\mu}\widetilde f_\mu\le H(\Pois(\mu))+A(\mu).
\end{align}
Near $\mu=1$, $A(\mu)=\max\{0,\ln\mu\}\to0$, covering sequences that approach the endpoint from above. At $m/\sqrt N\to2$, $\mu_{N,m}\to1$, so the bound gives the capacity upper limit $H(\Pois(1))$. The half-excited construction gives the matching lower limit. Appendix~\ref{app:sharp} obtains the sharp optimality boundary by resolving spin sectors.

\section{Poisson entropy comparison for the dark-state population}\label{app:poissonbound}
The complete recurrence and entropy argument are as follows.

Write a pure dark vector as $\sum_{q=0}^m\ket{v_q}_A\ket{D_r^q}_R$. The vector dark equation implies
\begin{equation}
 J_A^-\ket{v_q}=-\sqrt{(q+1)(r-q)}\ket{v_{q+1}}.\label{eq:recurrence}
\end{equation}
Hence $Q_q=\norm{v_q}^2$ satisfies
\begin{equation}
 (q+1)Q_{q+1}\le\mu_{N,m}Q_q.\label{eq:ratioineq}
\end{equation}
This linear inequality also holds for mixtures. Let $\Pi_\mu(q)=e^{-\mu}\mu^q/q!$. Equation~\eqref{eq:ratioineq} means $Q_q/\Pi_\mu(q)$ is nonincreasing, so $Q$ is stochastically dominated by $\Pi_\mu$: their normalized difference changes sign at most once, from positive to negative. For $0<\mu\le1$, $f(q)=-\ln\Pi_\mu(q)$ is nondecreasing. Relative entropy and stochastic ordering give
\begin{equation}
 S(\rho_R)\le H(Q)\le\mathbb E_Q f\le\mathbb E_{\Pi_\mu}f=H(\Pois(\mu)).\label{eq:poissonupper}
\end{equation}
The entropy comparison uses established stochastic-order results \cite{Johnson2007,Daly2016}.

\section{Angular-momentum coefficients and photon statistics}\label{app:cg}
For integer $j_1,j_2$ at zero magnetic number, nonzero combined spins $J$ satisfy triangle inequalities and even $j_1+j_2+J$. With $s=(j_1+j_2+J)/2$, the zero-magnetic-number squared Clebsch--Gordan coefficient is
\begin{equation}
 |\langle j_1,0;j_2,0\mid J,0\rangle|^2
 =(2J+1)\frac{(s!)^2(2s-2j_1)!(2s-2j_2)!(2s-2J)!}
 {(s-j_1)!^2(s-j_2)!^2(s-J)!^2(2s+1)!}.\label{eq:CGzero}
\end{equation}
The product-block calculation adds half-excited even-size Dicke clusters sequentially with \eqref{eq:CGzero}. Distinct intermediate spin paths occupy orthogonal multiplicity sectors; their probabilities, rather than their amplitudes, are added when forming $w_j$. Each coupling distribution is normalized as a numerical check.

Let $f_j(q)$ be \eqref{eq:Kj}, and $K_j=\sum_q f_j(q)$. The implemented output quantities are
\begin{equation}
 s=\sum_j\frac{w_j}{K_j},\qquad
 Q_q=\frac{\sum_j w_j f_j(q)/K_j^2}{s},\qquad
 \mean q=\frac{\sum_j w_j a_j/K_j}{sD}.\label{eq:spectralalgorithm}
\end{equation}
The two $K_j$ factors in the numerator are required by the exact orthogonal projection; omitting one would change the posterior state. For $M=0$, the factors are computed by
\begin{equation}
 f_j(0)=1,\qquad
 f_j(q+1)=f_j(q)\frac{(j-q)(j+q+1)}{(q+1)(r-q)},
\end{equation}
with zero beyond the ladder endpoint. The mean from $Q_q$ is checked against the closed expression in \eqref{eq:spectralalgorithm}. A bound $f_j(q)\le B^q/q!$ controls the omitted operator-series tail. For cutoff $Q$ and $B/(Q+2)<1$,
\begin{equation}
 \sum_{q>Q}\frac{B^q}{q!}\le
 \frac{B^{Q+1}}{(Q+1)!}\frac1{1-B/(Q+2)}.
\end{equation}
This controls truncation, not floating-point error.

For independent photon-weight checks, the matrix of $L^\dagger L$ in the fixed-$k$, block-symmetric basis indexed by $q$ has entries
\begin{align}
 B_{qq}&=(k-q)(m-k+q+1)+q(r-q+1),\\
 B_{q,q+1}&=\sqrt{(k-q)(m-k+q+1)(q+1)(r-q)}.
\end{align}
Its eigenvalues are $\ell(N-2k+\ell+1)$ and its first-component weights reproduce \eqref{eq:weights}. This tridiagonal diagonalization is separate from the factorial evaluation used by the detector formula.

\section{Entropy of a coherent ground--Dicke superposition}\label{app:vacuum}
The cross term between $\ket{G_A,G_R}$ and $\ket{d_k}$ survives the $A$ trace only when $A$ is also ground, namely at $q=k$. The reduced matrix of $\ket{\Psi_t}$ thus has diagonal $Q_t=t\delta_0+(1-t)p$ and only one extra off-diagonal pair at $(0,k)$ and $(k,0)$, of modulus
\begin{equation}
 b_k=\sqrt{t(1-t)p_k}.
\end{equation}
The trace distance from its dephased state is $b_k$. Finite-dimensional entropy continuity bounds the entropy difference by $h_2(b_k)+b_k\ln k$, for sufficiently small $b_k$. The factorial bound on $p_k$ makes this vanish faster than the growing logarithm, proving \eqref{eq:vacuumlimit}.

For $P=\Pois(\Lambda)$, differentiate the classical entropy at the mixture endpoint:
\begin{align}
 \left.\frac d{dt}H(t\delta_0+(1-t)P)\right|_{0^+}
 &=-\sum_q(\delta_{q0}-P_q)\ln P_q\\
 &=-\ln P_0-H(P)=\Lambda-H(P).
\end{align}
Strict positivity gives an improvement for small positive $t$. To prepare a chosen final mixture weight by filtering, choose initial ground/Dicke amplitude ratio $\sqrt{t p_0/(1-t)}$, since the Dicke input projects with amplitude $\sqrt{p_0}$. Its nonzero limiting $p_0$ ensures nonvanishing acceptance for fixed $t$.


\section{Detailed proofs of the main-text results}\label{app:proofs}
\subsection{Angular-momentum projection identity}
For a total-spin lowest-weight state with total spin $J$ and reservoir spin $j_R=r/2$, the projected reservoir excitation is
\begin{equation}
 \mean q=\frac{j_A(j_A+1)-(J-j_R)(J-j_R+1)}{2(J+1)}.\label{eq:lande}
\end{equation}
We first establish an angular-momentum identity used in the population and conversion bounds, then prove the Dicke construction and the main resource inequalities.

For $J>0$, Eq.~\eqref{eq:lande} follows from the angular-momentum projection formula for $\langle J_R^z\rangle$ at magnetic number $-J$, with $q=J_R^z+j_R$. The only $J=0$ case has $j_A=j_R$; rotational invariance gives $\langle J_R^z\rangle=0$ and $\langle q\rangle=j_R$, also as in Eq.~\eqref{eq:lande}.

To obtain the sharp maximum in Eq.~\Maineqref{eq:sharpmean}, fix the total excitation $k=N/2-J$, where $0\le k\le m$. At fixed $J$, Eq.~\eqref{eq:lande} increases with $j_A$ and is maximized by $j_A=m/2$. Substitution gives
\begin{equation}
 \max_{j_A}\langle q\rangle=\frac{k(m-k+1)}{N-2k+2}.
\end{equation}
The operator $q$ commutes with $J_A^2$ and total $J^z$ and acts as the identity on addressed multiplicity spaces. Its expectation in a dark state therefore has no cross terms between distinct $j_A$, $J$, or multiplicity labels. Every dark density matrix gives a convex combination of the sector means. Maximizing over $k$ proves Eq.~\Maineqref{eq:sharpmean}, and a block-symmetric dark vector realizes each candidate maximum. This argument includes the equal-partition singlet.

\subsection{Proof of Theorem~\Mainref{thm:construction}: matching Poisson construction}
\begin{proof}[Detailed proof]
For every fixed $q$, \Maineqref{eq:pq} tends to $\lambda/(q+1)$. Uniformly over its finite support the numerator is at most $C_m$, while $r-q\ge N-2m$. Along the stated scaling, for a constant $B$ independent of $N$,
\begin{equation}
 \frac{p_q}{p_0}\le\frac{B^q}{q!}.
\end{equation}
The summable factorial envelope permits dominated convergence of the normalization and gives $p_0\to e^{-\lambda}$. It also gives total-variation convergence. For sufficiently large $q$, $a_q=B^q/q!<e^{-1}$; on that tail $-p_q\ln p_q\le-a_q\ln a_q$. The latter is summable, proving entropy convergence by dominated convergence. For $c\le c_*$, choosing $\beta=1/2$ attains the upper limit \Maineqref{eq:capacity}.
\end{proof}

\subsection{Proof of Theorem~\Mainref{thm:population}: uniform addressed-population restriction}
\begin{proof}[Detailed proof]
Decompose $A$ into spin irreducible representations $j_A\le m/2$, including multiplicities, and couple each to $j_R=r/2$. Every resulting total spin obeys $J\ge j_R-j_A\ge0$, including the $J=0$ singlet when $r=m$ and $j_A=m/2$. In a spin-$J$ irrep the kernel of total lowering contains only the lowest-weight vector $M=-J$. Its total excitation number is $n=N/2-J\le m$. Coherence between dark irreps does not enlarge this excitation support.

On symmetric $R$ put $q=J_R^z+r/2$. The eigenvalue identity and $q\le m$ give
\begin{equation}
 J_R^+J_R^-=q(r-q+1)\ge(N-2m+1)q.\label{eq:qbound}
\end{equation}
For every pure dark vector $J_R^-\ket\psi=-J_A^-\ket\psi$, so the squared norms agree. Linearity gives the same expectation equality for dark density matrices. Since $\norm{J_A^-}^2=C_m$ on the full $m$-qubit space, $\mean q\le\mu_{N,m}$.

Dephasing $\rho_R$ in its nondegenerate Dicke-number basis cannot lower entropy. For any distribution $Q$ on nonnegative integers with mean at most $\mu$, relative entropy against the geometric law $G_\mu(q)=\mu^q/(1+\mu)^{q+1}$ yields
\begin{align}
 H(Q)&\le-\sum_q Q_q\ln G_\mu(q)\\
 &\le\ln(1+\mu)+\mu\ln(1+1/\mu)=g(\mu).
\end{align}
The case $\mu=0$ follows directly. This proves \Maineqref{eq:geometric}. Finally $\mu_{N,m}\to0$ and $g(\mu_{N,m})\to0$ when $m=o(\sqrt N)$.
\end{proof}

\subsection{Proof of Proposition~\Mainref{prop:cluster}: order-matching cluster construction}
\begin{proof}[Detailed proof]
Apply Theorem~\Mainref{thm:construction} to the active $d$ atoms versus a symmetric block $B$ of the other $N-d$ atoms. Its $B$ excitation $q$ tends to $\Pois(\alpha^2c^2/4)$, with uniform factorial tails. Split $B$ into the $m-d$ addressed spectators and $r$ atoms of $R$. Conditional on $q$, the probability that $\ell$ excitations lie in $R$ is
\begin{equation}
 h(\ell\mid q)=\frac{\binom r\ell\binom{m-d}{q-\ell}}{\binom{N-d}q}.\label{eq:hypergeom}
\end{equation}
The expected spectator excitation is $\mean q(m-d)/(N-d)\to0$. Thus $R$'s thinned excitation approaches the same Poisson law. Since $\ell\le q$, its tails inherit uniform factorial probability and entropy control. Fixed total excitation and symmetry make this distribution the reduced spectrum of $R$, proving \Maineqref{eq:cluster}. Relabelling spectators does not change the filter acceptance.
\end{proof}

\subsection{Proof of Theorem~\Mainref{thm:finite}: finite-size conversion bound}
\begin{proof}[Detailed proof]
At fixed addressed magnetic number $M$, decompose the input into spin $j$ and multiplicity labels. Its total spin-$j$ population is $w_j$. The Gram operator is diagonal with eigenvalue
\begin{align}
 K_j&=\sum_{q=0}^{j+M}f_j(q),\label{eq:Kj}\\
 f_j(q)&=\frac{\prod_{s=0}^{q-1}(j+M-s)(j-M+s+1)}{q!\fall r q},\qquad f_j(0)=1.
\end{align}
Every existing ladder factor $j(j+1)-(M-s)(M-s-1)$ increases with $j$, and the support grows. Thus $K_j$ is nondecreasing. Equation~\eqref{eq:successK} reweights the input populations as
\begin{equation}
 w'_j=\frac{w_j/K_j}{\sum_lw_l/K_l}.\label{eq:posteriorj}
\end{equation}
Coherences between addressed irreps do not contribute to acceptance or the mean $q$, because the relevant compressed operators are diagonal in $j$ and identity on multiplicities.

All projected components at this fixed excitation number have total spin $J=r/2-M$. The standard identity \eqref{eq:lande} therefore gives
\begin{equation}
 \mean q_j=\frac{a_j}{D},\qquad
 a_j=j(j+1)-M(M-1)=(j+M)(j-M+1).\label{eq:sectorq}
\end{equation}
The increasing sequence $a_j$ and decreasing sequence $1/K_j$ have nonpositive covariance:
\begin{equation}
 2\Cov_w(a,1/K)=\sum_{j,l}w_jw_l(a_j-a_l)(K_j^{-1}-K_l^{-1})\le0.\label{eq:covariance}
\end{equation}
Hence $\sum_jw'_ja_j\le\sum_jw_ja_j=a_{\rm in}$, proving the mean bound for general mixed inputs. Fixed total excitation makes $\rho_R$ diagonal in $q$, although dephasing would suffice. The geometric entropy argument of Theorem~\Mainref{thm:population} proves \Maineqref{eq:finitebound}.

For the depth bound, every pure component in a $d$-producible decomposition must itself lie in the fixed-$k$ subspace, since positivity leaves no probability outside it. A product of clusters with sharp total excitation has each cluster at sharp $k_b$: its total number variance is the sum of nonnegative cluster variances. Thus $\mean{J_b^-}=0$ and cross-cluster contributions vanish. For a size-$n_b$ cluster,
\begin{equation}
 \mean{J_b^+J_b^-}\le k_b(n_b-k_b+1)\le\left\lfloor\frac{(n_b+1)^2}{4}\right\rfloor.
\end{equation}
For arbitrary $d$, use $\lfloor(n+1)^2/4\rfloor/n\le(d+2+1/d)/4$, since $n+2+1/n$ is nondecreasing for $n\ge1$. If $d$ is even, even $n\le d$ gives $(n+2)/4\le(d+2)/4$, whereas odd $n\le d-1$ gives $(n+2+1/n)/4\le(d+2)/4$. Summing the cluster estimates and taking convex mixtures proves \Maineqref{eq:parity}. For $d=1$, every pure product has definite single-site occupations, so $a_{\rm in}=\sum_i\mean{n_i}=k$.
\end{proof}


\section{Proof of Theorem~\Mainref{thm:depth}: arbitrary-depth passive-filter restriction}\label{app:depthproof}
The following construction represents the complete dark subspace allowed by the model. It gives the normalization and entropy control used in Theorem~\Mainref{thm:depth}.

\subsection{Exact graph representation of the full dark subspace}
Assume $r\ge m$, as holds for all sufficiently large systems under Theorem~\Mainref{thm:depth}. Write $J=J_A^-$ and use the Dicke basis $\ket q_R=\ket{D_r^q}$. Define a linear map
\begin{align}
 T v&=\sum_{q=0}^{m}O_qv\otimes\ket q_R,\label{eq:T}\\
 O_q&=\frac{(-J)^q}{\sqrt{q!\fall r q}},&
 \fall r q&=r(r-1)\cdots(r-q+1),&O_0&=I.\label{eq:O}
\end{align}
The recurrence \eqref{eq:recurrence} proves $LT=0$. Conversely every dark vector has this form, and the $q=0$ component makes $T$ injective. The boundary closes because $J^{m+1}=0$. The earlier excitation-support proof excludes additional dark vectors above $q=m$. Thus $T$ parametrizes the entire allowed kernel, including all addressed irreps and multiplicities.

The positive graph Gram operator and orthogonal projector are
\begin{equation}
 K=T^\dagger T=\sum_{q=0}^m O_q^\dagger O_q\ge I,
 \qquad P=T K^{-1}T^\dagger.\label{eq:projector}
\end{equation}
For an input $\ket\psi_A\ket0_R$,
\begin{equation}
 P(\ket\psi\ket0)=TK^{-1}\ket\psi,\qquad
 s=\bra\psi K^{-1}\ket\psi.\label{eq:successK}
\end{equation}
In particular, replacing the projected state by $T\ket\psi$ would generally be wrong.

Set $B_N=C_m/(r-m+1)$. The norm of $J$ gives
\begin{equation}
 \norm{O_q}\le\frac{B_N^{q/2}}{\sqrt{q!}},\qquad
 I\le K\le e^{B_N}I,\qquad \norm T\le e^{B_N/2}.\label{eq:Kbounds}
\end{equation}
Consequently $s\ge e^{-B_N}$ for every input, also for mixed inputs by linearity. Since $B_N$ stays bounded in the theorem, rare conditioning cannot hide the missing resource.

\subsection{Uniform product-state estimates for depth-constrained inputs}
First consider a pure cluster product $\ket\psi=\bigotimes_b\ket{\psi_b}$, with $n_b\le d$ and $\sum_b n_b=m$. Put
\begin{equation}
 A=\frac J{\sqrt r},\quad z=\bra\psi A\ket\psi,\quad
 \delta_-=\norm{(A-z)\psi},\quad
 \delta_+=\norm{(A^\dagger-\bar z)\psi}.
\end{equation}
Cross-cluster centered correlations vanish. A size-$n_b$ lowering or raising operator has norm at most $n_b$, so
\begin{equation}
 \delta_-^2\le\frac{\sum_b n_b^2}{r}\le\frac{md}{r},
 \qquad
 \delta_+^2\le\frac{\sum_b n_b^2}{r}\le\frac{md}{r}.\label{eq:bothresiduals}
\end{equation}
The same bounds hold uniformly over inhomogeneous complex cluster states. Both residuals vanish. The adjoint estimate is necessary because $K$ contains raising as well as lowering powers.

Choose a common $M_0\ge\max(\norm A,|z|,1)$, bounded independently of the input and system size. For each fixed integer $q$, telescoping gives
\begin{align}
 \norm{(A^q-z^q)\psi}&\le qM_0^{q-1}\delta_-,\\
 \norm{((A^\dagger)^q-\bar z^{\,q})\psi}&\le qM_0^{q-1}\delta_+.
\end{align}
Applying the first estimate and then the second yields, at fixed $q$,
\begin{equation}
 \norm{(A^\dagger)^q A^q\psi-|z|^{2q}\psi}
 \le qM_0^{2q-1}(\delta_-+\delta_+)\longrightarrow0,\qquad q\ge1,
\end{equation}
uniformly over the cluster products. For fixed $q$, $r^q/\fall r q\to1$. Truncate the sum defining $K$ at a fixed cutoff, use these finite-power estimates, and then remove the cutoff using \eqref{eq:Kbounds}. The scalar exponential has a uniform factorial tail as well. Therefore
\begin{equation}
 \norm{K\psi-e^{|z|^2}\psi}\longrightarrow0.\label{eq:Kscalar}
\end{equation}
This is uniform even though $z$ can depend on $N$ and the input: it stays in a fixed compact disk. Since $\norm{K^{-1}}\le1$, the identity
\begin{equation}
 K^{-1}\psi-e^{-|z|^2}\psi
 =e^{-|z|^2}K^{-1}(e^{|z|^2}I-K)\psi\label{eq:inversecontrol}
\end{equation}
controls the inverse normalization.

\subsection{Posterior mixture, entropy convergence, and completion of the proof}
The same fixed-power and factorial-tail argument gives
\begin{equation}
 T\psi-\psi\otimes\sum_{q=0}^m\frac{(-z)^q}{\sqrt{q!}}\ket q_R\longrightarrow0
\end{equation}
in Hilbert-space norm, uniformly over the inputs. Combining this with \eqref{eq:inversecontrol},
\begin{equation}
 TK^{-1}\psi-e^{-|z|^2}\psi\otimes\sum_{q=0}^m\frac{(-z)^q}{\sqrt{q!}}\ket q_R\longrightarrow0.
\end{equation}
Thus $s-e^{-|z|^2}\to0$, and the normalized accepted vector approaches $\ket\psi\otimes\ket{-z}_R$, with the normalized truncated coherent state understood in the low-excitation Dicke-to-Fock embedding. This is a representation limit of $R$, not an added physical oscillator.

Norm convergence alone would not control entropy in increasing dimension. If $v=K^{-1}\psi$, the accepted number probabilities satisfy
\begin{equation}
 Q_q=\frac{\norm{O_qv}^2}{s}\le e^{B_N}\frac{B_N^q}{q!}.\label{eq:uniformtail}
\end{equation}
This envelope has uniformly vanishing probability and Shannon-entropy tails. Fix a head $q<Q$ and pinch the reduced state into head and tail, with tail weight $t$. Then
\begin{equation}
 S(\rho_R)\le h_2(t)+(1-t)S(\rho_{\rm head})+tS(\rho_{\rm tail}).\label{eq:headtail}
\end{equation}
For $Q\ge1$, the limiting coherent head includes its vacuum probability, at least $e^{-M_0^2}$, so for all sufficiently large systems its actual weight is at least $e^{-M_0^2}/2$, uniformly over inputs. Head normalization is therefore uniformly safe. At fixed $Q$, uniform finite-dimensional continuity and the product limit make the head entropy vanish. Dephasing the tail bounds
\begin{equation}
 tS(\rho_{\rm tail})\le-\sum_{q\ge Q}Q_q\ln Q_q+t\ln t,
\end{equation}
which vanishes uniformly as $Q\to\infty$ by \eqref{eq:uniformtail}. Taking the large-system limit first proves vanishing pure-state output entanglement.

For a mixed $d$-producible input, decompose it into the pure cluster products above. Filtering changes their weights to posterior weights proportional to their acceptances. Every component has the same uniform entropy upper bound tending to zero. The convex roof therefore gives
\begin{equation}
 \EF(\rho_{\rm out})\le\sum_a w_a^{\rm post}E(\psi_a^{\rm out})\longrightarrow0.
\end{equation}
No fixed number of components or common cluster partition is needed. This completes the proof of Theorem~\Mainref{thm:depth}.


\section{Proof of the finite-time transfer bound}\label{app:finitetimeproof}
\subsection{Uniform finite-time transfer on the full addressed space}
The previous estimate extends beyond symmetric addressed inputs. Assume $r\ge m\ge1$, and let $\mathcal H_{\le m}$ denote the reachable symmetric-$R$ subspace with at most $m$ total excitations. On this invariant space, every nonzero eigenvalue of $L^\dagger L$ is at least
\[
 \Delta_{\rm unif}=N-2m+2.
\]
Indeed a total-spin vector with $n\le m$ excitations has $M=n-N/2\le0$. If it is bright, write $J=-M+\ell$ with integer $\ell\ge1$. Its eigenvalue is $\ell(N-2n+\ell+1)\ge N-2m+2$. The bound is attained by $n=m$, $\ell=1$, and $j_A=m/2$, so it is the exact gap on this reachable space. For $r>m$, the smaller gap $N-2m$ of the untruncated symmetric-$R$ space belongs to a first bright vector with $m+1$ excitations and is inaccessible from the prescribed initial state. At $r=m$, the $J=0$ irrep has no bright vector: the untruncated positive gap is instead $2$, equal to the reachable gap.

For any pure initial addressed state, let $P_\infty$ and $P_T$ be the ideal and time-$T$ no-photon probabilities, and let $\ket{\phi_\infty}$ and $\ket{\phi_T}$ be the normalized outputs. Spectral orthogonality of dark and bright components gives
\begin{align}
 0\le P_T-P_\infty&\le(1-P_\infty)e^{-\gamma\Delta_{\rm unif}T},\\
 |\langle\phi_\infty|\phi_T\rangle|^2&=P_\infty/P_T,\\
 D(\phi_T,\phi_\infty)&=\sqrt{1-P_\infty/P_T}
 \le e^{B/2}e^{-\gamma\Delta_{\rm unif}T/2},\label{eq:uniformtime}
\end{align}
where $D=\tfrac12\|\cdot\|_1$ and $P_\infty\ge e^{-B}$, $B=C_m/(r-m+1)$. The reduced $R$ dimension is only $m+1$. If $\bar\delta=e^{B/2}e^{-\gamma\Delta_{\rm unif}T/2}\le m/(m+1)$, entropy continuity \cite{Audenaert2007} and trace-distance contraction imply
\[
 |E(\phi_T)-E(\phi_\infty)|\le h(\bar\delta)+\bar\delta\ln m.
\]
The condition on $\bar\delta$ ensures the right-hand side increases over the possible reduced-state distances; for earlier times use the trivial entropy bound $\ln(m+1)$.

\begin{corollary}[Finite-time shallow-input restriction]
Under the input-depth theorem's assumptions, its conclusion also holds for ideal finite-time filtering whenever
\[
 \gamma(N-2m+2)T_N-2\ln\ln(m+1)\longrightarrow+\infty.
\]
In particular $T_N=(2+\epsilon)\ln\ln(m+1)/[\gamma(N-2m+2)]$ suffices asymptotically for any fixed $\epsilon>0$.
\end{corollary}
\begin{proof}[Proof of the finite-time shallow-input corollary]
The time condition gives $\bar\delta\ln m\to0$ with bounded $B$. The ideal output entropies of all pure depth-constrained product components vanish uniformly, so the same holds at time $T_N$. For a mixed input, use its actual finite-time posterior weights on these pure components and convexity of $\EF$. No continuity assertion for a mixed marginal entropy is needed.
\end{proof}
The collective-spin spectrum and entropy continuity transfer the resource bound to finite-time ideal filtering under the single-channel dynamics assumed here. Direct computational-basis diagonalization checks the gap and time-dependent bounds in 24 cases with $m=1,\ldots,6$; see \texttt{finite\_time\_uniform\_audit.py}.


\section{Photon-statistics derivation and proof of Theorem~\Mainref{thm:efficiency}}\label{sec:detection}
In a fixed total-spin irrep, collective decay preserves $J$ and lowers $M$ to $-J$. For the Dicke input of \Maineqref{eq:dk}, put $J=N/2-k+\ell$. Exactly $\ell$ photons are then emitted. The initial Clebsch--Gordan weights are
\begin{equation}
 w_\ell=\frac{(N-2k+2\ell+1)(m-k+\ell)!(N-2k+\ell)!k!r!}
 {(N-k+\ell+1)!(k-\ell)!(m-k)!\ell!(r-k+\ell)!},
 \quad 0\le\ell\le k.\label{eq:weights}
\end{equation}
This follows by inserting $j_A=m/2$, $M_A=k-m/2$, $j_R=r/2$, $M_R=-r/2$ into the standard factorial expression for angular-momentum addition. The Racah sum has a single nonzero term because $M_R=-j_R$. Independently, these weights are the squared first components of eigenvectors of the fixed-$k$ tridiagonal $L^\dagger L$ matrix; its eigenvalues are $\ell(N-2k+\ell+1)$. In particular $w_0=p_0$. The distributions $w_\ell$ and $p_q$ describe emitted photons and dark-state Schmidt excitations respectively and differ at finite $N$.

Their consecutive ratio is
\begin{equation}
 \frac{w_{\ell+1}}{w_\ell}=
 \frac{N-2k+2\ell+3}{N-2k+2\ell+1}
 \frac{(m-k+\ell+1)(N-2k+\ell+1)(k-\ell)}
 {(N-k+\ell+2)(\ell+1)(r-k+\ell+1)}.\label{eq:wratiop}
\end{equation}
At the scaling of Theorem~\Mainref{thm:construction}, this tends to $\lambda/(\ell+1)$ for fixed $\ell$, with a uniform bound $B'/(\ell+1)$ over the support. The normalization and factorial-tail argument therefore gives $w\to\Pois(\lambda)$ in total variation.

With independent per-photon efficiency $\eta$, no dark counts and infinite filtering time, no-click acceptance and target fidelity are
\begin{equation}
 P_\nc=\sum_\ell w_\ell(1-\eta)^\ell,
 \qquad F=\frac{w_0}{P_\nc}.\label{eq:detector}
\end{equation}
After $\ell>0$ emissions the remaining total excitation differs from that of $\ket{d_k}$, so those components do not contribute to its target overlap. Missed photons cannot be treated as a pure no-emission trajectory. The thinning and no-click formulas follow the established photon-counting framework of Hotter et al.\ \cite{Hotter2025}. In the scaling limit,
\begin{equation}
 P_\nc\to e^{-\eta\lambda},\qquad
 F\to e^{-(1-\eta)\lambda}.\label{eq:detectorlimit}
\end{equation}

\subsection{Proof of Theorem~\Mainref{thm:efficiency}: finite-efficiency entanglement witness}
Let a target pure state have largest Schmidt probability $s$. Its overlap with any separable state is at most $s$. For an arbitrary pure $\ket\phi$, denote its largest Schmidt probability by $t$, and choose its nearest product vector $\ket{ab}$, with squared overlap $t$. The pure-state trace distance and measurement-contraction bound imply
\begin{equation}
 F_\phi\le s+\sqrt{1-t}\le s+\sqrt{E(\phi)},
\end{equation}
because $E(\phi)\ge-\ln t\ge1-t$. Apply this to every decomposition of a mixed state and use Jensen's inequality. Taking the infimum over decompositions yields the elementary witness
\begin{equation}
 \EF(\rho)\ge\max(0,F-s)^2.\label{eq:witness}
\end{equation}
This fidelity bound is a quantitative entanglement witness \cite{Guhne2007}. For $0<\lambda\le1$, the factorial convergence of $p_q$ implies $s\to e^{-\lambda}$, including the tied mode at $\lambda=1$. Equations~\eqref{eq:detectorlimit} and \eqref{eq:witness} prove Theorem~\Mainref{thm:efficiency}. For $\lambda>1$, the witness can fail to detect entanglement.

\section{Finite-time, coupling, and hardware analyses}
\subsection{Ideal finite-time filtering}
For perfect detection the no-jump generator is $-\gamma L^\dagger L/2$. For $r\ge m$ and $1\le k\le m$, the smallest positive eigenvalue of $L^\dagger L$ in the fixed-$k$, block-symmetric sector is
\begin{equation}
 \Delta=N-2k+2.
\end{equation}
The vacuum case $k=0$ is already dark and has no bright eigenvalue. For $k\ge1$, the unwanted no-jump norm squared is at most $(1-p_0)e^{-\gamma\Delta T}$. Therefore
\begin{equation}
 1-F_T\le\frac{1-p_0}{p_0}e^{-\gamma\Delta T}.\label{eq:finitetime}
\end{equation}
This estimate sets the filtering timescale for the atom-only ideal generator; cavity dynamics are treated separately below.

\subsection{Finite-time convergence}
The dark-space projection is reached uniformly over addressed inputs at a rate set by the exact bright-state gap on the reachable sector. In particular, for any fixed $\epsilon>0$, the depth restriction remains valid after a filtering time
\begin{equation}
 T_N=(2+\epsilon)\,\frac{\ln\ln(m+1)}{\gamma(N-2m+2)}.
\end{equation}
The spectral-gap derivation and entropy-continuity estimate are given in Appendix~\ref{app:finitetimeproof}.


\subsection{Unequal block amplitudes and approximate darkness}
Assume $r\ge m$. For positive block amplitudes $a,b$, divide the jump by $b$ and write $L_\alpha=\alpha J_A^-+J_R^-$, $\alpha=a/b$. Its kernel is related to the equal-coupled kernel by an invertible excitation-diagonal transformation on $A$, preserving total-excitation support. The known state ratio acquires $\alpha^2$, and the geometric argument gives
\begin{equation}
 \EF(\rho)\le S(\rho_R)\le g\!\left(\frac{\alpha^2C_m}{N-2m+1}\right).\label{eq:weighted}
\end{equation}
Thus a fixed nonzero amplitude ratio preserves the population exponent $1/2$. This extension treats a common amplitude ratio within each block. Variation among couplings inside $R$ requires a model that resolves the corresponding nonsymmetric reservoir sectors.

If a state remains in the symmetric-$R$, at-most-$m$ total-excitation subspace but has residual brightness $\epsilon=\Tr(\rho L_\alpha^\dagger L_\alpha)$, the Hilbert--Schmidt triangle inequality on $L_\alpha\sqrt\rho$ gives
\begin{equation}
 \sqrt{\mean{J_R^+J_R^-}}\le\alpha\sqrt{C_m}+\sqrt\epsilon,
 \qquad S(\rho_R)\le g\!\left(\frac{(\alpha\sqrt{C_m}+\sqrt\epsilon)^2}{N-2m+1}\right).\label{eq:approx}
\end{equation}
Under these support conditions, $m=o(\sqrt N)$ and $\epsilon=o(N)$ force the entanglement upper bound to zero.

\subsection{Retaining the cavity}
Consider a resonant Tavis--Cummings cavity with
\begin{equation}
 H=g(a^\dagger L+aL^\dagger),\qquad\kappa\mathcal D[a].\label{eq:cavity}
\end{equation}
The joint target $\ket{d_k}\ket{0_c}$ remains exactly dark. General limits of adiabatic elimination and the role of cavity excitations are established \cite{Chaparro2026}; we calculate their consequences for this resource construction.

Exact retained-cavity cases at $N=100,400,1600$, $m=\sqrt N$, $k=m/2$, with $g=1$ and fixed $\kappa=10$, recover the ideal dark projection probability. Their amplitude filtering gaps are all $2.5$, whereas elimination predicts $18.4$, $76.4$ and $312.4$. With $\kappa=10\sqrt N$, retained gaps become $1.9132$, $3.9783$ and $8.1414$, close to the eliminated estimates $1.84$, $3.82$ and $7.81$. These are dimensionless computed values, not hardware measurements.

The bottleneck is already visible in the $\ell=1$ total-spin sector, with the effective no-jump matrix
\begin{equation}
 H_{\rm eff}^{(1)}=
 \begin{pmatrix}0&g\sqrt{N-2k+2}\\g\sqrt{N-2k+2}&-i\kappa/2\end{pmatrix}.
\end{equation}
In the underdamped regime both amplitudes decay at $\kappa/4$. The sector has asymptotic weight $\lambda e^{-\lambda}$ and therefore sets a finite cavity filtering timescale. General time--entanglement trade-offs are known \cite{Pocklington2024}; our calculation evaluates this constraint for the present model.

\subsection{Exact local-loss constraint on the joint target yield}
Add unmonitored local relaxation $\gamma_{\rm loc}\sum_i\mathcal D[\sigma_i^-]$, start with precisely $k$ total excitations and monitor cavity output with any efficiency. For the normalized accepted \emph{joint atom--cavity} state,
\begin{equation}
 P_\nc(T)F_{d_k,0_c}(T)=p_0e^{-\gamma_{\rm loc}kT}.\label{eq:yield}
\end{equation}
To prove it, use the target projector on the unnormalized no-click density matrix. It commutes with $H$ because $H$ annihilates the target. Cavity loss also annihilates it. A recycling term could feed the target only from more than $k$ excitations, absent by the monotone excitation support. Finally $\sum_i n_i=k$ on the target, so the local anticommutator contributes exactly $-\gamma_{\rm loc}k$ times its population. The initial target population is $p_0$, proving \eqref{eq:yield} independently of detector efficiency and elimination.

This identity concerns the joint atom--cavity target; tracing out residual cavity photons defines a separate atom-only fidelity. At $k\propto\sqrt N$, a nonvanishing joint yield needs $\gamma_{\rm loc}kT=O(1)$. Fixed positive local loss and a filtering time bounded below independent of $N$ make the yield vanish. With $\kappa$ scaled as $g\sqrt N$, the computed clock scale is $T\propto1/(g\sqrt N)$.

\begin{figure}[tb]
\centering\includegraphics[width=\linewidth]{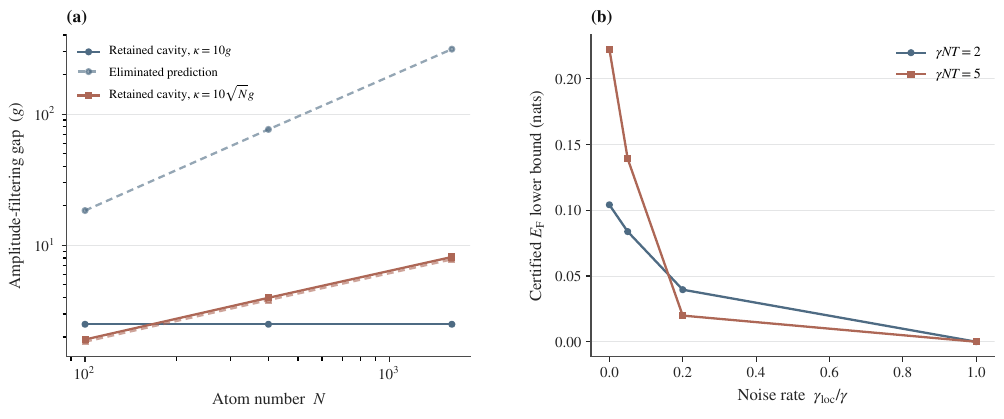}
\caption{Finite-cavity and local-noise calculations. (a) The retained-cavity amplitude filtering gap versus the atom-only elimination prediction, for fixed or scaled linewidth. (b) A finite-noise $\EF$ witness for full-qubit conditional dynamics with $N=7$, $m=3$, $k=2$, and $\eta=0.9$; the plotted series have $\gamma NT=2$ and $5$. Local relaxation and projector dephasing have equal rates. A zero witness value means the chosen witness fails, not that the state is separable.}
\label{fig:hardware}
\end{figure}


\section{Global capacity and two exact optimality boundaries}\label{app:sharp}

Fix $m/\sqrt N\to c\in(0,\infty)$ and put $\Lambda=c^2/4$. We prove the upper bound in Eq.~\eqref{eq:capacity} on the closed interval $0<c\le c_*$ and a strict improvement in the limiting lower bound at every $c>c_*$. The optimization includes every addressed spin and multiplicity.

\paragraph{From arbitrary dark states to Poisson mixtures.}
For $r\ge m$, the range of the graph map $T$ in Eq.~\eqref{eq:T} is the full allowed dark space. Given a normalized dark vector $Tv$, prepare the addressed state $Kv/\|Kv\|$ with $R$ in vacuum. Equation~\eqref{eq:successK} gives the unnormalized projected vector $Tv/\|Kv\|$. Thus the normalized output is the prescribed dark state. More generally, the vacuum-input projection $V=TK^{-1}$ is a bijection onto the dark space. Pulling a dark density matrix back by $V^{-1}$ and normalizing it gives an addressed input with exactly that conditional output. The uniform acceptance bound in Eq.~\eqref{eq:Kbounds} applies at every fixed $c$.

In the addressed spin basis $\ket{j,M,a}$, $a$ indexing multiplicity, each $O_q^\dagger O_q$ is diagonal. The diagonal of the output reservoir is a convex mixture of normalized sector laws, with their posterior weights. Excitation coherences can enter the reservoir off-diagonals. For $x_{jM}=(j+M)(j-M+1)/r$, the normalized sector law approaches $P_{x_{jM}}=\Pois(x_{jM})$ uniformly in the sector at each fixed $q$. Indeed, the unnormalized $q$th weight is a product of $q$ ladder factors. At step $s<q$ its numerator divided by $r$ differs from $x_{jM}$ by $[2Ms-s(s+1)]/r=O_q(m/r)$. The denominator gives $(s+1)(1-s/r)$. The bound $B^q/q!$ for a common finite $B$ controls normalization and the entropy tail, including terminated ladders. The full finite-sector identities are given in Appendix~\ref{sec:globalfrontier}. As $\max x_{jM}=C_m/r\to\Lambda$, along a subsequence the posterior intensity measures converge weakly to a probability measure $\nu$ on $[0,\Lambda]$. The limiting number law and entropy satisfy
\begin{equation}
 Q(q)=\int_0^\Lambda P_x(q)\,d\nu(x),\qquad
 \lim H(Q^{(N)})=H(Q).
\end{equation}
The factorial envelope justifies the entropy limit by Appendix~\ref{app:tails}. Taking subsequences of near-maximizers bounds the capacity limsup by the largest such number entropy, since $\EF(\rho)\le S(\rho_R)\le H(Q^{(N)})$ for every state.

\subsection{Achievability and optimality at arbitrary addressing scale}\label{app:globalmix}
Write $Q_\nu(q)=\int P_x(q)\,d\nu(x)$ and $C(\Lambda)=\max_\nu H(Q_\nu)$, with $\nu$ ranging over probability measures on $[0,\Lambda]$. The interval is compact, and $Q_\nu(q)\le\Lambda^q/q!$ holds uniformly in $\nu$. Each coordinate is continuous for weak convergence of the measures. The factorial entropy-tail bound of Appendix~\ref{app:tails} therefore makes $H(Q_\nu)$ continuous and the maximum exists. The preceding sector argument gives $\limsup\mathcal C_F\le C(\Lambda)$.

\paragraph{Pure-state realization.}
Take $k=\lfloor m/2\rfloor$ and $M=k-m/2$. For an atomic measure $\nu=\sum_i t_i\delta_{x_i}$ with distinct nodes, select one allowed spin $j_i$ for each $x_i$ so that $x_{j_i M}\to x_i$. The allowed spins run in unit steps from $|M|$ to $m/2$. The first intensity is zero, the last tends to $\Lambda$, and adjacent intensities differ by $(2j+2)/r=O(m/r)$. This covers both parities of $m$ and makes distinct nodes distinguishable for all sufficiently large $N$. Choose one multiplicity vector $a_i$ for each spin. With $K_i$ its eigenvalue of the Gram operator $K=T^\dagger T$, prepare the normalized addressed vector
\begin{equation}
 \ket{\psi_N}=\sum_i\sqrt{\frac{t_i K_i}{\sum_\ell t_\ell K_\ell}}\,
                 \ket{j_i,M,a_i}.
\end{equation}
The vacuum-input projection is $TK^{-1}$, so the accepted sector weights are exactly $t_i$ and its probability is $1/\sum_i t_iK_i\to1/\sum_i t_i e^{x_i}$. Each reservoir number $q$ is paired with addressed magnetic number $M-q$; different $q$ have orthogonal partners. For a given $q$, distinct $j_i$ also have orthogonal addressed partners. Hence the Schmidt probabilities of this pure output are precisely $\sum_i t_i p_{j_i M}(q)$. Their entropy converges to $H(Q_\nu)$ by the same tail bound. Atomic measures are weakly dense, giving the matching liminf along every sequence $m/\sqrt N\to c$. Limiting acceptance is at least $e^{-\Lambda}$ for each such fixed $\Lambda$. The argument also gives the same asymptotic supremum for $S(\rho_R)$.

\paragraph{Uniqueness, finite support, and a test of any proposed preparation.}
Shannon entropy is strictly concave in the number law. That law determines $\nu$ because its factorial moments are $\int x^n d\nu(x)$ and polynomials are dense in the continuous functions on a compact interval. Consequently the maximizing intensity law is unique. Its state realization need not be unique.

For a trial $\nu\ne\delta_0$ let $b_q=-\ln Q_\nu(q)$ and $F_\nu(x)=\sum_q P_x(q)b_q$. Some $a>0$ carries mass $p=\nu([a,\Lambda])>0$, so $Q_\nu(q)\ge p e^{-\Lambda}a^q/q!$. In particular $b_q=O(1+q\ln(q+1))$ and $F_\nu$ extends to an entire function of $x$. Relative entropy gives the computable bounds
\begin{equation}
 H(Q_\nu)\le C(\Lambda)\le\max_{0\le x\le\Lambda} F_\nu(x).
 \label{eq:allcdual}
\end{equation}
The optimizer cannot be $\delta_0$ since $h(\Lambda)>0$. Varying $\nu$ toward $\delta_x$ at a maximizing law $\nu_*$ gives $F_{\nu_*}(x)-H(Q_{\nu_*})\le0$. Differentiation under the sum is justified by the above bound on $b_q$, since for mixture weights below $1/2$ the current output probabilities are at least $Q_{\nu_*}(q)/2$. Conversely this inequality suffices by Eq.~\eqref{eq:allcdual}. Equality holds everywhere on the support by continuity and $\int F_{\nu_*}d\nu_*=H(Q_{\nu_*})$. If the support were infinite, compactness and the identity theorem would force $F_{\nu_*}$ to be constant. Comparing coefficients in $e^xF_{\nu_*}(x)=\sum_q b_q x^q/q!$ would then make every $b_q$ equal, inconsistent with normalization on the nonnegative integers. Thus a finite coherent sum of spin sectors suffices at each fixed $c$. Tanggara \textit{et al.} established finite support for this output-entropy objective in coherent-state optical encoding \cite{Tanggara2024}. Related discreteness results for peak-limited direct-detection Poisson channels concern mutual information \cite{Dytso2021}; here the objective is the output number entropy, realized as a pure state's entanglement.

\paragraph{Interval checks.}
For reproducibility the trial nodes and posterior weights, listed in the same order, are
\begin{align*}
c=3:&\quad (0,2.25),\quad (0.06934669,*)\\
c=4:&\quad (0.41239187,4),\quad (0.15351308,*)\\
c=6:&\quad (0.303217,2.564026,9),\quad (0.06069822,0.24369114,*)\\
c=8:&\quad (0.334126,2.261051,6.796491,16),\quad (0.03805150,0.12389071,0.25315536,*).
\end{align*}
Here $*$ is the remaining mass. To bound the continuous maximum in Eq.~\eqref{eq:allcdual}, define $\theta_q=(q+1)Q_\nu(q+1)/Q_\nu(q)$. These are ratios of successive moments of $e^{-x}d\nu(x)$, hence nondecreasing by Cauchy--Schwarz and bounded above by $\Lambda$. Poisson differentiation gives
\[
 F_\nu''(x)=\mathbb E_{P_x}\ln\!\left(\frac{q+2}{q+1}\frac{\theta_q}{\theta_{q+1}}\right)
 \ge-\ln(\Lambda/\theta_0).
\]
Adding $\frac12x^2\ln(\Lambda/\theta_0)$ yields a convex function. Linear interpolation therefore bounds the continuum maximum by the largest grid value plus $\ln(\Lambda/\theta_0)\Delta^2/8$ on a grid of spacing $\Delta$. We used 2048 equal intervals and retained $q<150$. In all four trials $1\le\Lambda\le16$ and the endpoint weight exceeds $1/2$, so $b_q\le(q+1)^2$ for $q\ge150$. The omitted cross entropy is at most $2(151)^2\Lambda^{150}/150!$ by the ratio bound on the remaining terms. Truncating the nonnegative entropy terms gives the lower bound. Interval arithmetic at 35 decimal digits, followed by outward rounding, gives Table~\ref{tab:allc}. The support test bounds the optimum over every intensity law, even when the trial nodes are only approximate.

\paragraph{Many contributing spin sectors at large addressing scale.}
For uniform $x$ on $[0,\Lambda]$, every $Q_\nu(q)\le\Lambda^{-1}\int_0^\infty P_x(q)dx=1/\Lambda$, hence $C(\Lambda)\ge\ln\Lambda$. For the reverse estimate let $n=\lceil\Lambda\rceil$, $s=\Lambda^{3/4}$, and use the normalized reference law proportional to $\exp[-(q-n)_+/s]$. Its normalizer is $Z=n+1+1/(e^{1/s}-1)\le n+1+s$. Every feasible $Q_\nu$ is stochastically dominated by $P_\Lambda$, by adding independent Poisson counts conditional on $x$. Thus $\mathbb E_{Q_\nu}(q-n)_+\le\mathbb E_{P_\Lambda}|q-\Lambda|\le\sqrt\Lambda$. Cross entropy yields $C(\Lambda)\le\ln(n+1+s)+\sqrt\Lambda/s=\ln\Lambda+O(\Lambda^{-1/4})$. This is an iterated limit: first $N\to\infty$ at fixed $c$, then $c\to\infty$.

A mixture with $s_0$ nodes has entropy at most $\ln s_0+\frac12\ln[2\pi e(\Lambda+1/12)]$. Indeed, conditioning on the node costs at most $\ln s_0$ in entropy, and adding independent uniform noise on $[-1/2,1/2]$ to an integer Poisson count preserves its entropy as differential entropy. The Gaussian variance bound then applies. In particular the optimal law requires at least $\Lambda/\sqrt{2\pi e(\Lambda+1/12)}$ nodes when this exceeds one. The inverse preparation weights above depend on $\Lambda$; this growth law concerns entanglement conditional on acceptance.

\subsection{The single-Dicke interval}
\paragraph{An endpoint test.}
Write $h(x)=H(P_x)$ and $f_\Lambda(x)=-\sum_q P_x(q)\ln P_\Lambda(q)$. For $K_x$ Poisson with mean $x$,
\begin{align}
 f_\Lambda(x)&=\Lambda-x\ln\Lambda+\mathbb E\ln(K_x!),\\
 f_\Lambda''(x)&=\mathbb E\ln[(K_x+2)/(K_x+1)]>0.
\end{align}
The series and its first two derivatives converge uniformly on compact intervals by factorial decay. Strict convexity places the maximum on $[0,\Lambda]$ at an endpoint. Their values are $f_\Lambda(0)=\Lambda$ and $f_\Lambda(\Lambda)=h(\Lambda)$. Relative entropy now gives
\begin{equation}
 H(Q)\le-\sum_q Q(q)\ln P_\Lambda(q)
 =\int f_\Lambda(x)d\nu(x)\le\max\{\Lambda,h(\Lambda)\}.
\end{equation}
Whenever $\Lambda\le h(\Lambda)$ the half-excited Dicke construction reaches the upper bound, including equality at the endpoint.

\paragraph{Existence and uniqueness.}
For $x>0$, $h'(x)=-\ln x+\mathbb E\ln(K_x+1)$. A further derivative and $\ln(1+y)<y$ give
\begin{equation}
 h''(x)=-1/x+\mathbb E\ln[1+1/(K_x+1)]
 < -1/x+(1-e^{-x})/x <0.
\end{equation}
Here $\mathbb E[1/(K_x+1)]=(1-e^{-x})/x$ follows by summing the Poisson series. Since $h(0)=0$, strict concavity makes $h(x)/x$ strictly decreasing. Its limit is infinite at zero by $h(x)=x(1-\ln x)+O(x^2)$, and zero at infinity by the geometric entropy bound $h(x)\le g(x)$. Thus $h(\Lambda_*)=\Lambda_*$ has one positive solution. Summation of the Poisson probabilities gives $\Lambda_*\simeq1.56335026449$ and $c_*=2\sqrt{\Lambda_*}\simeq2.50068011908$.

\paragraph{Strict improvement above the boundary.}
Take $k=\lfloor m/2\rfloor$ and superpose the normalized dark states $\ket{G_A,G_R}$ and $\ket{d_k}$ with real amplitudes $\sqrt t$ and $\sqrt{1-t}$. Their reservoir marginal differs from its diagonal only in the $0,k$ entries. The trace distance from that diagonal is $\sqrt{t(1-t)p_k}$, whose product with $\ln(k+1)$ tends to zero by the factorial bound. Hence its entanglement converges to $H(t\delta_0+(1-t)P_\Lambda)$. Differentiating at $t=0$ gives $\Lambda-h(\Lambda)$ (Appendix~\ref{app:vacuum}). For every fixed $\Lambda>\Lambda_*$ choose a fixed sufficiently small positive $t$; the resulting limiting entropy strictly exceeds $h(\Lambda)$. This gives strict separation from the full capacity in Eq.~\eqref{eq:globalmix} for each fixed $c>c_*$.

For Fig.~\ref{fig:onset} the one-variable optimization can be performed in closed form. Set $u_0=1-e^{-\Lambda}$, $H_+=H(P_\Lambda\mid q>0)$, and $u=(1-t)u_0$. The number entropy is $h_2(u)+uH_+$, with $h_2$ the binary entropy in nats. Its maximum occurs at $u=\min\{u_0,(1+e^{-H_+})^{-1}\}$. Appendix~\ref{app:twoendpoint} determines where the resulting value is globally optimal.

\subsection{Exact capacity on the two-endpoint branch}\label{app:twoendpoint}
Let $a>\Lambda_*$, $h(a)=H(P_a)$, and consider the candidate $Q_t=t\delta_0+(1-t)P_a$. The strict increase at $t=0$ and strict concavity give a unique interior maximizing weight within this family (at $t=1$ the entropy is zero). Write $t$ for this weight and
\[
 D=\ln\!\frac{Q_t(0)}{(1-t)e^{-a}}.
\]
The cross entropy against $Q_t$ at trial intensity $x$ is $F(x)=f_a(x)-\ln(1-t)-D e^{-x}$. Stationarity in $t$ gives $F(0)=F(a)=H(Q_t)$, hence
\begin{equation}
 D=\frac{a-h(a)}{1-e^{-a}},\qquad
 t=\frac{e^{-a}(e^D-1)}{1+e^{-a}(e^D-1)}.
 \label{eq:two-weight}
\end{equation}
To test this stationary point against every intensity in $[0,a]$, differentiate $F$. One has $F'(0)=D-\ln a$ and
\[
 e^x F''(x)=\sum_{k\ge0}\ln[(k+2)/(k+1)]\,x^k/k!-D .
\]
The right-hand side is strictly increasing on the positive axis. Thus $F'$ can first decrease and then increase, with either segment possibly absent. If $F'(0)\le0$, the maximum of $F$ on $[0,a]$ is at an endpoint. Equation~\eqref{eq:allcdual} then proves optimality over all dark states. If $F'(0)>0$, intensities just to the right of zero give $F(x)>H(Q_t)$; introducing a small positive mass there increases the entropy. This criterion includes the case $F'(0)=0$.

Equivalently the two-endpoint law attains capacity precisely when
\[
 B(a)=a-h(a)-(1-e^{-a})\ln a\le0\qquad(a>\Lambda_*).
\]
There is a unique zero $\Lambda_2$ on this interval. Indeed $h(1)>1$ by the series for $h$, so $\Lambda_*>1$ and $B(\Lambda_*)<0$. At infinity $h(a)\le g(a)$ gives $B(a)\to+\infty$. From the strict bound $h''(a)<-e^{-a}/a$ proved above,
\[
 B''(a)=-h''(a)+e^{-a}\ln a-2e^{-a}/a+(1-e^{-a})/a^2
 >e^{-a}\ln a+\frac{1-(1+a)e^{-a}}{a^2}>0\quad(a\ge1).
\]
Strict convexity now gives uniqueness. Numerically $\Lambda_2\simeq2.94414167218$ and $c_2=2\sqrt{\Lambda_2}\simeq3.43170026207$. For $\Lambda_*<a\le\Lambda_2$, the optimal law has exactly the two nodes $0,a$ and weights in Eq.~\eqref{eq:two-weight}; the capacity is $H(Q_t)$. At $a=\Lambda_*$ the zero-intensity weight vanishes. For $a>\Lambda_2$ the unique optimum must use at least one interior intensity. This conclusion does not determine its cardinality.

\subsection{Numerical example above the threshold}
For every $c>c_*$, coherent dark-sector superpositions have greater entropy than the single-Poisson construction. Let $\Lambda=c^2/4$ and consider an allowed pure dark state
\begin{equation}
 \ket{\Psi_t}=\sqrt t\ket{G_A,G_R}+\sqrt{1-t}\ket{d_k},\quad k\sim m/2.
\end{equation}
The two terms have distinct total excitation. Its reduced diagonal is $t\delta_0+(1-t)p$, and the only off-diagonal pair has modulus $\sqrt{t(1-t)p_k}$. The factorial tail makes this coherence's entropy effect vanish, yielding
\begin{equation}
 E(\Psi_t)\longrightarrow H\bigl(t\delta_0+(1-t)\Pois(\Lambda)\bigr).\label{eq:vacuumlimit}
\end{equation}
For $Q_t=t\delta_0+(1-t)\Pois(\Lambda)$,
\begin{equation}
 \left.\frac{d}{dt}H(Q_t)\right|_{0^+}=\Lambda-H(\Pois(\Lambda)).\label{eq:derivative}
\end{equation}
When this is positive, a small vacuum contribution strictly improves the single-Poisson entropy. At $c=3$, the optimized limiting mixture is $1.7871491702$ nats versus $1.7716397163$, with vacuum weight about $0.06935$. At finite $N=10^6,m=3000$, the corresponding computed values are $1.7895065204$ and $1.7737062142$.

This state is obtainable by projection from an addressed ground/Dicke superposition, with amplitudes chosen to compensate the Dicke component's projection amplitude. Appendix~\ref{app:vacuum} gives the coherence and entropy calculation.


\section{Success-constrained entanglement: an exact sector reduction}
Success probability and dark-state entanglement have already been related for specified inputs. In the balanced construction of Ganesh et al.\ \cite{Ganesh2017}, $S=\ln(n+1)$ and $P=1/(n+1)$. Our proposed extension is therefore not the first success--entanglement relation: it is optimization over all pure inputs within a fixed addressed excitation sector, followed by a scoped square-root-scaling limit.

This extension keeps the same ideal passive protocol. It imposes a minimum acceptance probability, but does not impose an input-depth bound. Its finite-sector optimization and asymptotic formula must not be interpreted as the solved depth-constrained capacity.

\begin{proposition}[A universal acceptance--vacuum constraint]
For any addressed input density matrix, let $P$ be its ideal acceptance probability and $Q_0$ the accepted probability of finding $R$ in its ground state. Then $Q_0\ge P$. With the population bound $\mu=\mu_{N,m}$, put
\[
 t_* = \min\{1-P,\mu/(1+\mu)\}.
\]
The accepted entanglement satisfies
\[
 \EF\le h(t_*)+t_*g(\mu/t_*-1),
\]
with the expression defined as zero at $t_*=0$ and $h$ the binary entropy. This bound is not claimed sharp.
\end{proposition}
\begin{proof}[Proof of the universal acceptance--vacuum constraint]
Write $X=K^{-1}$. The graph projector gives $P=\Tr(\rho X)$ and $PQ_0=\Tr(\rho X^2)\ge[\Tr(\rho X)]^2$. For $t=1-Q_0$, the conditional positive-number distribution has mean at most $\mu/t$ and entropy at most $g(\mu/t-1)$. Dephasing bounds $\EF$ by $h(t)+tg(\mu/t-1)$. This expression increases up to $t=\mu/(1+\mu)$ and decreases thereafter; maximize over $0\le t\le\min(1-P,\mu)$.
\end{proof}

\begin{theorem}[Exact fixed-excitation frontier]
Fix the addressed excitation number $k$, set $M=k-m/2$, and let $j=|M|,|M|+1,\ldots,m/2$. Define
\begin{align*}
 f_j(0)&=1,&
 f_j(q+1)&=f_j(q)\frac{(j+M-q)(j-M+q+1)}{(q+1)(r-q)},\\
 K_j&=\sum_{q=0}^{k}f_j(q),& p_j(q)&=f_j(q)/K_j,
\end{align*}
where the sequence is zero after the lowering ladder terminates. Over all pure inputs in this full fixed-$k$ space, the maximum accepted entropy subject to $P\ge p_\star$ is exactly
\begin{equation}\label{eq:successprogram}
 \max_{t_j\ge0}\ H\!\left(\sum_jt_jp_j\right)
 \quad\text{subject to}\quad\sum_jt_j=1,\qquad
 \sum_jt_jK_j\le p_\star^{-1}.
\end{equation}
The program is feasible precisely when $\min_jK_j\le p_\star^{-1}$. It maximizes a concave function over a polytope. Every feasible point is physically attained by a pure input.
\end{theorem}
\begin{proof}[Proof of the exact fixed-excitation frontier]
Decompose the input as $\sum_{j,a}c_{ja}\ket{j,M,a}$, where $a$ indexes multiplicities. Each graph term lowers $M$ by $q$ and preserves $j,a$. Thus $K$ acts as $K_j$, and distinct $q$ give orthogonal addressed excitation sectors. Consequently the reduced $R$ state is diagonal. With $w_j=\sum_a|c_{ja}|^2$,
\[
 P=\sum_jw_j/K_j,\qquad t_j=w_j/(K_jP),\qquad
 Q_q=\sum_jt_jp_j(q).
\]
Conversely set $P=(\sum_jt_jK_j)^{-1}$ and $w_j=Pt_jK_j$. Choose one multiplicity vector in every spin sector and coefficients $\sqrt{w_j}$. This normalized coherent input attains the specified $P,Q$. A classical mixture of these sector inputs need not have entanglement $H(Q)$; purity in the construction is essential.
\end{proof}

\subsection{A closed asymptotic success--entropy curve}
Let $m$ be even, $k=m/2$, $m/\sqrt N\to c>0$, and $\Lambda=c^2/4$. For any fixed $p_\star\in(0,1)$, define
\[
 \lambda_*=\min\{\Lambda,-\ln p_\star\}.
\]
\begin{theorem}[Half-excitation success frontier]
If $0<\lambda_*\le1/2$, the optimal value of \eqref{eq:successprogram} converges to
\begin{equation}\label{eq:successclosed}
 H(\Pois(\lambda_*)).
\end{equation}
In particular this covers every fixed success requirement for $0<c\le\sqrt2$, and the high-success regime $p_\star\ge e^{-1/2}$ at any fixed finite $c$. At $p_\star=1$ the value is zero. The sufficient boundary $\lambda_*=1/2$ is not asserted to be sharp or a phase transition.
\end{theorem}
\begin{proof}[Proof of the half-excitation success frontier]
Set $\lambda_j=j(j+1)/r$. Uniformly for $0\le j\le m/2$, $f_j(q)$ approaches $\lambda_j^q/q!$ for each fixed $q$. To see uniformity, each numerator factor is $j(j+1)-\ell(\ell+1)$ and each denominator factor is $r-\ell$; dividing by $r$ makes the fixed-$q$ product error uniformly $o(1)$, including bounded $j$. Furthermore
\[
 0\le f_j(q)\le B^q/q!,\qquad B=\frac{(m/2)(m/2+1)}{r-m+1}=O(1).
\]
This envelope proves uniform normalization, probability and entropy-tail convergence. Hence $K_j=e^{\lambda_j}+o(1)$ uniformly, $p_j$ approaches $\Pois(\lambda_j)$ uniformly with controlled entropy tails, and every subsequential optimum corresponds to a mixing measure $\nu$ on $[0,\Lambda]$ satisfying $\int e^x\,d\nu(x)\le1/p_\star$.

For completeness, weak convergence of mixing measures on this compact parameter interval gives pointwise convergence of the mixed Poisson probabilities, because each Poisson kernel is continuous and bounded in its parameter. The common factorial envelope then gives entropy convergence after finite-head truncation. Thus passing to a mixing measure preserves the objective as well as the exponential cost.

For $0<\lambda\le1/2$, define the cross entropy
\[
 F_\lambda(x)=-\sum_{q\ge0}\Pois(x)_q\ln\Pois(\lambda)_q
 =\lambda-x\ln\lambda+\mathbb E_{\Pois(x)}\ln(q!).
\]
Differentiating the absolutely convergent Poisson series gives
\[
 F_\lambda'(x)=-\ln\lambda+\mathbb E\ln(q+1),\qquad
 F_\lambda''(x)=\mathbb E\ln\frac{q+2}{q+1}\le\ln2.
\]
Thus $F_\lambda'>0$ and $F_\lambda''-F_\lambda'\le\ln(2\lambda)\le0$: the function $u\mapsto F_\lambda(\ln u)$ is increasing and concave for $u\ge1$. If $\lambda_*=-\ln p_\star\le\Lambda$, Jensen's inequality and nonnegative relative entropy give
\[
 H\!\left(\int\Pois(x)d\nu\right)
 \le\int F_{\lambda_*}(x)d\nu
 \le F_{\lambda_*}\!\left(\ln\int e^x d\nu\right)
 \le F_{\lambda_*}(\lambda_*)=H(\Pois(\lambda_*)).
\]
If $\lambda_*=\Lambda$, simply use $x\le\Lambda$ and monotonicity of $F_\Lambda$. The grid $\lambda_j$ becomes dense in $[0,\Lambda]$. Select single spin sectors tending to $\lambda_*$ from the feasible side; if necessary first target $\lambda_*-\epsilon$ and then send $\epsilon\downarrow0$. They attain the bound with $P\to e^{-\lambda_*}$. This also justifies exact finite-size feasibility at a limiting boundary. At $P=1$, $K_j=1$ forces $j=0$ in the half-excitation sector, giving no $R$ excitation or entanglement.
\end{proof}

\paragraph{Why fixed excitation is a substantive restriction.}
A separate direct-kernel search finds an explicit addressed pure input at $m=2$, $r=5$, with $P=0.8020524868$ and true reduced-state entropy $0.5036332829$ nats. At the same minimum acceptance $p_\star=0.8$, every fixed-half-excitation ($k=1$) input has entropy at most $h(5/28)=0.4692203484$ nats. Indeed its two spin sectors have $K_0=1$, $K_1=7/5$; the accepted weight on $j=1$ is at most $5/8$, and its $R$ excitation probability is $2/7$, giving $Q_1\le5/28$. The maximizing binary entropy is attained at that endpoint. The cross-excitation input therefore rules out extending the finite half-excitation frontier to arbitrary inputs. The complex input amplitudes are included in the numerical archive and were reproduced using the graph representation. This finite-size comparison concerns the $k=1$ sector at the stated acceptance threshold.

\subsection{Numerical evaluation}
The implementation \texttt{success\_frontier.py} compares sector formulas with the complete addressed-qubit graph projector for all $k$ at $m=2,3,4,5,6$ (25 checks). It computes 15 finite frontiers at $m=16,32,64$, $N=m^2$, with $p_\star=0.8,0.85,0.9,0.95,0.99$. A linear program maximizes each entropy gradient over the feasible polytope; its supporting-hyperplane gap bounds the objective gap of the numerical solution in exact arithmetic. Floating-point error is not interval-certified.

These results add an acceptance constraint to the resource picture. This sector result does not solve the depth-constrained frontier or exact finite-size optimization over arbitrary excitation coherences. The following extension treats full-input asymptotic capacity and per-attempt yield; physical time and preparation budget remain separate. Poisson entropy comparisons, convex optimization and spin decomposition are established methods, and the relevant prior work is cited above.

\begin{figure}[htbp]
\centering\includegraphics[width=\linewidth]{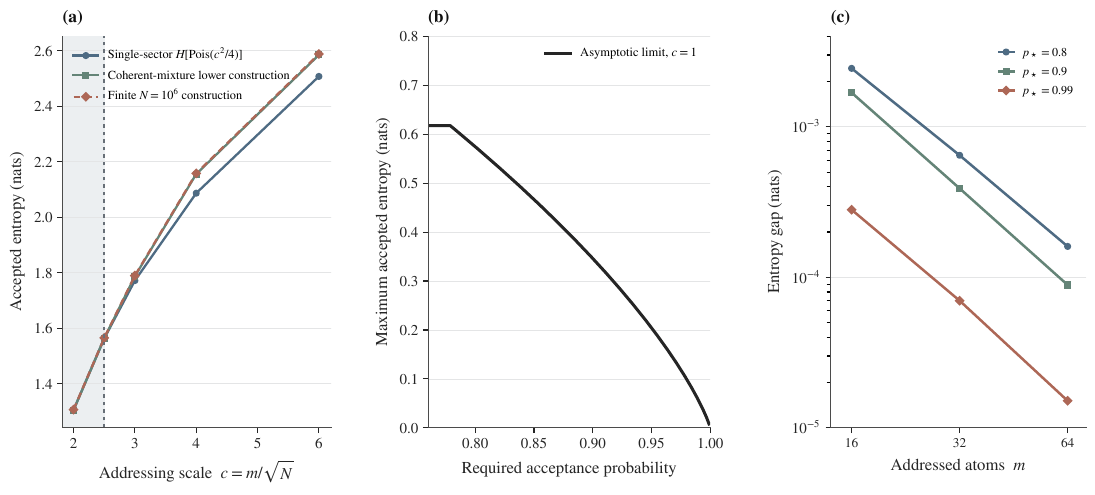}
\caption{Capacity and success trade-offs. (a) The single-sector Poisson construction, a coherent-mixture lower construction, and finite-$N$ values for the ground--Dicke family. The vertical divider marks $c_*$, the end of single-Dicke optimality. (b) The asymptotic success-constrained entropy at $c=1$. (c) The gap between that limit and exact finite-sector optimizations at fixed minimum acceptance $p_\star=0.8,0.9,0.99$, showing convergence with addressed size $m$. All finite-size points are numerical calculations, not experimental data.}
\label{fig:capacityfrontiers}
\end{figure}


\section{Proofs of the full-input success-capacity and yield theorems}\label{sec:globalfrontier}
The fixed-excitation restriction in the preceding finite-dimensional equality need not survive in the asymptotic optimum. We now include arbitrary addressed inputs, including all excitation coherences and mixed states. The finite-size counterexample remains valid; the result here concerns a uniform large-system limit and imposes no input-depth constraint.

Define the operational success-constrained capacity
\[
 \mathcal C_{p_*}(N,m)=\sup_{\rho_A:\,P(\rho_A)\ge p_*}
 \EF\!\left(\frac{\mathsf P(\rho_A\otimes\ket0\bra0_R)\mathsf P}{P(\rho_A)}\right),
\]
where $\mathsf P$ is the ideal dark projector and the supremum includes all density matrices on $(\mathbb C^2)^{\otimes m}$. Let $m/\sqrt N\to c\in(0,\infty)$, $\Lambda=c^2/4$, and fix $p_*\in(0,1)$.

\begin{theorem}[Full-input asymptotic success capacity]\label{thm:globalfrontier}
Put $\lambda_* =\min\{\Lambda,-\ln p_*\}$. If $0<\lambda_*\le1/2$, then
\[
 \lim\mathcal C_{p_*}(N,m)=H(\Pois(\lambda_*)).
\]
The upper bound includes arbitrary mixed and excitation-coherent inputs. Single-spin-sector pure inputs in a half-excitation sector attain the limit. At $p_*=1$, the capacity is zero for every finite $N,m$. No symmetry assumption on $A$ is required.
\end{theorem}
\begin{proof}[Proof of Theorem~\ref{thm:globalfrontier}]
Use an orthonormal addressed spin basis $\ket{j,M,a}$, where $a$ is a multiplicity index. Set
\[
 a_{jM}=(j+M)(j-M+1),\qquad \lambda_{jM}=a_{jM}/r.
\]
The ladder products in the graph operator are diagonal:
\begin{align*}
 f_{jM}(0)&=1,\\
 f_{jM}(q)&=\prod_{s=0}^{q-1}
 \frac{a_{jM}+2Ms-s(s+1)}{(s+1)(r-s)},\\
 K_{jM}&=\sum_{q=0}^m f_{jM}(q),\qquad
 p_{jM}(q)=f_{jM}(q)/K_{jM},
\end{align*}
with $f_{jM}(q)=0$ once the lowering ladder terminates. Let $w_{jM}$ be the sum of diagonal entries of $\rho_A$ over multiplicities. Even when $\rho_A$ has arbitrary coherences,
\[
 P=\sum_{jM}\frac{w_{jM}}{K_{jM}},\quad
 t_{jM}=\frac{w_{jM}}{PK_{jM}},\quad
 Q_q=\sum_{jM}t_{jM}p_{jM}(q),\quad
 \sum_{jM}t_{jM}K_{jM}=P^{-1}.
\]
These identities follow by tracing $K^{-1}$ and $K^{-1}O_q^\dagger O_qK^{-1}$, respectively; both are diagonal in $j,M,a$. Coherences may survive in the off-diagonal entries of $\rho_R$, but
\[
 \EF(\rho_{\rm out})\le S(\rho_R)\le H(Q).
\]

For each fixed $q$, the correction $[2Ms-s(s+1)]/r$ is uniformly $O(m/r)$ over all $j,M$. The denominators differ from $r$ by fixed integers, and $a_{jM}/r$ is uniformly bounded. A finite-product estimate therefore gives
\[
 \sup_{j,M}\left|f_{jM}(q)-\frac{\lambda_{jM}^q}{q!}\right|\longrightarrow0.
\]
This is an absolute-error statement and does not divide by a small $\lambda_{jM}$. Terminated ladders are included: the first zero factor differs from $a_{jM}/r$ by $O(m/r)$ at fixed $q$. Moreover
\[
 f_{jM}(q)\le B_N^q/q!,\qquad
 B_N=C_m/(r-m+1)=O(1),\qquad K_{jM}\ge1.
\]
Thus $K_{jM}\to e^{\lambda_{jM}}$ uniformly, and the normalized sector distributions, and all their mixtures, have uniformly vanishing factorial probability and entropy tails. Since $0\le\lambda_{jM}\le C_m/r\to\Lambda$, every sequence of feasible outputs has a subsequence whose diagonal distribution tends, with entropy convergence, to
\[
 Q=\int_0^\Lambda\Pois(x)\,d\nu(x),\qquad
 \int e^x d\nu(x)\le p_*^{-1}.
\]
The cross-entropy argument of the preceding section bounds $H(Q)$ by $H(\Pois(\lambda_*))$. This proves the upper bound for arbitrary mixed inputs. The half-excitation single-spin-sector construction proves attainability; for odd $m$, choose $k=\lfloor m/2\rfloor$, with $M=-1/2$ and the same dense limiting intensity grid. Approach a tight success constraint from below in intensity. Finally $P=1$ requires the input to have support where $K=I$, hence $J_A^-\rho_A^{1/2}=0$; the joint output is then $\rho_A\otimes\ket0\bra0_R$ and has zero block entanglement.
\end{proof}

The same proof at fixed $k/m\to\beta\in(0,1)$ replaces $\Lambda$ by $c^2\beta(1-\beta)$, because the largest $a_{jM}$ is $k(m-k+1)$. This applies for fixed $p_*<1$. When $k>m/2$, exact acceptance one is infeasible at finite size, so that endpoint is not inherited by the fixed-$k$ statement.

\subsection{A stronger supporting-line criterion}
Write $H(\lambda)=H(\Pois(\lambda))$ and let $F_\lambda$ be the Poisson cross entropy defined above. The conservative condition $\lambda\le1/2$ can be weakened without asserting a numerically guessed transition. Define
\[
 A(\lambda)=H(\lambda)-\lambda-(1-e^{-\lambda})H'(\lambda).
\]
\begin{proposition}[A global exponential-cost certificate]\label{prop:tangent}
If $A(\lambda)\ge0$, then for every $x\ge0$,
\[
 F_\lambda(x)\le H(\lambda)+e^{-\lambda}H'(\lambda)(e^x-e^\lambda).
\]
Consequently, when $\lambda_*=-\ln p_*\le\Lambda$ and $A(\lambda_*)\ge0$, the full-input capacity formula remains valid even if $\lambda_*>1/2$. Separately, in the inactive-success-constraint branch $\lambda_*=\Lambda\le\Lambda_*$, the known unrestricted capacity and the matching construction already give the same formula, without needing this criterion.
\end{proposition}
\begin{proof}[Proof of Proposition~\ref{prop:tangent}]
For $u\ge1$ set $h(u)=F_\lambda(\ln u)$. The sign of $h''$ is that of $G(x)=F_\lambda''(x)-F_\lambda'(x)$, with
\[
 G'(x)=\mathbb E_{\Pois(x)}\ln\frac{(Q+3)(Q+1)^2}{(Q+2)^3}<0.
\]
The ratio is strictly below one because the denominator minus numerator is $Q^2+5Q+5$. Therefore $h$ is either concave throughout or convex followed by concave, with at most one inflection. The tangent at $u=e^\lambda$ is a global upper support precisely when it lies above the left endpoint; a tangent in the strictly convex portion cannot satisfy that endpoint test. In the concave portion, the difference between tangent and $h$ has no interior minimum on $[1,e^\lambda]$ and is nondecreasing to the right of tangency. The endpoint difference is exactly $A(\lambda)$, proving the bound. Its slope is positive since
\[
 H'(\lambda)=-\ln\lambda+\mathbb E\ln(Q+1)
 \ge-\ln(1-e^{-\lambda})>0,
\]
where Jensen is applied to $-\ln[1/(Q+1)]$ and $\mathbb E[1/(Q+1)]=(1-e^{-\lambda})/\lambda$. Integrating the certificate over $\nu$ and applying the cost constraint proves the capacity assertion.
\end{proof}

Numerical exploration places a zero of $A$ near $0.76904619$, but neither uniqueness nor a physical transition is claimed. Applications beyond $1/2$ are stated through the explicit certificate $A\ge0$, not through that rounded number.

\subsection{Proof of the success-cost theorem}\label{app:attemptproof}
We prove Theorem~\ref{thm:attemptcost} in three steps.

\paragraph{Exact capacity at a prescribed success probability.}
The uniform sector limit above gives $\limsup\mathcal C_p(N,m)\le C_p^{\rm var}$, the right-hand side of Eq.~\eqref{eq:acceptcapall}. In detail, compactness gives a subsequential posterior law $\nu$, the factorial tail gives entropy convergence, and $\sum_j t_jK_j=1/P_{\rm acc}$ gives the exponential-moment constraint. These bounds include mixed inputs and coherences between different excitation sectors. The feasible measures form a compact set and $H(Q_\nu)$ is continuous there. To realize an atomic measure with strict slack, choose a pure fixed-excitation input as in Appendix~\ref{app:globalmix}; its limiting entanglement is $H(Q_\nu)$ and its limiting acceptance is $(\int e^x d\nu)^{-1}>p$. Every sufficiently large system therefore meets the finite-system requirement. For $p<1$, a boundary optimizer can first be mixed with arbitrarily little $\delta_0$ to create strict slack. Approximation by finitely supported measures then preserves feasibility and converges in entropy. Sending the slack to zero proves the matching liminf. At $p=1$ only the zero-intensity law is feasible and the exact unit-acceptance output has zero entanglement.

\paragraph{A bound uniform in the intensity and acceptance budgets.}
For $\ell\ge1$ and $s>0$ we claim
\begin{equation}
 \ln\ell\le C_p(\Lambda)\le
 \ln(\lceil\ell\rceil+1+s)+(\sqrt\ell+1)/s.
 \label{eq:uniformtrialbudget}
\end{equation}
For the lower bound let the posterior intensity $X$ be uniform on $[0,\ell]$. Then $\mathbb E e^X=(e^\ell-1)/\ell\le e^B$, and its output count probabilities obey $Q(q)\le \ell^{-1}\int_0^\infty e^{-x}x^q/q!\,dx=1/\ell$. Hence $H(Q)\ge\ln\ell$. The preparation argument gives limiting success $\ell/(e^\ell-1)$.

For any feasible $X$, let $Y\mid X\sim\Pois(X)$. Its mean obeys $\mathbb E Y=\mathbb E X\le\ell$ by the support bound and Jensen's inequality. Conditional variance gives $\mathbb E|Y-X|\le\sqrt\ell$. When $\ell=\Lambda$ there is no excess of $X$ over $\ell$. When $\ell=B$, Markov's inequality gives $\Pr(X>B+u)\le e^{-u}$, so $\mathbb E(X-\ell)_+\le1$. Thus $\mathbb E(Y-\lceil\ell\rceil)_+\le\sqrt\ell+1$. The reference mass function proportional to $\exp[-(q-\lceil\ell\rceil)_+/s]$ has normalizer $\lceil\ell\rceil+1+(e^{1/s}-1)^{-1}\le\lceil\ell\rceil+1+s$. Relative entropy against this law proves the upper bound. Choosing $s=\ell^{3/4}$ gives a uniform additive error $O(\ell^{-1/4})$. For bounded $B$ the geometric entropy bound gives $C_p(\Lambda)\le g(B)$.

\paragraph{Sharp exponent for a fixed additive deficit.}
Let $P_{\rm acc}$ and $E$ denote the limiting acceptance and entanglement at each $\Lambda$. If $E\ge C(\Lambda)-\Delta-o(1)$, the bound $g(B)$ rules out any bounded subsequence of $B=\ln(1/P_{\rm acc})$. Since $C(\Lambda)=\ln\Lambda+o(1)$, Eq.~\eqref{eq:uniformtrialbudget} gives
$\ln\min(\Lambda,B)\ge\ln\Lambda-\Delta-o(1)$ and hence Eq.~\eqref{eq:trialexp}. Conversely take $u=e^{-\Delta}\Lambda$ and use the uniform posterior on $[0,u]$. Its entropy lies between $\ln u$ and $C(u)=\ln u+o(1)$. Its acceptance is $u/(e^u-1)$, giving $\ln(1/P_{\rm acc})/\Lambda\to e^{-\Delta}$. Approximation by the pure fixed-excitation constructions can be taken arbitrarily accurate after fixing $\Lambda$. These limits keep the order of the atomic and large-intensity limits explicit.

\subsection{Optimal entanglement yield per filtering attempt}
Define $\mathcal Y(N,m)=\sup_{\rho_A}P(\rho_A)\EF(\rho_{\rm out})$, assigning zero to a rejected attempt. This is a per-attempt conditional-ensemble objective, not entanglement per laboratory second, a preparation-cost accounting, or an assertion about one-copy distillability.

The certificate uses the following entropy derivative identities and monotonicity properties of the Poisson distribution \cite{Braiman2024}.

For the limiting mixed-Poisson output, its generating function gives $\sum_q2^qQ_q=\int e^x d\nu(x)=P^{-1}$. Thus the yield objective is a standard entropy-to-average-cost ratio, restricted to this mixed-Poisson class. Fractional optimization \cite{Dinkelbach1967}, maximum-entropy support certificates \cite{Harremoes2001,Csiszar2004}, and probability-weighted optical entanglement gains \cite{Bartley2012} all predate this work. The contribution below is the particular all-input atomic ceiling and its attainable sharpness, not the ratio objective or the generic duality method.

\begin{theorem}[Universal asymptotic yield ceiling]\label{thm:yieldceiling}
There is a unique $\lambda_0>0$ satisfying $H'(\lambda_0)=H(\lambda_0)$, with $0.53<\lambda_0<0.54$ and $A(\lambda_0)>0$. At every fixed finite $c>0$,
\[
 \limsup\mathcal Y(N,m)\le Y_0=e^{-\lambda_0}H(\lambda_0).
\]
If $c^2/4\ge\lambda_0$, equality holds in the limit. Approximate values are $\lambda_0=0.53371684$, $Y_0=0.56343385$ nats per attempt, and the attaining success probability is approximately $0.58642128$.
\end{theorem}
\begin{proof}[Proof of Theorem~\ref{thm:yieldceiling}]
Differentiating the entropy gives
\[
 H''(\lambda)=-1/\lambda+\mathbb E\ln\frac{Q+2}{Q+1}
 <-e^{-\lambda}/\lambda<0.
\]
Together with $H'>0$, this makes $H'-H$ strictly decreasing. The factorial-series certificate below gives its positive sign at $0.53$ and negative sign at $0.54$, proving uniqueness and the bracket. Throughout this bracket,
\[
 e^{-\lambda}H(\lambda)-\lambda
 \ge e^{-0.54}H(0.53)-0.54>0.0178.
\]
At the root this is exactly $A(\lambda_0)$, so Proposition~\ref{prop:tangent} applies. Its tangent has zero intercept because $H'=H$:
\[
 F_{\lambda_0}(x)\le Y_0 e^x.
\]
For every subsequential limiting posterior mixture, $\EF\le H(Q)\le Y_0\int e^x d\nu=Y_0/P$. Uniform acceptance $P\ge e^{-B_N}$ allows passage to a subsequence with positive limiting $P$, giving the yield ceiling. If $\Lambda\ge\lambda_0$, choose a half-excitation spin sector of intensity tending to $\lambda_0$; its entropy and success approach $H(\lambda_0)$ and $e^{-\lambda_0}$, respectively. For even $m$, one explicit realization uses a half-excited Dicke state on $2j$ atoms and singlet pairs on the remaining $m-2j$ atoms. The singlets contribute spin zero, and $j/\sqrt r\to\sqrt{\lambda_0}$. This supplies rather than eliminates the input-entanglement resource.
\end{proof}

\paragraph{Reproducible numerical and interval checks.}
All-sector cross-entropy bounds and feasible half-sector lower bounds were computed at $m=16,32,64,128,256$, $N=m^2$, for $p_*=0.8,0.9,0.99$. At $m=256$, $p_*=0.8$, they bracket the optimum by $[0.57457746,0.57492739]$ nats, around the limiting prediction $0.57458673$. These brackets are evaluated in floating-point arithmetic. Separately, \texttt{certify\_yield\_bracket.py} uses outward decimal intervals and 80-term positive Poisson series with a factorial remainder to certify the root bracket and positive support margin. It does not certify every printed decimal of $\lambda_0$ or $Y_0$.

General cost-constrained output-entropy optimization and supporting cross-entropy bounds are standard tools. The results here apply to the ideal filter and do not replace the depth no-go or settle the depth-fraction optimum. Prior success--entanglement relations and nonclassicality-conversion results are cited above.

\begin{figure}[tb]
\centering\includegraphics[width=\linewidth]{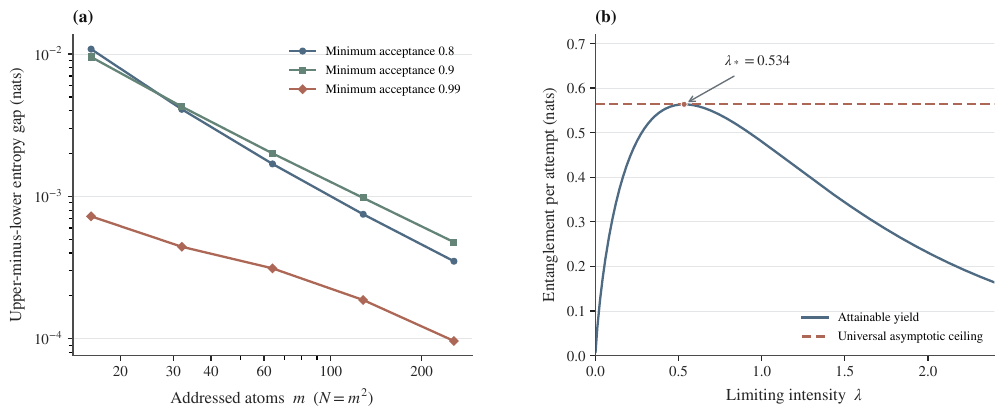}
\caption{The strengthened all-input result. Left: gaps between floating-point upper bounds over every spin/excitation sector and physically attainable lower bounds, closing as system size increases at $c=1$. Right: the attainable single-sector yield and the proved universal asymptotic per-attempt ceiling. Approximate peak coordinates are numerical; the proof certifies a containing interval and a positive support margin. No laboratory-time or preparation-cost rate is represented.}
\end{figure}


\section{Depth-budget bounds and cluster design}
\label{sec:depthdesign}
This section deepens the input-resource question without claiming a solved depth-constrained capacity. We retain the ideal passive filter and restrict the design construction to fixed half excitation. Entropies are in nats.

\paragraph{Established input extremality versus conditional output.}
The fixed-number spin-depth witness is prior technology: the inequality in Vitagliano et al.~\cite{Vitagliano2017}, Eq.~22, gives $\langle J^+J^-\rangle\le m(d+2)/4$ at $M=0$. Maximizing a sum of squared block sizes by maximal packing also appears in the depth-witness literature~\cite{Hyllus2010}. For even $m,d$, writing $m=bd+s$, $0\le s<d$, gives the sharper input bound
\begin{equation}
 a_{\rm in}\le A_{m,d}:=\frac{bd^2+s^2+2m}{4}.
\end{equation}
Indeed each fixed-number cluster of size $n_i$ and magnetic number $M_i$ contributes at most $n_i(n_i+2)/4-M_i^2+M_i$. Cross terms vanish and $\sum_i M_i=0$; convexity bounds $\sum_i n_i^2$ by $bd^2+s^2$. Half-filled packed Dicke blocks attain this input bound. This argument optimizes input intensity, not accepted entropy.

\begin{proposition}[Depth-dependent asymptotic upper bound]
For arbitrary mixed $d$-producible inputs supported on $k=m/2$, suppose $m/\sqrt N\to c>0$ and $A_{m,d}/r\to L$, with $0<L\le1/2$. Then the accepted entanglement satisfies
\begin{equation}\limsup \EF\le H(\Pois(L)).\end{equation}
If $d/m\to\alpha>0$, one may take
$L=(c^2/4)[b\alpha^2+(1-b\alpha)^2]$, where $b=\lfloor1/\alpha\rfloor$; this expression is continuous at reciprocal integers. No attainment at a given depth fraction is asserted.
\end{proposition}
\begin{proof}[Proof of the depth-dependent asymptotic upper bound]
The uniform sector limit established above gives a prior intensity law $w$ and an accepted law $\nu$ related by $dw\propto e^x d\nu$. Thus the input constraint implies $\int(x-L)e^x d\nu\le0$. Let $F_L(x)$ be the cross entropy of $\Pois(x)$ relative to $\Pois(L)$ and set $G_L(x)=(x-L)e^x$. On $x\ge0$, $G'_L>0$, $F'_L\ge-\log L\ge\log2$, and $0\le F''_L\le\log2$. Consequently
\[
 F''_L(x)(1+x-L)-F'_L(x)(2+x-L)<0,
\]
so $F_L\circ G_L^{-1}$ is concave. Its tangent at $x=L$ yields
\[
 F_L(x)\le H(\Pois(L))+e^{-L}H'(\Pois(L))(x-L)e^x,
\]
where $H'(\Pois(L))$ means the derivative with respect to intensity. Integrating, using cross-entropy domination and $\EF\le H(Q)$, proves the result. Compact intensity support and the previously established factorial entropy tails justify limits and mixed inputs.
\end{proof}

\begin{proposition}[A phase-walk design law for Dicke-cluster products]
Consider a fixed number $B$ of even, half-excited symmetric Dicke clusters, with $n_i/m\to\alpha_i>0$ and $\sum_i\alpha_i=1$. For independent auxiliary uniform phases $\Phi_i$, define
\begin{equation}
 t_i=c\alpha_i/2,\qquad Z=\left|\sum_{i=1}^{B}t_i e^{i\Phi_i}\right|^2.
\end{equation}
The ideal acceptance probability and reservoir spectrum converge to
\begin{equation}\label{eq:phasewalk}
 P=\mathbb E e^{-Z},\qquad
 Q_q=\frac{\mathbb E[e^{-2Z}Z^q/q!]}{\mathbb E e^{-Z}},\qquad
 E\longrightarrow H(Q).
\end{equation}
The phases are a mathematical representation of spin-composition moments; the physical input remains a pure product of Dicke states.
\end{proposition}
\begin{proof}[Proof of the phase-walk design law]
For each fixed integer $\ell$, expansion of $(J^+)^\ell(J^-)^\ell$ on the product input gives the limiting moment
\[
 (\ell!)^2\sum_{\sum_i u_i=\ell}\prod_i\frac{t_i^{2u_i}}{(u_i!)^2}=\mathbb E Z^\ell.
\]
At $M=0$, the sector ladder product differs from the corresponding power of $j(j+1)$ by terms vanishing after division by $r^\ell$. The compact sector support makes these moments determine the limiting prior law. The inverse Gram weight tends uniformly to $e^{-Z}$ and the conditional sector spectrum to $\Pois(Z)$, proving~\eqref{eq:phasewalk}. Uniform factorial tails imply entropy convergence. For $B=2$, an independent check is $P=e^{-A}I_0(D)$ and $\sum_qQ_qz^q=e^{-(1-z)A}I_0((2-z)D)/I_0(D)$, where $A=t_1^2+t_2^2$, $D=2t_1t_2$.
\end{proof}

\paragraph{A certified asymptotic obstruction to maximal packing.}
Take $m=22u$, $d=12u$, $r=24u^2$, with integer $u\to\infty$. Compare cluster sizes $(12u,10u)$ with $(12u,2u,2u,2u,2u,2u)$. Both satisfy the same depth, addressing and excitation budgets. Exact rational moments of $Z$, outward-rounded exponential and logarithm intervals, and an explicit factorial Shannon tail give
\begin{center}
\begin{tabular}{lcc}\toprule
Base partition & limiting acceptance & limiting entropy\\\midrule
$(12,10)$ & $0.25902570$ & $[1.0777848389,1.0777848392]$\\
$(12,2,2,2,2,2)$ & $0.23968831$ & $[1.4693520842,1.4693520844]$\\\bottomrule
\end{tabular}
\end{center}
In particular the entropy advantage exceeds $0.3915672450$ nats. The alternative has lower acceptance here: this is not a claim of yield or Pareto dominance. A separate finite example, $m=8,r=9,d=4$, gives both larger acceptance and entropy for $(4,2,2)$ than $(4,4)$. Neither example excludes a low-intensity packing theorem. The asymptotic example has $c=22/\sqrt{24}>2$ and does not contradict the small-$c$ capacity result.

The certificate uses Taylor degree 80, moments through order 112, a 32-term entropy head and an analytic entropy-tail bound. The accompanying research archive contains the source and machine-readable intervals as \texttt{certify\_phase\_walk\_limit.py} and its JSON output.

\paragraph{The remaining optimization problem.}
Equation~\eqref{eq:phasewalk} provides an explicit variational problem: maximize $H(Q)$ over finite cluster fractions $\alpha_i\le\alpha$, $\sum_i\alpha_i=1$, optionally imposing $P\ge p_\star$. It does not establish that finitely many symmetric half-Dicke clusters optimize over all depth-constrained states. That reduction, an optimal partition, and matching bounds remain open.


\section{Exact depth-capacity reduction and sharp weak-intensity expansion}
\label{sec:depthroutes}
There are three distinct levels of conclusion here: an exact finite classical formulation of the full fixed-number input class, a convergent certification method illustrated at small size, and an analytic weak-intensity capacity expansion. None is a closed-form finite-$c$ capacity for number-indefinite inputs.

\subsection{An exact classical formulation at fixed excitation}
Fix $m,d,k=m/2$ and $r>m$. Let $C_{m,d,r}$ denote the maximum accepted $\EF$ over all $d$-producible addressed states supported on that excitation sector, with no acceptance floor. All quantities below are finite-size identities.

\begin{theorem}[Reduction to local-spin probability simplices]
To obtain $C_{m,d,r}$, enumerate partitions $\sum_b n_b=m$, $n_b\le d$, and local magnetic numbers $M_b$ with $\sum_b M_b=0$. For each block vary a probability vector $p_b(j_b)$ over the allowed spins $|M_b|\le j_b\le n_b/2$. Let
\begin{equation}
 W_J=\sum_{\boldsymbol j}\left[\prod_b p_b(j_b)\right]
 C_{J\mid\boldsymbol j,\boldsymbol M},
\end{equation}
where $C$ is the total-spin probability obtained by successive Clebsch--Gordan squared-coefficient convolutions. Using the exact sector factors $f_J(q)$ and $K_J=\sum_q f_J(q)$, define
\begin{equation}\label{eq:depthclassical}
 P=\sum_J\frac{W_J}{K_J},\qquad
 Q_q=\frac{\sum_J W_J f_J(q)/K_J^2}{P}.
\end{equation}
Then $C_{m,d,r}$ is exactly the maximum of $H(Q)$ in this finite union of products of probability simplices. Arbitrary coherent superpositions of different local spins are included; selecting just one spin per block is not a justified reduction.
\end{theorem}
\begin{proof}[Proof of the local-spin probability-simplex reduction]
Any $d$-producible mixed state has a pure cluster-product decomposition. A positive decomposition of a number-sharp density matrix has every component in the same number sector. Number variances add on a product, forcing each block to have definite $M_b$. Conditional output $\EF$ is at most the posterior-weighted average of the pure-component output entropies, so an unconstrained maximum can be taken over pure products.

Write each local pure vector as $\sum_{j,\tau}c_{j,\tau}\ket{j,M_b,\tau}$. Collective generators and their filter functions commute with every local Casimir and act identically on multiplicity labels. Thus their sector probabilities depend only on $p_b(j)=\sum_\tau|c_{j,\tau}|^2$. Successive spin addition gives the stated $C$; intermediate coupled-spin labels are orthogonal and their squared weights add. Every allowed probability vector is realizable by a local pure superposition choosing one multiplicity label per spin.

The filtered total state is pure with fixed total excitation, so distinct reservoir numbers have orthogonal addressed partners. Its entanglement is exactly $H(Q)$, and the graph-projection identity gives~\eqref{eq:depthclassical}. Local-spin coherences disappear from the reservoir marginal, but they have not been replaced by a physically mixed input. This distinction is essential for computing entanglement.
\end{proof}

The reduction combines spin addition with the exact conditional-filter spectrum over the depth-constrained input class. Classical vector descriptions of broad spin-addition distributions are discussed in Refs.~\cite{Tichy2012,Reinsch1999}. The maximization over pure components assumes that no success floor is imposed on a mixed input.

\subsection{Certified finite-size optimization}
For a fixed partition and local magnetic numbers, the unnormalized reservoir vector in~\eqref{eq:depthclassical} is multi-affine in the $p_b$. Subdivide each simplex into small simplices. On a product cell it is a convex combination of its vertex vectors. After normalization the accepted spectrum is still in the convex hull of the accepted vertex spectra, with weights proportional to vertex acceptance probabilities.

For any reference distribution $R$ with the required support, relative-entropy nonnegativity gives the rigorous cell bound
\begin{equation}
 H(Q)\le -\sum_q Q_q\log R_q
 \le \max_{v\text{ a cell vertex}}\left[-\sum_q Q_q^{(v)}\log R_q\right].
\end{equation}
Evaluated feasible inputs give lower bounds. Exact rational squared Clebsch--Gordan coefficients and sector factors permit rational vertex spectra; outward-rounded logarithms then certify the bound. Refinement yields arbitrarily close global bounds at every fixed finite size. One can use $R=(1-\eta)Q_{\rm center}+\eta U$, where $U$ is uniform and $\eta$ tends to zero with cell diameter, to avoid support singularities. If accepted spectra in a cell differ by total variation at most $\delta$, choosing $\eta=\sqrt\delta$ makes the cross-entropy excess vanish by a bound of order $\eta+\delta\log(D/\eta)$, together with finite-alphabet entropy continuity. The positive lower bound on acceptance supplies uniform continuity of the cell map. The certification combines subdivision of the feasible set with the entropy upper bound from cross-entropy.

For $m=4,d=2,k=2,r=5$, we enumerate all 13 partition/excitation cases, including coherent local-spin superpositions. It obtains
\begin{equation}
0.75161070453894<C_{4,2,5}<0.75161070460198\quad\text{nats}.
\end{equation}
The feasible lower-bound input consists of two half-excited size-two Dicke blocks, with $P=4/7$ and spectrum $(41/56,5/28,5/56)$. The computation uses 32 box subdivisions and 118 exact spectrum evaluations. It certifies an error below $10^{-10}$ nats; it does not prove this input is the exact symbolic optimizer. Enumeration and subdivision can be expensive at large size, so finite computability must not be mistaken for an efficient macroscopic solution.

\subsection{Two sharp terms of the full fixed-half depth capacity}
Let $m,d$ be even, $m/\sqrt N\to c>0$, $d/m\to\alpha\in(0,1]$. Set
\begin{equation}
 \epsilon=c^2/4,\quad b=\lfloor1/\alpha\rfloor,\quad
 a_*=b\alpha^2+(1-b\alpha)^2,\quad
 \lambda=\epsilon a_*,\quad
 \kappa=e^{-\epsilon}(1-\epsilon/2).
\end{equation}
Write $\underline C$ and $\overline C$ for the large-system lower and upper limiting envelopes of the fixed-half depth capacity, respectively; existence of their common limit is not assumed.

\begin{theorem}[Weak-intensity capacity squeeze]\label{thm:weakdepth}
For $0<\epsilon\le1/4$, binary entropy $h$ obeys
\begin{equation}\label{eq:weaksqueeze}
 h(\kappa\lambda)\le\underline C\le\overline C\le H(\Pois(\lambda)).
\end{equation}
For fixed $\alpha$, both limiting envelopes therefore have the expansion
\begin{equation}\label{eq:weakexpansion}
 a_*\epsilon\log(1/\epsilon)
 +a_*[1-\log a_*]\epsilon
 +O_\alpha(\epsilon^2\log(1/\epsilon)).
\end{equation}
Packed half-Dicke inputs achieve both displayed coefficients. The large-system limit is taken first at fixed $c,\alpha$, followed by $c\downarrow0$. This is not exact packing optimality at any fixed positive $c$.
\end{theorem}
\begin{proof}[Proof of the weak-intensity capacity squeeze]
The packing intensity bound and posterior-weighted Poisson tangent bound from Appendix~\ref{sec:depthdesign} give the upper inequality for arbitrary mixed fixed-half depth-constrained inputs. For the packed pure construction, the phase-walk variable satisfies $0\le Z\le\epsilon$ and $\mathbb EZ=\lambda$. A vanishing remainder fraction contributes zero moments and can be omitted. Let $t=1-Q_0$ and $\mu=\sum_q qQ_q$. Since $e^{-Z}$ decreases with $Z$,
\[
 t\le\mu=\frac{\mathbb E[Ze^{-Z}]}{\mathbb Ee^{-Z}}
 \le\mathbb EZ=\lambda\le1/4.
\]
Furthermore $1-e^{-Z}\ge Z(1-\epsilon/2)$, so
\[
 t=\frac{\mathbb E[e^{-Z}(1-e^{-Z})]}{\mathbb Ee^{-Z}}
 \ge e^{-\epsilon}(1-\epsilon/2)\mathbb EZ=\kappa\lambda.
\]
Grouping vacuum versus nonvacuum yields $H(Q)\ge h(t)\ge h(\kappa\lambda)$; this is true entanglement for the pure number-sharp construction.

For explicit remainders put $f(x)=x\log(1/x)+x$. The inequalities
\[
 f(x)\le H(\Pois(x))\le f(x)+(\log2)x^2/2,
 \qquad f(x)-h(x)\le2x^2/3\quad(0\le x\le1/4)
\]
follow from $\log(n!)\le(\log2)n(n-1)/2$ and the binary-entropy series. Also $1-\kappa\le3\epsilon/2$, $\kappa\ge5/8$. Consequently
\begin{align}
\underline C&\ge f(\lambda)-\frac32\epsilon\lambda
 [\log(1/\lambda)+\log(8/5)]-\frac23\lambda^2,\\
\overline C&\le f(\lambda)+\frac{\log2}{2}\lambda^2.
\end{align}
This proves~\eqref{eq:weakexpansion}. Uniformly in $\alpha$, the width of this explicit enclosure is at most
\begin{equation}
 \epsilon^2\left[\frac32\log(1/\epsilon)+2.271\right],
\end{equation}
using $a_*\log(1/a_*)\le1/e$; the constant is rounded upward from
$3/(2e)+(3/2)\log(8/5)+2/3+(\log2)/2$.
\end{proof}

The theorem covers the full stated fixed-half input class, not merely symmetric trial states. What remains unresolved is the exact finite-$c$ optimizer, sharp bounds with arbitrary excitation coherences, and an efficient large-system certification scheme.

\subsection{A simpler certified Pareto counterexample}
At $\alpha=1/2$, a two-cluster design covering all addressed atoms must be $(1/2,1/2)$. At $c=4$ its limiting acceptance and entropy are approximately $(0.3085083226,1.0496950910)$. The three-cluster design $(1/2,1/4,1/4)$ gives $(0.3438680506,1.1955512534)$, with certified entropy advantage exceeding $0.1458561624$ nats and acceptance advantage exceeding $0.0353597280$. Thus the entire two-cluster covering subclass is strictly dominated in both observables. Four clusters $(1/2,1/6,1/6,1/6)$ improve both further, so the three-cluster example is not claimed optimal. These examples lie outside the weak-intensity theorem's range and do not contradict its sharp expansion.

\begin{figure}[htbp]
\centering\includegraphics[width=\textwidth]{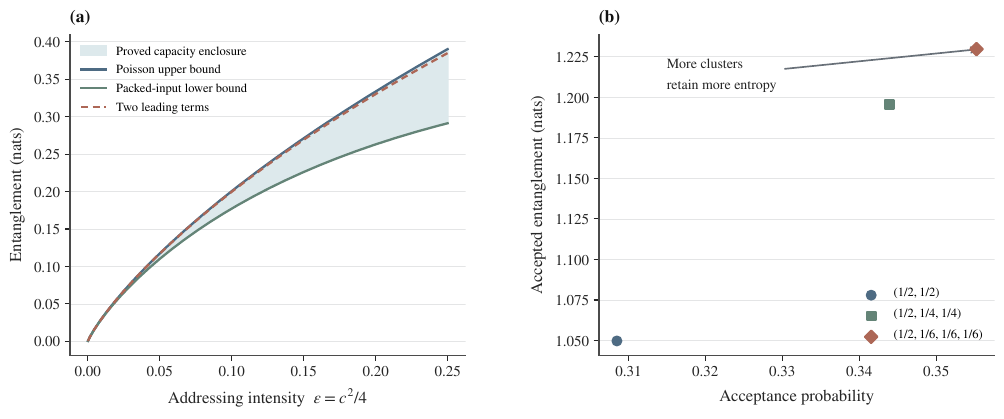}
\caption{Two complementary depth results. Left: the rigorous capacity enclosure at $\alpha=1/2$, with the sharp two-term expansion; the band is a bound, not a fitted exact capacity. Right: interval-certified limiting design comparisons at $c=4$. Plot coordinates are rounded for display; numerical certificates accompany the manuscript. No optimum among arbitrary numbers of clusters is implied.}
\end{figure}


\subsection{Four-term capacity and the unavoidable fluctuation correction}
\label{sec:depthfourterms}
The two-term theorem can be sharpened without assuming that a general optimal input consists of symmetric Dicke blocks. The extra ingredient is quantitative rigidity of the first two collective-intensity moments. This controls arbitrarily many clusters and coherent local-spin superpositions, rather than applying only to a fixed trial family.

\paragraph{Uniform entropy expansion.}
Let $X$ have any prior law on $[0,1]$, with $a=\mathbb EX\ge a_0>0$, $b=\mathbb EX^2$, and put
\begin{equation}
 P=\mathbb Ee^{-\epsilon X},\qquad
 Q_q=\frac{\mathbb E[e^{-2\epsilon X}(\epsilon X)^q/q!]}{P}.
\end{equation}
Define $L=\log(1/\epsilon)$ and
\begin{equation}\label{eq:depthK}
 K(a,b)=\frac{b-a^2}{2}+(2b-a^2)\log a-\frac b2\log(b/2).
\end{equation}
Uniformly over such prior laws, for sufficiently small positive $\epsilon$ depending only on $a_0$,
\begin{equation}\label{eq:uniformdepthentropy}
 H(Q)=a\epsilon[L+1-\log a]
 -(b-a^2)\epsilon^2L+K(a,b)\epsilon^2
 +O_{a_0}(\epsilon^3L).
\end{equation}
To verify uniformity, Taylor expansion with $0\le X\le1$ gives
\begin{align}
 Q_0&=1-a\epsilon+(3b/2-a^2)\epsilon^2+O(\epsilon^3),\\
 Q_1&=a\epsilon+(a^2-2b)\epsilon^2+O(\epsilon^3),\\
 Q_2&=(b/2)\epsilon^2+O(\epsilon^3).
\end{align}
Here $P\ge e^{-\epsilon}$, $Q_1\ge a_0\epsilon e^{-2\epsilon}$ and $Q_2\ge a_0^2\epsilon^2e^{-2\epsilon}/2$. Thus the logarithmic expansions of these three terms have remainders uniform in the input law. For $q\ge3$, $Q_q\le\epsilon^q/q!$, and the Shannon tail is bounded by
\[
 \sum_{q\ge3}\frac{\epsilon^q}{q!}
 [qL+\log(q!)]=O(\epsilon^3L).
\]
This proves~\eqref{eq:uniformdepthentropy}, including its uniform remainder; it is not just a pointwise expansion of a chosen construction. The deterministic case $b=a^2$ gives $K=(a^2/2)\log2$, checking agreement with Poisson entropy.

\paragraph{Why the variance enters with a negative sign.}
The accepted mean is exactly
\begin{equation}
 \mu=\sum_q qQ_q=-\epsilon\frac{d}{d\epsilon}\log P
 =a\epsilon-\operatorname{Var}(X)\epsilon^2+O(\epsilon^3).
\end{equation}
Writing $Q_q=\epsilon^q R_q(\epsilon)$ separates entropy into $\mu L-\sum_qQ_q\log R_q(\epsilon)$. Conditioning preferentially removes large-intensity components; the reduced accepted mean therefore produces the negative variance correction in~\eqref{eq:uniformdepthentropy}. The variance correction is evaluated at fixed prior mean for this conditional spectrum. Related covariance dependence and entropy logarithms appear in short-time entanglement expansions~\cite{Yang2018,Cresswell2018}.

\paragraph{A uniform two-moment rigidity bound.}
For a pure number-sharp cluster product at total $M=0$, set $x_i=n_i/m$, and retain each block's local-spin probabilities. Introduce the auxiliary random variables
\[
 Y_i=4(j_i^2-M_i^2)/m^2,\qquad 0\le Y_i\le x_i^2,
 \quad A_i=\mathbb EY_i,\quad B_i=\mathbb EY_i^2.
\]
The physical local intensity differs from $j_i^2-M_i^2$ by $j_i+M_i\in[0,n_i]$. Product factorization and sharp local number give the exact identity
\begin{align}
 \langle(J^+)^2(J^-)^2\rangle
 &=\sum_i\mathbb E[\ell_i(\ell_i+2M_i-2)]
 +4\sum_{i<j}\mathbb E\ell_i\,\mathbb E\ell_j,\\
 \ell_i&=j_i(j_i+1)-M_i(M_i-1).
\end{align}
At total $M=0$, $(J^+J^-)^2=(J^+)^2(J^-)^2+2J^+J^-$. Consequently the prior global normalized intensity $X_m=4j(j+1)/m^2$ obeys
\begin{equation}
 \mathbb EX_m=\sum_iA_i+O(1/m),\qquad
 \mathbb EX_m^2=\sum_iB_i+4\sum_{i<j}A_iA_j+O(1/m).
\end{equation}
The errors are uniform over growing cluster counts: local first-moment errors sum to at most $4/m$, and local fourth-order errors are bounded by constants times $\sum_i(n_i+1)^3/m^4=O(1/m)$. Thus no unproved full phase-walk limit for growing numbers of clusters is required.

For the packing fractions define
\begin{equation}
 s_{4*}=b_0\alpha^4+\rho^4,\quad
 b_*=2a_*^2-s_{4*},\quad v_*=a_*^2-s_{4*},
 \qquad b_0=\lfloor1/\alpha\rfloor,\quad\rho=1-b_0\alpha.
\end{equation}
Every subsequential prior limit of the full cluster-product class satisfies
\begin{equation}\label{eq:depthrigidity}
 a\le a_*,\qquad |b-b_*|\le10(a_*-a),\qquad
 |(b-a^2)-v_*|\le12(a_*-a).
\end{equation}
Here is a direct proof. Put $s_2=\sum_i x_i^2$, $s_4=\sum_i x_i^4$, and $u=s_2-a$. The bounds $A_i^2\le B_i\le x_i^2A_i\le x_i^4$ imply
\[
 |b-(2s_2^2-s_4)|\le10u.
\]
Packing maximizes $s_2$ and $s_4$. Applying the same packing inequality to the convex function $6x^2-x^4$ on $[0,1]$ gives
\[
 0\le s_{4*}-s_4\le6(a_*-s_2).
\]
Hence $|(2s_2^2-s_4)-b_*|\le10(a_*-s_2)$, proving the first moment-stability estimate; adding $|a^2-a_*^2|\le2(a_*-a)$ gives the variance estimate. At finite size use the finite packing fractions and the preceding $O(1/m)$ quantum corrections, then take the prescribed large-system limit. These are weighted moment constraints, not a claim that every near-optimal quantum state has high fidelity with a particular Dicke product.

\begin{theorem}[Four-term weak-intensity depth capacity]\label{thm:fourtermdepth}
Under the hypotheses and order of limits of Theorem~\ref{thm:weakdepth}, write $C_\alpha^-=\underline C$ and $C_\alpha^+=\overline C$ for the large-system capacity envelopes. Both satisfy
\begin{align}\label{eq:fourtermcapacity}
 C_\alpha^\pm(\epsilon)
 ={}&a_*\epsilon L+a_*[1-\log a_*]\epsilon
 -v_*\epsilon^2L+K(a_*,b_*)\epsilon^2
 +O_\alpha(\epsilon^3L).
\end{align}
Packed half-excited Dicke blocks attain all four coefficients. Their gap from the full fixed-half depth capacity is at most $O_\alpha(\epsilon^3L)$. This is an approximation guarantee as $\epsilon\downarrow0$, not exact optimality at any fixed nonzero intensity.
\end{theorem}
\begin{proof}[Proof of Theorem~\ref{thm:fourtermdepth}]
The earlier convexity argument reduces the unconstrained mixed-input maximum to pure cluster products. Inputs with $a<a_*/2$ cannot optimize for sufficiently small $\epsilon$: their accepted mean is at most $a\epsilon$, giving entropy at most $g(a\epsilon)$ with a strictly smaller leading coefficient than the packed construction. We may therefore apply~\eqref{eq:uniformdepthentropy} uniformly with $a_0=a_*/2$.

On $a\ge a_*/2$, $a^2\le b\le a\le1$, the function $K$ is Lipschitz. With $\delta=a_*-a$, rigidity gives $|K(a,b)-K(a_*,b_*)|\le C_\alpha\delta$. Also $f(a_*\epsilon)-f(a\epsilon)\ge\epsilon\delta L$, where $f(x)=x\log(1/x)+x$. Subtracting the four-term target from the entropy expansion gives the upper bound
\[
 \delta[-\epsilon L+12\epsilon^2L+C_\alpha\epsilon^2]
 +O_\alpha(\epsilon^3L).
\]
For all sufficiently small $\epsilon$ the bracket is nonpositive. Compact prior support, the uniform sector reduction, and the uniform factorial entropy tails make this bound valid for the capacity limsup. The packed pure construction has moments $(a_*,b_*)$ and supplies the matching lower bound by the uniform entropy expansion. This proves both envelopes without assuming that their limits coincide at fixed positive $\epsilon$.
\end{proof}

For reciprocal depth fractions $\alpha=1/q$, one has $a_*=\alpha$ and $v_*=\alpha^2(1-\alpha)$. Every nontrivial such fragmentation therefore carries a negative $\epsilon^2L$ correction when leading intensity is optimized. For $\alpha=1$, $v_*=0$ and the known Poisson capacity is recovered.

Numerical checks include 25 interval-enclosed construction entropies, 30 certified small-splitting perturbations, and 36 full addressed-qubit checks of the moment identities; the latter are floating-point cross-checks, not interval proofs. The random-phase and depth-witness ingredients are credited in the relevant references. Exact positive-intensity optimality, number-indefinite inputs, a success-floor depth frontier, and joint finite-size/weak-intensity limits remain open.

\begin{figure}[htbp]
\centering\includegraphics[width=\textwidth]{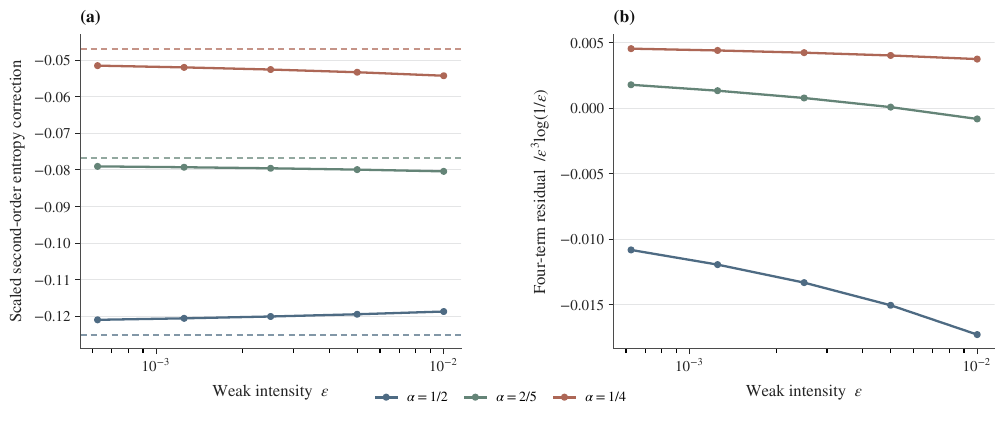}
\caption{Checks of the weak-intensity correction for packed constructions. Left: after subtracting the first two terms, the scaled correction approaches the negative packing variance (dashed lines). Right: residuals after all four terms, divided by $\epsilon^3\log(1/\epsilon)$. Entropies are interval-enclosed; plotted predictions and rounded residuals use ordinary floating-point arithmetic. These finite examples illustrate the theorem, whose full-class upper bound comes from the uniform proof rather than the plots.}
\end{figure}


\section{Numerical methods and validation}\label{app:numerics}
We evaluate the projection formulas using angular-momentum recursions. For small systems we also construct the projector directly in the addressed-qubit basis.

\subsection{Finite-depth numerical study}
We hold $N=m^2$ and $k=m/2$ fixed while varying the cluster partition. The input is a product of size-$d$, half-excited Dicke states, hence is $d$-producible. Combining their zero-magnetic-number Clebsch--Gordan probabilities gives the addressed spin weights $w_j$, including nonsymmetric $A$ sectors. Apply \eqref{eq:Kj} and \eqref{eq:posteriorj} to compute acceptance and $R$ probabilities. Appendix~\ref{app:cg} gives the implemented factorial formula.

Thirty random full-addressed-space fixed-excitation vectors and two odd-size Dicke edge cases check the state-dependent bounds. Seven block inputs at $m=4,6,8$ compare the spin recursion with a full addressed-qubit graph projector; the maximum discrepancy in acceptance, mean and entropy is $7.78\times10^{-16}$. There are 24 scalable runs at $m=32,128,512,1024$, representing 23 distinct parameter settings because the $m=32,d=2$ point appears twice. A separate set of 16 one-active-cluster calculations checks the hypergeometric-thinning construction. No artificial shot noise is added to exact expectations.

The spin method truncates the operator series at $q=40$ and records a factorial remainder. The one-cluster calculation uses a finite-product recurrence with an explicit normalization check.

\begin{table}[tb]
\centering
\caption{Product-block model calculation at $N=1,048,576$, $m=1024$. Entropies are in nats. The final column is the finite-size even-$d$ upper bound.}
\label{tab:depth}
\begin{tabular}{rrr}\toprule
Input block size $d$&Computed $E$&Finite-size upper bound\\\midrule
1024&0.61864730&0.62668134\\
512&0.37598493&0.39377665\\
256&0.23101011&0.23925570\\
128&0.13883392&0.14184891\\
64&0.08182670&0.08282497\\
2&0.00774605&0.00775266\\\bottomrule
\end{tabular}
\end{table}

\subsection{Checks against direct calculations}
Full-addressed-space nullspaces for 20 $(N,m)$ pairs, $N=3,\ldots,10$, $m\le4$, checked excitation support and the sharp mean \Maineqref{eq:sharpmean}. Independent full-qubit conditional master equations for four $(N,m,k)$ choices and three efficiencies gave 12 probability/fidelity comparisons, with maximum error $1.59\times10^{-11}$. The calculations retain all addressed-spin sectors.

The photon weights \eqref{eq:weights} were tested through $N=49$, allowed $m\le8$ and all $k$, against tridiagonal eigenvectors, normalization and $w_0=p_0$. The Poisson upper bound was challenged with 1200 random full-addressed dark vectors and 18 unconstrained entropy-optimization attempts at six finite sizes. The 1200 random-state and 18 entropy-optimization calculations provide finite-size stress tests of the bound. Forty-two arbitrary complex cluster-product cases checked the graph projector and both residual estimates, with five comparisons to independently constructed kernel projections.

Full-qubit noisy conditional dynamics were calculated for 36 cases using local relaxation and projector dephasing $\gamma_\phi\sum_i\mathcal D[n_i]$. Note $\mathcal D[\sigma_i^z]=4\mathcal D[n_i]$. At $N=7,m=3,k=2$, $\eta=0.9$, $\gamma_{\rm loc}/\gamma=\gamma_\phi/\gamma=0.2$ and $\gamma NT=5$, acceptance is $0.4756862929$, fidelity $0.5410064081$, the witness lower bound is $0.0198828071$ nats, and negativity is $0.3913659220$. Twenty-four of 36 cases pass the witness. Failure points are retained. Equation~\eqref{eq:yield} was checked in 54 full-qubit cavity/local-loss cases, with maximum error $5.56\times10^{-16}$.

For $N=10^6,m=1000,k=500$, the ideal dark entropy is $0.6186745271$ nats and $p_0=0.7782165044$. At $\eta=0.9$, $P_\nc=0.7979770577$ and $F=0.9752366900$. A homogeneous $\ket+^{\otimes m}$ input at the same $N,m$ instead gives $0.0023219824$ nats, with similar acceptance. This finite-size comparison illustrates the depth theorem at representative atom numbers.


\section{Finite-time quantum-trajectory and state-propagation calculations}\label{app:finite-time-sims}
We evaluate the homogeneous single-channel model with $L=J_A^-+J_R^-$ and an initially ground-state symmetric remainder. The following calculations include finite filtering time and independent photon detection. The local-noise and retained-cavity models are treated in separate sections above.

\begin{figure}[t]
\centering
\includegraphics[width=\textwidth]{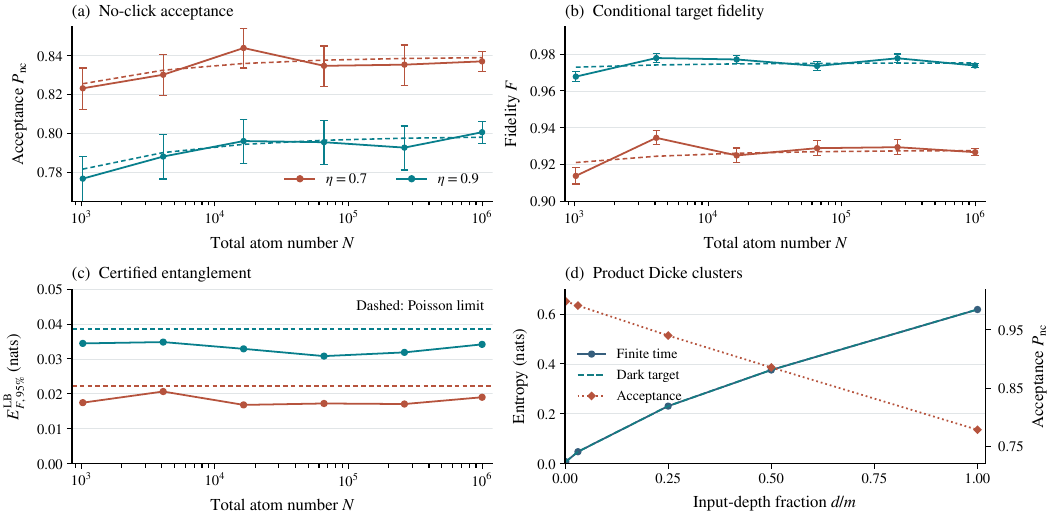}
\caption{Finite-size model calculations. Panels (a)--(c) use quantum trajectories for the half-excited Dicke input at $\tau=12$: no-click acceptance, conditional overlap with the dark target, and a conservative entanglement-of-formation witness lower bound. Error bars are exact binomial 95\% intervals in (a) and one standard error in (b); dashed lines indicate the finite-size spectral references, except in (c), where they indicate the Poisson-limit witness. Panel (d) uses direct finite-size state propagation for product Dicke-cluster inputs at $N=1{,}048{,}576$ and $\tau=16$, comparing finite-time entropy with the dark-state target and showing the no-click probability on the right axis.}
\label{fig:finite-time-summary}
\end{figure}

\subsection{Dicke-sector propagation and missed-emission trajectories}
For the input $\ket{D_m^{m/2}}_A\ket{g}^{\otimes r}_R$, we propagate the state vector in each finite-size Dicke excitation sector. Between emission events, the no-emission segment evolves by $\exp[-\gamma t L^\dagger L/2]$, evaluated by finite-dimensional spectral decomposition; the code uses dimensionless time $\gamma t$. For each emitted photon, a Bernoulli draw with efficiency $\eta$ determines whether the trajectory is rejected as detected or retained as an unobserved jump; in the latter case $L$ acts on the state before propagation continues. The no-detected-photon ensemble includes these missed-jump trajectories and is generally mixed. Acceptance, missed-photon counts, and conditional dark-target overlap are finite-time trajectory outputs, not values generated from the Poisson asymptotic formulas. The symmetry reduction is exact within the stated model.

The primary size scan fixes $N=m^2$, $k=m/2$, and $\tau=12$ for $m=32,64,128,256,512,1000$, at $\eta=0.7$ and $0.9$. The first five sizes use 5,000 trajectories per efficiency; the largest size uses 20,000 per efficiency. At $N=10^6$, additional time points $\tau=2,4,8,20$ use 5,000 trajectories per efficiency. Six small-system conditions have 10,000 trajectories each for comparison with independently propagated conditional master equations. In total, 190,000 random trajectories were generated; 130,000 primary-scan and time-scan trial records are saved row by row in \texttt{trajectory\_records.csv}, while the small-system cross-check is archived as an aggregate table. Seeds and run metadata are retained in the adjacent JSON and CSV files.

For acceptance, the point estimate is the accepted fraction and the reported 95\% interval is exact Clopper--Pearson. Conditional fidelity is estimated over accepted trajectories, with its Monte Carlo standard error and one-sided 97.5\% Hoeffding lower bound recorded in the data. Combining the one-sided 97.5\% acceptance and fidelity bounds by Bonferroni gives at least 95\% joint coverage. The entanglement-of-formation witness lower bound uses the fidelity lower bound and is reported only when positive. This statistical coverage is conditional on the trajectory model and does not account for model misspecification.

Explicitly, let $P_L$ be the lower endpoint of the two-sided 95\% Clopper--Pearson interval, which has at least one-sided 97.5\% coverage. For each fixed $(N,m,k,\eta,T)$, the Hoeffding bound applies conditional on the number of accepted trajectories, and hence also after averaging over that count. With $F_L$ as in Eq.~\Maineqref{eq:confidencewitness}, the union bound gives
\begin{equation}
 \Pr\!\left\{P_\nc\ge P_L\ \text{and}\ \EF(\rho_\nc)\ge[\max\{0,F_L-s\}]^2\right\}\ge0.95.
\end{equation}
For zero accepted trajectories both lower bounds are set to zero. The guarantee is pointwise in the parameter setting; no familywise 95\% guarantee over the full size, efficiency, and time scan is asserted.

\begin{table}[tb]
\centering\small
\caption{Largest-size trajectory estimates at $N=10^6$, $m=1000$, $k=500$, $\tau=12$.}
\label{tab:app-main-trajectories}
\begin{tabular}{ccccc}\toprule
$\eta$ & $n$ & $P_{\nc}$ (95\% interval) & $F_{\rm dark}$ (SE) & joint $\EF$ lower bound\\\midrule
0.9 & 20,000 & $0.80055\;[0.79494,0.80607]$ & $0.97383$ $(0.00126)$ & 0.03418 nats\\
0.7 & 20,000 & $0.83710\;[0.83191,0.84219]$ & $0.92665$ $(0.00201)$ & 0.01903 nats\\\bottomrule
\end{tabular}
\end{table}

Finite-size infinite-time spectral references at the same parameters give $(P_{\nc},F_{\rm dark})=(0.79798,0.97524)$ for $\eta=0.9$ and $(0.83902,0.92753)$ for $\eta=0.7$. The corresponding Poisson-limit pairs are $(0.79852,0.97531)$ and $(0.83946,0.92774)$, respectively. For $\lambda=m^2/(4N)=1/4$, the finite-size and asymptotic values are close. All 12 trajectory estimates in the $\tau=12$ scan lie within three Monte Carlo standard errors of these spectral references; the largest standardized discrepancy is 2.62. The reference weights and trajectory propagator use the same sector eigendecomposition. Their agreement therefore checks sampling and the finite-time approach to the spectral limit, but cannot independently validate the construction of that sector matrix or establish physical accuracy.

\begin{figure}[htbp]
At the largest size, the time scan is summarized below. Superscripts indicate detector efficiency.
\begin{center}\begin{tabular}{ccccc}\toprule
$\tau$ & $P_{\nc}^{.9}$ & $F^{.9}$ & $P_{\nc}^{.7}$ & $F^{.7}$\\\midrule
2 & 0.8238 & 0.94786 & 0.8598 & 0.90885\\
4 & 0.8000 & 0.97526 & 0.8340 & 0.92858\\
8 & 0.7982 & 0.97311 & 0.8372 & 0.92491\\
12 & 0.80055 & 0.97383 & 0.83710 & 0.92665\\
20 & 0.7914 & 0.97574 & 0.8354 & 0.92076\\
\bottomrule\end{tabular}\end{center}
{\centering
\includegraphics[width=0.64\textwidth]{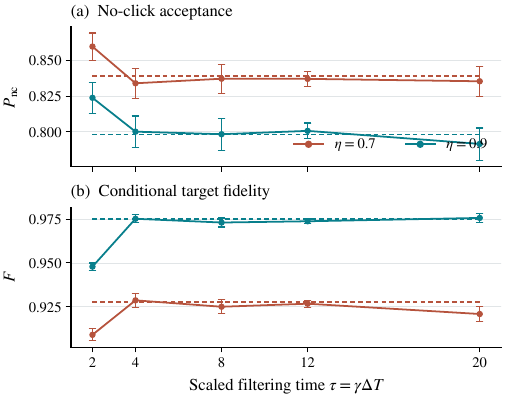}
\par
\caption{Filtering-time response at $N=10^6$, $m=1000$, and $k=500$. Solid curves show trajectory estimates and dashed curves the finite-$N$ spectral references. Error bars are exact binomial 95\% intervals for acceptance and one standard error for fidelity. The estimates at $\tau=2$ differ from the later-time values, which lie near the spectral references within the reported sampling uncertainty.}
\label{fig:filtering-time}
}
\end{figure}

Each non-$12$ point uses 5,000 trajectories per efficiency. The small nonmonotonic variations are consistent with finite Monte Carlo fluctuations; $\tau=2$ has not converged, and no monotone convergence claim is made.

The finite-size dark eigenvector at $N=10^6,m=1000$ has entropy $0.6186745$ nats and acceptance $p_0=0.7782165$. These are direct finite-dimensional spectral results. They are distinct from the nearby $N=1{,}048{,}576,m=1024$ point, whose dark-state entropy is $0.6186473$ nats.

\subsection{Product-Dicke cluster propagation}
For the second calculation, the addressed input is a product of $m/d$ independent half-excited Dicke blocks of even size $d$. Clebsch--Gordan probabilities give the addressed total-spin weights, including nonsymmetric sectors. We propagate the finite-time no-click state separately in each exact total-spin sector. Because distinct sectors share reservoir Dicke labels, their reduced reservoir probabilities are combined before calculating the Schmidt entropy. The calculation is therefore specific to this constructive family; it does not sample or verify the theorem over arbitrary $d$-producible mixed states.

Table~\ref{tab:app-depth-trajectories} reports all five depths at $N=1{,}048{,}576$, $m=1024$, and $\tau=16$. Every finite-time entropy is below the corresponding finite-size upper bound. At $m=1024$, direct total-spin state propagation and the earlier projection recursion differ by at most $7.8\times10^{-16}$ in acceptance, $2.8\times10^{-14}$ nats in entropy, and $6.2\times10^{-16}$ in mean reservoir excitation. These comparisons check implementation consistency only.

\begin{table}[!htbp]
\centering\small
\caption{Product-Dicke cluster calculations at $N=1{,}048{,}576$, $m=1024$, and $\tau=16$. Entropies and bounds are in nats.}
\label{tab:app-depth-trajectories}
\begin{tabular}{rrrrr}\toprule
$d$ & Clusters & $P_{\nc}$ & $S_A(T)$ & $S_A$ dark target / bound\\\midrule
2 & 512 & 0.9990234 & 0.0077415 & 0.0077461 / 0.0077527\\
32 & 32 & 0.9917585 & 0.0478011 & 0.0478277 / 0.0481464\\
256 & 4 & 0.9402682 & 0.2308943 & 0.2310101 / 0.2392557\\
512 & 2 & 0.8854404 & 0.3758075 & 0.3759849 / 0.3937766\\
1024 & 1 & 0.7782302 & 0.6183868 & 0.6186473 / 0.6266813\\\bottomrule
\end{tabular}
\end{table}

Across $N=4096$ to $1{,}048{,}576$, the dark-state entropy within this family decreases from 0.08073 to 0.007746 nats at $d=2$, from 0.1641 to 0.04783 nats for the approximately $\sqrt m$ depth sequence, and from 0.6355 to 0.61865 nats at $d=m$. These finite-size trends illustrate the selected construction and are not a proof of an asymptotic statement.

\subsection{Small-system master-equation checks}
For $(m,r)=(2,2),(4,12),(6,30)$ and each of the two efficiencies, a conditional Lindblad master equation provides six small-system cross-checks. Its generator is assembled separately from tensor-product collective-spin lowering matrices and propagated in density-matrix space. It shares the target vector and gap-based time normalization with the trajectory setup. Trajectory acceptance and fidelity agree with the master-equation values within four Monte Carlo standard errors in every case. The smallest eigenvalue of the computed conditional density matrices is no less than $-2.9\times10^{-16}$, consistent with floating-point roundoff. These checks assess the small-system propagator and sampling, with the shared ingredients explicitly excluded from their independence claim.

\section{Transverse QFI for the ideal vacuum-input filter}
\label{sec:qfi-proof}

Let $m/\sqrt N\to c\in(0,\infty)$, $r=N-m$, and let $R$ start in its symmetric ground state. Detection is ideal and there is one homogeneous monitored decay channel. Write $X=J_A^-/\sqrt r$, $\tau=\gamma r t$, $a_\tau=1-e^{-\tau/2}$, and $b_\tau=1-e^{-\tau}$. At $\tau=\infty$ both scalar coefficients are one. We prove Eq.~\Maineqref{eq:qfi-criterion} uniformly over arbitrary density operators on $A$ and all $\tau\in[0,\infty]$. Here and below $M$ is a fixed bound chosen strictly above $1+c/2$, enlarged if necessary, and constants may depend on $c$ and $M$.

\subsection{Vacuum-input operator estimate}
Embed the symmetric reservoir in the Fock basis $\{\ket q\}_{q\ge0}$ and let $B_r\ket q=\sqrt{q}\sqrt{1-(q-1)/r}\ket{q-1}$ for $1\le q\le r$, with $B_r$ zero on all other basis vectors. Let $B$ be the canonical oscillator annihilation operator, $\hat n=B^\dagger B$, and $\iota v=v\otimes\ket0$. Then $V_\tau=e^{-\tau H_r/2}\iota$ with $H_r=(X+B_r)^\dagger(X+B_r)$. Individual terms on $A$ are tensored with identity on the reservoir, and conversely. The physical evolution preserves total excitation, so the image of $V_\tau$ has reservoir support $q\le m$. At infinity $V_\infty=P\iota=\mathcal T K^{-1}$. Section~\ref{app:depthproof} gives $V_\infty^\dagger V_\infty=K^{-1}\ge e^{-\mu}I$. Also $V_\tau^\dagger V_\tau=\iota^\dagger e^{-\tau H_r}\iota\ge V_\infty^\dagger V_\infty$ since $H_r$ is positive.

The spin commutator gives $\|[X,X^\dagger]\|\le m/r$ and $\|X\|^2=C_m/r$. Apply Theorem 1.1 of Kachkovskiy and Safarov \cite{KachkovskiySafarov} in the complex matrix algebra. Invertible matrices are dense and the invertible group is connected, so their distance term $d_1$ vanishes for every scalar shift. There is a normal matrix $Z$ with spectral form $Z=\sum_j z_j P_j$ and
\[
 \delta=\|X-Z\|\le C\sqrt{m/r},\qquad
 \max(\|X\|,\|Z\|,\sqrt{\mu})\le M
\]
for sufficiently large $N$. This uses two Hermitian components of a single operator. Write $H_Z=(Z+B)^\dagger(Z+B)$. In each spectral block the displaced oscillator identity $H_z=D(-z)\hat nD(z)$ yields
\[
 W_\tau=e^{-\tau H_Z/2}\iota
       =\sum_j e^{-b_\tau|z_j|^2/2}P_j\otimes\ket{-a_\tau z_j}.
\]
In this expression the rightmost ket maps a scalar to a reservoir vector. The formula follows by multiplying the number coefficients of $\ket z$ by $e^{-\tau q/2}$ and displacing by $-z$. The displacements are collinear and produce no relative phase. We define $W_\infty$ by the same formula.

For bounded $z_j$ and all $\tau$, the coherent states have uniformly bounded number moments of every fixed order. On basis states the shifts $B_r-B$ and its adjoint have coefficients of magnitude at most $q^{3/2}/r$ and $(q+1)^{3/2}/r$, respectively. The diagonal of $B_r^\dagger B_r-\hat n$ has absolute value at most $q^2/r$. These bounds follow from $1-\sqrt{1-u}\le u$ for $q\le r$ and the zero extension beyond $r$. Orthogonality of the $P_j$ thus bounds the norms of these operators applied to $W_s$ by $O_M(r^{-1})$ for every $s$. With $X$ and $Z$ acting on $A$, the difference of the generators is
\begin{align*}
 H_r-H_Z={}&X^\dagger X-Z^\dagger Z+(X^\dagger-Z^\dagger)B
             +B^\dagger(X-Z)\\
 &+X^\dagger(B_r-B)+(B_r^\dagger-B^\dagger)X
             +B_r^\dagger B_r-\hat n .
\end{align*}
Factors acting on $A$ can be bounded outside the number-moment estimates. This gives $\|(H_r-H_Z)W_s\|\le C_M(\delta+r^{-1})$. Every $W_s v$ is in the domain of $H_Z$, including the vacuum at $s=0$. Differentiating $e^{-(\tau-s)H_r/2}W_s v$ and integrating with the contraction bound for the semigroup gives $\|V_\tau-W_\tau\|\le C_M\tau(\delta+r^{-1})$. The estimate acts on the vacuum input map. It avoids any operator-norm comparison of unbounded Fock-space generators.

For total excitation $k\le m$ the bright eigenvalues of $L^\dagger L$ have the form $\ell(N-2k+\ell+1)$, with $\ell\ge1$. The gap for $H_r$ on the reachable space is therefore at least $(N-2m+2)/r\ge1/2$ eventually. It follows that $\|V_\tau-V_\infty\|\le e^{-\tau/4}$. In the normal model $\|W_\tau-W_\infty\|\le C_M e^{-\tau/2}$ by the coherent-state formula and boundedness of the spectrum of $Z$. Use the finite-time bound up to $4\ln r$, then compare both maps at that time with their infinite-time limits and use the gap estimates. We obtain the dimension-independent estimate
\[
 \sup_{\tau\in[0,\infty]}\|V_\tau-W_\tau\|
 \le C_M\bigl((\delta+r^{-1})\ln r+r^{-1}\bigr)
 =:\varepsilon_{\rm map}.
\]
The acceptance of either map is between $e^{-M^2}$ and $1$ uniformly. For $W_\tau$ this follows directly from $W_\tau^\dagger W_\tau=\sum_j e^{-b_\tau|z_j|^2}P_j$, and for $V_\tau$ it follows from $K^{-1}$. Normalizing the outputs and taking a partial trace therefore changes the trace distance by at most a fixed multiple of $\varepsilon_{\rm map}$.

\subsection{Uniform pure-output entropy bounds}
For normalized input $\psi$, let $\pi_j=\|P_j\psi\|^2$ and $\nu_j=\pi_j e^{-b_\tau|z_j|^2}/\sum_i\pi_i e^{-b_\tau|z_i|^2}$. The normalized reference reservoir marginal is $R_*=\sum_j\nu_j\ket{-a_\tau z_j}\bra{-a_\tau z_j}$. Its number probabilities are bounded by $M^{2q}/q!$. Project the marginal to $q\le m$ and renormalize. The discarded weight $t$ and discarded diagonal entropy tend to zero faster than any inverse power of $m$. In fact, pinching between the two subspaces changes entropy by at most $h_2(t)$, by adjoining the binary flag and applying Araki--Lieb, and the weighted entropy of the discarded block is bounded by its diagonal entropy. The low block has entropy at most $\ln(m+1)$, so renormalizing it changes the entropy comparison by at most another $t\ln(m+1)$. Comparing this truncated reference with the physical marginal by Fannes--Audenaert \cite{Audenaert2007} gives an absolute entropy error $h_2(u)+u\ln(m+1)+o(m^{-s})$ for any fixed $s$, with $u=O_M(\varepsilon_{\rm map}+\sqrt{t})$. This tends to zero uniformly over input and time.

For a probability law $\nu$ write $v(\nu)=\inf_w\sum_j\nu_j|z_j-w|^2$. Every positive weight changes by a factor between $e^{-M^2}$ and $e^{M^2}$, so the same constants compare $v(\nu)$ with $v(\pi)$. The purity of $R_*$ is $\sum_{ij}\nu_i\nu_j e^{-a_\tau^2|z_i-z_j|^2}$. For $0\le x\le4M^2$, $1-e^{-x}\ge\kappa_M x$, where $\kappa_M=(1-e^{-4M^2})/(4M^2)$. The variance identity $\sum_{ij}\nu_i\nu_j|z_i-z_j|^2=2v(\nu)$ and $S(R_*)\ge-\ln\Tr R_*^2$ imply $S(R_*)\ge 2\kappa_M a_\tau^2v(\nu)$. Displacement by the mean leaves the entropy invariant and gives mean number $a_\tau^2v(\nu)$, bounding the entropy above by $g(a_\tau^2v(\nu))$.

Define $v_X(\psi)=\operatorname{Var}_\psi(J_x/\sqrt r)+\operatorname{Var}_\psi(J_y/\sqrt r)$. The functional $\operatorname{Var}_\psi(H)$ on Hermitian generators of norm at most $M$ is $4M$-Lipschitz in operator norm, by differencing $H^2$ and the squared expectation separately. The real and negative imaginary parts of $Z$ differ from the corresponding parts of $X$ by at most $\delta$. Thus $|v_X(\psi)-v(\pi)|\le8M\delta$, and continuity of $g$ on the bounded domain gives
\[
 2\kappa_M e^{-M^2}a_\tau^2v_X(\psi)-o(1)
 \ \le E(\psi_\tau)\le\
 g(e^{M^2}a_\tau^2v_X(\psi))+o(1).
\]
Throughout, $o(1)$ denotes an absolute error uniform in $\tau$ and $\psi$. With the distance-to-normal rate above it may be bounded by $O_c(r^{-1/4}\ln^2 r)$, including the modulus of $g$ at zero.

\subsection{Common decomposition and conditional convex roof}
Let $R_X$ be the convex roof of $v_X$. The single-generator roof identity for SLD QFI \cite{Yu2013} applied to each component implies $\mathcal F_\perp\le R_X$. This inequality does not require the two convex roofs to have a common minimizing ensemble. To bound $R_X$ above, use an eigenbasis $\ket j$ of $Z=A_Z-iB_Z$, with eigenvalues $z_j$. For an input $\rho$, the vectors $\sqrt\rho\ket j$ give an ensemble with squared norms as weights. In each component bound its variance around its own mean by its mean squared distance from $z_j$. Then the sum of the variances for $A_Z,B_Z$ in this ensemble is bounded by
\[
 \sum_j\|(Z-z_j)\sqrt\rho\ket j\|^2
 = \|[Z,\sqrt\rho]\|_2^2
 = 2 I_{\rm WY}(\rho,A_Z)+2 I_{\rm WY}(\rho,B_Z).
\]
Here $\|\cdot\|_2$ is the Hilbert--Schmidt norm and $I_{\rm WY}(\rho,H)=\frac12\|[H,\sqrt\rho]\|_2^2$ is the Wigner--Yanase skew information \cite{WignerYanase1963}. The cross contribution vanishes because the commutators of the Hermitian parts are anti-Hermitian and their product has real trace. In the eigenbasis of $\rho$, $(\sqrt p-\sqrt q)^2\le(p-q)^2/(p+q)$ for $p+q>0$, giving $I_{\rm WY}\le F_Q/4$. Thus the joint variance roof for $Z$ is at most twice the corresponding sum of SLD QFIs divided by four. The Lipschitz estimates transfer the joint roof and both individual roofs back to $X$, so $R_X\le2\mathcal F_\perp+O_M(\delta)$.

For the exact filter the map $V_\tau$ is injective. Each input ensemble $\{w_i,\psi_i\}$ maps to the pure-output ensemble with normalized components $V_\tau\psi_i/\sqrt{s_i}$ and weights $w_i'=w_i s_i/P_\tau$, where $s_i=\|V_\tau\psi_i\|^2$ and $P_\tau=\sum_iw_i s_i$. Conversely an output ensemble lies in the image of $V_\tau$. Applying its inverse there recovers an input ensemble with weights proportional to $w_i'/s_i$, as follows directly by pulling back each rank-one operator. The bound on acceptance gives $e^{-M^2}w_i\le w_i'\le e^{M^2}w_i$. Apply the lower pure-state bound to every output ensemble. For the upper bound take input ensembles approaching the infimum for $R_X$ and use concavity and monotonicity of $g$. The resulting two-sided estimate is
\[
 2\kappa_M e^{-2M^2}a_\tau^2\mathcal F_\perp-o(1)
 \ \le \EF(\sigma_\tau)\le\
 g(2e^{2M^2}a_\tau^2\mathcal F_\perp)+o(1).
\]
The uniform errors establish Eq.~\Maineqref{eq:qfi-criterion} for every sequence of states and times. The multiplier $a_\tau^2$ is essential when $\tau\to0$. The theorem addresses convergence to zero. It gives an absolute error and does not provide a relative finite-size estimate below that error scale.

For $x$-polarized product states, the normalized transverse variance is $O(m/r)$ and the residual $\|(X-z)\psi\|$ tends to zero. For the two opposite polarizations, $z\to\pm c/2$. A balanced, coherent superposition has the corresponding balanced conditional reservoir mixture with overlap $\exp(-a_\tau^2c^2/2)$ between the two reservoir states. At a limiting scaled time its entropy is $h_2((1+\exp(-a_\tau^2c^2/2))/2)$ and its acceptance tends to $\exp(-b_\tau c^2/4)$. The incoherent input mixture is bounded by the weighted entanglement of the two filtered product branches and has vanishing $\EF$. The diagonal reservoir law alone does not distinguish the two outputs. For the $z$-GHZ example the one- and two-spin matrix elements of the transverse operators give $v_X=m/(2r)$ for $m>2$. These examples are specific to the filter in Eq.~\Maineqref{eq:qfi-criterion}. A general connection between coherent spin radiation and approximate lowering-operator eigenstates appears in Ref.~\cite{Somech2024}.

The upper and lower orders in the two-sided estimate admit different examples. At a fixed positive $\tau$, use the two $x$ branches with pure superposition weights $w$ and $1-w$. Their equal limiting acceptances preserve the weights. The determinant in the span of the two reservoir states tends to $w(1-w)(1-e^{-a_\tau^2c^2})$. Consequently the smaller eigenvalue is of order $w$ as $w\to0$, and the entropy is of order $w\ln(1/w)$, while the transverse resource tends to $w(1-w)c^2$. To attain linear order from a mixed input, reserve four addressed spins for a local classical flag. Their spin-zero subspace has dimension two. With two orthogonal singlet flags, mix a balanced $x$ cat on the other $m-4$ atoms with a polarized $x$ product, of weights $w$ and $1-w$. Both the collective spin generators and the filter preserve the flags and act trivially on them. The QFI is the input average by its spectral formula on the two invariant blocks. The output $\EF$ is the posterior average: convexity gives the upper bound, and measuring the local flag on $A$ gives the reverse inequality by average monotonicity of the convex roof. Both branches have the same positive limiting acceptance, so both $\mathcal F_\perp$ and $\EF$ are of order $w$. These comparisons take the large-$N$ limit at fixed $w$ before sending $w$ to zero.

\section{Monitoring-time optimization under ideal detection}\label{app:window-rate}
Throughout this appendix the remainder starts in its symmetric ground state. Rates are in nats per unit $\tau=\gamma(N-m)t$. Preparation, readout, and reset times are excluded. The accepted state is evaluated immediately at the deadline. No final dark-space verification is assumed.

\subsection{All-input reduction at a fixed deadline}
The normal-operator estimate in Appendix~\ref{sec:qfi-proof} associates an initial intensity law $\pi$ on $[0,\Lambda]$ with the vacuum-input filter. At time $s$ the limiting survival is $S(s)=\int e^{-b_s x}d\pi(x)$, where $b_s=1-e^{-s}$. The normal approximation to $J_A^-/\sqrt{N-m}$ is independent of $s$, so the same law applies at every earlier time. More explicitly, the reference coherent amplitudes have squared modulus $a_s^2x$, where $a_s=1-e^{-s/2}$. Measuring the reservoir number gives a Poisson mixture weighted by the posterior $d\nu=e^{-b_\tau x}d\pi/S(\tau)$. The operator error times $\ln(m+1)$ tends to zero, and the reference mixtures have uniform factorial tails. Thus the number entropy bounds the limiting formation entanglement for arbitrary inputs. Conversely the half-excitation, distinct-spin construction of Appendix~\ref{sec:globalfrontier} realizes any finitely supported $\nu$: choose the initial squared amplitudes proportional to $e^{b_\tau x}d\nu$. Continuous functions of the reference squared intensity have the same limiting expectations as functions of $J_A^+J_A^-/(N-m)$ by norm approximation. Fixed total excitation makes the reservoir number probabilities the Schmidt probabilities of the accepted pure state. Weak approximation and the common entropy tail bound extend attainability to arbitrary laws.

Let $k=b_\tau/a_\tau^2=\coth(\tau/4)$ and change variables to $y=a_\tau^2 x$. The limiting maximum reward per attempt is the supremum of $H(\int\Pois(y)d\nu)/\int e^{ky}d\nu$, with $\nu$ now in the $y$ coordinate. If $u_k$ is the positive root of $H_P'(u)=kH_P(u)$, the answer is
\[
 e^{-kv}H_P(v),\qquad v=\min(a_\tau^2\Lambda,u_k).
\]
To see this, use the exponential-cost support certificate in Appendix~\ref{sec:globalfrontier}. For the cross entropy $F_v(y)$ from $\Pois(y)$ to $\Pois(v)$ it states $F_v(y)\le H_P(v)+H_P'(v)(e^{y-v}-1)$ whenever $A(v)=H_P(v)-v-(1-e^{-v})H_P'(v)\ge0$. The entropy is strictly increasing and strictly concave, with divergent derivative at zero, so $0<u_k\le u_1<0.54$. Over this interval $F_v(0)=v$, $F_v(v)=H_P(v)$, $F_v'(v)=H_P'(v)$ and $F_v''\le\ln2$. Integration gives $A(v)\ge(v-1+e^{-v})H_P'(v)-v^2\ln2/2>0$: the first factor is at least $0.41v^2$, while $H_P'(v)\ge-\ln(0.54)+(1-e^{-0.54})\ln2>0.90$. At an interior solution the slope is $kH_P(v)$; at a capped solution it is at least this large and $y\le v$. Hence $F_v(y)\le H_P(v)e^{k(y-v)}$ by convexity of the $k$th power on the positive axis. Integrating proves the upper bound, and a single sector at $v$ attains it.

On the open branch $v=u_k<a_\tau^2\Lambda$, the derivative of the log reward per unit time is $u_k/[4\sinh^2(\tau/4)]-1/\tau<0$. Indeed $ku_k<1$ by strict concavity, and $\tanh s<\sinh^2(s)/s$ for $s>0$. The rate tends to zero at both ends of the time axis: at short times the mean number is $O(\tau^2)$ and the geometric entropy bound is $O(\tau^2|\ln\tau|)$, while at long times the entropy is bounded. A maximum therefore occurs with the upper intensity active, proving Eq.~\eqref{eq:window-rate}.

\subsection{First-click restart}
Put $D_\tau(x)=\int_0^\tau \exp[(b_\tau-b_s)x]\,ds$. The mean cycle length is $\int_0^\tau S(s)ds$. Dividing by $S(\tau)$ gives the posterior mean of $D_\tau$. The preceding reduction therefore gives the exact limiting rate as the supremum over $\tau,\nu$ of $H(\int\Pois(a_\tau^2x)d\nu)/\int D_\tau d\nu$. The survival integral passes to the limit by dominated convergence. We now establish its leading strong-addressing coefficient. With $f(s)=s^2/(e^s-1)$ and $u$ the unique positive root of $u=2(1-e^{-u})$,
\[
 \lim_{\Lambda\to\infty}\frac{{\cal R}_{\rm restart}}{\ln\Lambda}=\frac{f(u)}4,\qquad
 \lim_{\Lambda\to\infty}\frac{{\cal R}_{\rm fixed}}{\ln\Lambda}=\frac1{4e}.
\]

For the lower bounds take $x=\Lambda$, $\tau=s/\Lambda$ with $s>0$ fixed. The mean number is $s^2/(4\Lambda)+O_s(\Lambda^{-2})$, $S(\tau)\to e^{-s}$, and $\Lambda D_\tau(\Lambda)\to e^s-1$. Using $H_P(y)=y(1-\ln y)+O(y^2)$ gives coefficients $f(s)/4$ and $s e^{-s}/4$, respectively. For the restart upper bound write $x$ for the posterior mean intensity. The entropy is bounded by $g(a_\tau^2x)$, where $g(y)=(1+y)\ln(1+y)-y\ln y$, and the mean cost is at least $D_\tau(x)$ by convexity. For $\tau\ge\epsilon>0$ this cost exceeds $(\epsilon/2)\exp[(b_\epsilon-b_{\epsilon/2})x]$, giving a uniformly bounded rate. At small $\tau$ put $v=x\tau e^{-\tau}$. Then $D_\tau(x)\ge\tau(e^v-1)/v$ and $a_\tau^2 x\ge v^2/(4\Lambda)$. Since $g(y)\le y[1+\ln(1+1/y)]$, the rate is at most
\[
 \left(\frac{e^{\tau/2}-1}{\tau}\right)^2 f(v)[1+\ln(1+4\Lambda/v^2)].
\]
After division by $\ln\Lambda$ this tends to zero along $v\to0$ or $v\to\infty$. On compact positive $v$ intervals the leading coefficient is at most $\max f/4$. For the fixed-window case Eq.~\eqref{eq:window-rate} applies; the posterior cost for the full sector is $\tau e^{b_\tau\Lambda}\ge\tau e^v$ with $v=\Lambda\tau e^{-\tau}$. The same bound holds with $v e^{-v}$ in place of $f(v)$. Times bounded away from zero give bounded rates here as well. Maximization gives $s=u=1.59362426\ldots$ and $s=1$, respectively. Thus $e f(u)=1.76038714\ldots$ is a ratio after the atomic limit followed by the strong-addressing limit; the two optimizations at individual finite atom numbers need not have this ratio.

\begin{figure}[htbp]
\centering\includegraphics[width=0.67\linewidth]{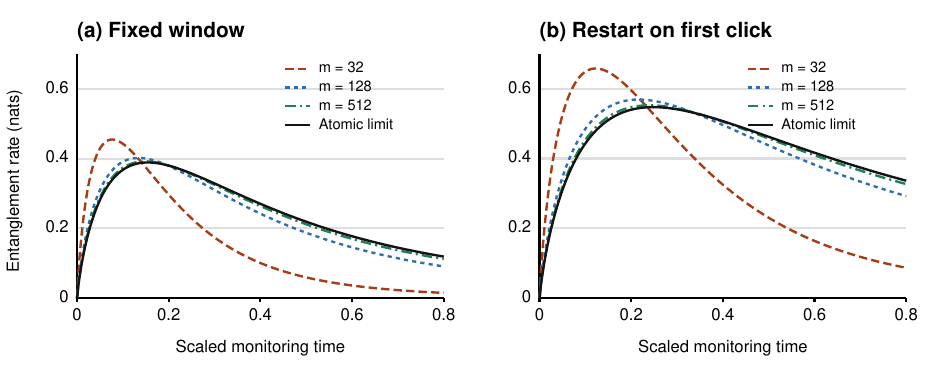}
\caption{Entanglement per unit scaled monitoring time for the same half-excited Dicke input, at $m/\sqrt N=4$, with full-window charging (a) or immediate restart after a click (b). For $m=512$ the two peak rates on the time grid are $0.3921$ and $0.5531$ nats, compared with limiting Dicke-input peaks of $0.3890$ and $0.5479$. The restart curves at fixed $\Lambda=4$ give achievable rates.}
\label{fig:window-rates}
\end{figure}
In Fig.~\ref{fig:window-rates}, diagonalization of the Dicke-sector generator in Appendix~\ref{app:finite-time-sims} gives the exact no-click number probabilities. For eigenvalues $E_j$ of $L^\dagger L/(N-m)$ and corresponding vacuum overlaps $U_{0j}$, the mean time to a click or deadline is $\sum_j|U_{0j}|^2(1-e^{-\tau E_j})/E_j$, with value $\tau$ for the last factor at $E_j=0$. The scan uses 300 deadlines up to $\tau=0.8$.
\section{Capacity under nonuniform addressed coupling}\label{app:weighted}
Let $X=r^{-1/2}\sum_i g_i\sigma_i^-$ and let $\ket q$ denote the symmetric reservoir Dicke state with $q$ excitations. We embed these states in oscillator number space. Constants below may depend on uniform bounds on $m/\sqrt r$ and $\max_i|g_i|$. The calculation concerns the ideal infinite-time projector.

\textit{Dark graph.} The dark equation determines the $q+1$ coefficient from the $q$ coefficient by multiplication by $-\sqrt r X/\sqrt{(q+1)(r-q)}$. Since $X^{m+1}=0$ and eventually $r\ge m$, the whole kernel is the range of
\begin{equation}
 Gv=\sum_{q=0}^m \left[\frac{r^q}{\fall rq}\right]^{1/2}
 \frac{(-X)^q v}{\sqrt{q!}}\otimes\ket q,\qquad K=G^\dagger G\ge I .
\end{equation}
Here $\fall rq=r(r-1)\cdots(r-q+1)$. The orthogonal projector is $GK^{-1}G^\dagger$. Its action on vacuum inputs is $V=GK^{-1}$, onto the entire dark space.

\textit{A bounded disk of amplitudes.} The numerical radius of $X$ is $s_r/2$, where $s_r=\sum_i|g_i|/\sqrt r$. Indeed, for each phase the Hermitian part of the rotated $X$ is a sum of commuting one-site operators with maximal eigenvalues $|g_i|/(2\sqrt r)$. Also $\|[X,X^\dagger]\|\le\sum_i|g_i|^2/r$. The finite-matrix normal approximation used in Appendix~\ref{sec:qfi-proof} gives $Z=\sum_j z_j P_j$ with $\epsilon=\|X-Z\|=O((\sum_i |g_i|^2/r)^{1/2})$. As $Z$ is normal, its norm equals its numerical radius, hence $|z_j|\le s_r/2+\epsilon$.

Replace $G$ by $G_Z=\sum_{q\ge0}(-Z)^q\otimes\ket q/\sqrt{q!}$, with the tensor notation understood as a map. Their operator-norm difference is $O(\epsilon+r^{-1})$. Indeed the falling-factorial prefactor differs from one by at most $Cq^2/r$ for $q\le m$, by summing $-\ln(1-j/r)$ and using $m^2/r=O(1)$. For all $q\ge1$, $\|X^q-Z^q\|\le q B^{q-1}\epsilon$ for a fixed $B\ge\max(\|X\|,\|Z\|,1)$, including $q>m$ where $X^q=0$. Both error series converge after division by $\sqrt{q!}$. The Gram matrices have bounded inverses, giving the same error for $V$ compared with
\begin{equation}
 V_Z v=G_Z(G_Z^\dagger G_Z)^{-1}v
 =\sum_j e^{-|z_j|^2/2}P_jv\otimes\ket{-z_j}_{\rm coh}.
\end{equation}
Here the coherent states are normalized. The success probability is uniformly bounded below since $\|V_Zv\|^2\ge e^{-B^2}$ for unit $v$. The normalized reference reservoir is a mixture of these coherent states with weights proportional to $e^{-|z_j|^2}\|P_jv\|^2$. Normalization therefore preserves the order of the approximation.

For clarity, the entropy comparison is uniform in $v$. For $m\to\infty$, truncate the reference marginal at $q=m$ and normalize. Its discarded probability and the discarded contribution to its dephased entropy have factorial tails uniformly in $v$, since each diagonal probability at $q$ is at most $B^{2q}/q!$. Pinching into the two cutoff sectors changes entropy by at most the binary entropy of the tail probability; the tail block itself is bounded by its number entropy. The normalized cutoff marginal differs from the exact marginal in trace distance by $O(\epsilon+r^{-1})$ plus a factorially small term (by the gentle measurement bound). The finite-dimensional entropy continuity bound then costs $o(1)$, since $\epsilon\ln(m+1)\to0$. The same comparison applies to number entropy. For bounded $m$, $X\to0$ and $G$ converges to the vacuum embedding in norm, giving zero limiting entropy directly.

The dephased reference has a Poisson mixture with means at most $(s_r/2+\epsilon)^2$. Compactness of the intensity laws and the uniform entropy tails give the upper bound $C(s^2/4)$ along every convergent subsequence. Every pure dark vector is a normalized $Vv$, and convexity extends this capacity bound to mixed dark states.

\textit{Attaining the disk's intensity laws.} For $s>0$ set $k=\lfloor m/2\rfloor$. Give each spin of $\ket{D_m^k}$ a local excitation phase so that the phase-adjusted couplings are real signed magnitudes. For any $0\le y\le s^2/4$ one can make their signed sum divided by $2\sqrt r$ tend to $\sqrt y$: start aligned and reverse one sign at a time, in steps of at most $\max_i |g_i|/\sqrt r$. Write $v_y$ for this input and $T=X^\dagger X$. Then $\langle T^\ell\rangle_{v_y}\to y^\ell$ for $\ell=1,2$. In the expansion, terms with repeated site indices contribute $O(m^{2\ell-1}/r^\ell)$. For all distinct sites the unphased Dicke expectation is $\binom{m-2\ell}{k-\ell}/\binom{m}{k}=4^{-\ell}+O(m^{-1})$. Summing the signed products gives the claimed power, up to the same repeated-index error. Thus $\|(T-y)v_y\|\to0$. In particular with aligned phases the limiting accepted count law is $\Pois(s^2/4)$ and the success probability tends to $e^{-s^2/4}$.

For distinct intensities $y_i$ project each $v_{y_i}$ onto a disjoint fixed spectral neighborhood of $y_i$ for $T$ and normalize. This changes each seed by $o(1)$ and preserves total excitation since $T$ conserves it. Superpose these orthogonal seeds with squared amplitudes proportional to $w_i e^{y_i}$ for desired posterior weights $w_i$. For every continuous function $f$ on the common compact spectral interval, the prior expectation of $f(T)$ tends to its weighted sum on the $y_i$, by concentration and orthogonality. The same is true of $f(Z^\dagger Z)$ by norm approximation and polynomial approximation. Applying this to the success and count probabilities of $V_Z$ gives precisely the desired limiting posterior mixture. The exact output has fixed total excitation, so its number probabilities are its Schmidt probabilities. Finite intensity laws suffice by weak approximation and the common factorial entropy bound. This proves attainability over the full interval, including interior optimal intensities.

\textit{Depth bound.} On a pure product of clusters of sizes at most $d$, put $a=\langle X\rangle$. Centered lowering operators on distinct clusters have zero covariance. Within a cluster $b$ the variance is bounded by $(\sum_{i\in b}|g_i|)^2/r$. Cauchy--Schwarz therefore gives
\begin{equation}
 \|(Z-a)v\|\le\epsilon+
 \left(d\sum_i |g_i|^2/r\right)^{1/2}.
\end{equation}
The squared left side is the prior mean of $|z_j-a|^2$. The posterior tilt increases this bound by at most $e^{B^2}$. After displacement by $a$ the reference reservoir has this posterior mean as its mean occupation, so its entropy is bounded by the thermal entropy $g$ of that mean. Under the stated condition it vanishes uniformly. Entropy continuity transfers the conclusion to exact pure outputs. For mixed depth-$d$ inputs, conditioning produces a posterior mixture of these outputs and convexity of $\EF$ completes the argument.

\textit{Finite-size test.} Divide $A$ into equal groups of couplings $1/2$ and $3/2$, take $r=m^2/4$, and use the half-filled Dicke input. The two group spins allow exact evaluation of $K$ in the fixed-excitation sector. With aligned phases the limiting intensity is one; reversing the excitation phase on one group gives $1/4$. At $m=64,128,256$ the aligned success probabilities are $0.35586,0.36164,0.36470$ (limit $e^{-1}=0.36788$), and the corresponding entropies are $1.32094,1.31391,1.30963$ nats (limit $1.30484$). Reversing one group's phase gives success probabilities $0.76180,0.76999,0.77432$ (limit $e^{-1/4}=0.77880$). The two preparations have identical coupling magnitudes and different coherent sums.
\end{document}